\documentclass[11pt,a4paper]{article}
\usepackage{amsmath,amssymb,theorem,epsfig,url,psfrag,eepic,amsmath,mathtools,mathrsfs,amsbsy,dsfont,upgreek,pict2e}
\usepackage{jheppub}
\usepackage{graphicx}
\usepackage{tikz,pgfplots}
\usepackage[normalem]{ulem}
\usetikzlibrary{arrows.meta,calc,chains,decorations.markings,decorations.pathmorphing,decorations.pathreplacing,fadings,matrix,positioning,shapes,shapes.geometric,shapes.symbols,trees}
\pgfplotsset{compat=1.9}
\tikzset{->-/.style={postaction=decorate,decoration={markings,mark=at position .65 with {\arrow[scale=0.55]{Straight Barb}}}}}
\tikzset{cross/.style={path picture={\draw[black]
			(path picture bounding box.south east) -- (path picture bounding box.north west) (path picture bounding box.south west) -- (path picture bounding box.north east);}}}
\expandafter\def\expandafter\bfseries\expandafter{\bfseries\ifmmode\else\boldmath\fi}
\expandafter\def\expandafter\mdseries\expandafter{\mdseries\ifmmode\else\unboldmath\fi}
\expandafter\def\expandafter\normalfont\expandafter{\normalfont\ifmmode\else\unboldmath\fi}

\newcommand{\remark}[2][]{\ignorespaces}

\makeatletter
\def\Appendix{\appendix
  \def\@seccntformat##1{Appendix~\csname the##1\endcsname.~~}}
\makeatother
\makeatletter
\@addtoreset{equation}{section}

\makeatother
\usepackage{graphicx}

\usepackage{epsfig}
\usepackage{bbold}

\usepackage{wrapfig}
\usepackage{float}
\usepackage{soul}
\usepackage{tkz-euclide}

\usepackage{tikz,pgf}
\usetikzlibrary{shapes}
\usetikzlibrary{calc}
\usetikzlibrary{decorations.pathmorphing}
\usetikzlibrary{decorations.pathreplacing,shapes.misc}
\usetikzlibrary{positioning}
\usetikzlibrary{arrows}
\usetikzlibrary{decorations.markings}
\usetikzlibrary{shadings}

\usetikzlibrary{intersections}

\def\be{\begin{equation}}
\def\ee{\end{equation}}
\def\ba{\begin{array}}
\def\ea{\end{array}}

\def\dps{\displaystyle}

\def\tr{{\rm Tr}}

\def\1{\tilde{1}}
\def\2{\tilde{2}}
\def\3{\tilde{3}}

\newdimen\tableauside\tableauside=1.0ex
\newdimen\tableaurule\tableaurule=0.4pt
\newdimen\tableaustep
\def\phantomhrule#1{\hbox{\vbox to0pt{\hrule height\tableaurule
width#1\vss}}}
\def\phantomvrule#1{\vbox{\hbox to0pt{\vrule width\tableaurule
height#1\hss}}}
\def\sqr{\vbox{%
  \phantomhrule\tableaustep

\hbox{\phantomvrule\tableaustep\kern\tableaustep\phantomvrule\tableaustep}%
  \hbox{\vbox{\phantomhrule\tableauside}\kern-\tableaurule}}}
\def\squares#1{\hbox{\count0=#1\noindent\loop\sqr
  \advance\count0 by-1 \ifnum\count0>0\repeat}}
\def\tableau#1{\vcenter{\offinterlineskip
  \tableaustep=\tableauside\advance\tableaustep by-\tableaurule
  \kern\normallineskip\hbox
    {\kern\normallineskip\vbox
      {\gettableau#1 0 }%
     \kern\normallineskip\kern\tableaurule}%
  \kern\normallineskip\kern\tableaurule}}
\def\gettableau#1 {\ifnum#1=0\let\next=\null\else
  \squares{#1}\let\next=\gettableau\fi\next}

\newcommand{\bref}[1]{\textbf{\ref{#1}}}

\def\cO{\mathcal{O}}

\numberwithin{equation}{section} \makeatletter
\@addtoreset{equation}{section}

\def\be{\begin{equation}}
\def\ee{\end{equation}}
\def\ba{\begin{array}}
\def\ea{\end{array}}
\def\dps{\displaystyle}

\def\ba{\begin{array}}
\def\ea{\end{array}}

\def\T{{\cal T}}

\newmuskip\pFqmuskip
\newcommand*\pFq[6][8]{%
  \begingroup 
  \pFqmuskip=#1mu\relax
  \mathcode`\,=\string"8000
  \begingroup\lccode`\~=`\,
  \lowercase{\endgroup\let~}\pFqcomma
  {}_{#2}F_{#3}{\left[\genfrac..{0pt}{}{#4}{#5};#6\right]}%
  \endgroup
}
\newcommand{\pFqcomma}{\mskip\pFqmuskip}

\newmuskip\LpFqmuskip
\newcommand*\LpFq[6][8]{%
  \begingroup 
  \pFqmuskip=#1mu\relax
  \mathcode`\,=\string"8000
  \begingroup\lccode`\~=`\,
  \lowercase{\endgroup\let~}\pFqcomma
  {}_{}F_{}{\left[\genfrac..{0pt}{}{#4}{#5};#6\right]}%
  \endgroup
}

\newmuskip\Ftmuskip
\newcommand*\Ft[6][8]{%
  \begingroup 
  \pFqmuskip=#1mu\relax
  \mathcode`\,=\string"8000
  \begingroup\lccode`\~=`\,
  \lowercase{\endgroup\let~}\pFqcomma
  F_{2}{\left[\genfrac..{0pt}{}{#4}{#5};#6\right]}%
  \endgroup
}
\newmuskip\Ftmuskip
\newcommand*\FK[6][8]{%
  \begingroup 
  \pFqmuskip=#1mu\relax
  \mathcode`\,=\string"8000
  \begingroup\lccode`\~=`\,
  \lowercase{\endgroup\let~}\pFqcomma
  F_{K}{\left[\genfrac..{0pt}{}{#4}{#5};#6\right]}%
  \endgroup
}

\usepackage{jheppub}
\makeatletter
\def\@fpheader{\vspace{-.1cm}}
\makeatother

\title{Towards complete dual description of $\eta$-deformed OSp sigma models}

\author[a,b]{Mikhail Alfimov,}
\author[a,c]{Boris Feigin,}
\author[a]{Andrey Kurakin}
\author[d]{and Mikhail Pavlov}
\affiliation[a]{HSE University, 119048 Moscow, Russia}
\affiliation[b]{P.N. Lebedev Physical Institute of the Russian Academy of Sciences, 119991 Moscow, Russia}
\affiliation[c]{Racah Institute of Physics, The Hebrew University, Jerusalem 9190401, Israel}
\affiliation[d]{London Institute for Mathematical Sciences, Royal Institution, London, W1S 4BS, UK}%

\emailAdd{malfimov@hse.ru}
\emailAdd{michaelmorgn@gmail.com}

\abstract{We investigate the dual description of $\eta$-deformed $OSp(2n+1|2)$ sigma models in terms of integrable Toda-type field theories, developing a unified framework based on screening charges. We construct the diagrams through admissible injection transformations and use them to obtain $2(n-1)$ Toda-type theories in the weak-coupling regime, while showing that the same diagrams encode the perturbative structure of the sigma models near their UV fixed point. We demonstrate applicability of these diagrams to both the weak-coupling dual theories and the UV expansions of the $\eta$-deformed sigma models. Finally, we verify the proposed duality at the level of scattering amplitudes by showing that the trigonometric $R$-matrix associated with the $q$-deformed $OSp(2n+1|2)$ symmetry in the limit $q\to -1$ is reproduced from the perturbative $S$-matrix derived from the Toda-type Lagrangians.}

\makeatletter
\def\@fpheader{\vspace{-.1cm}}
\makeatother

\begin{document}

\maketitle 
\flushbottom

\flushbottom

\section{Introduction}

The dual description of the integrability-preserving deformations of two-dimensional sigma models in terms of Toda-type theories was a subject of active investigations for several decades. It started from the seminal paper \cite{Fateev:1992tk}, where for the trigonometric deformation (or, in other words, Yang-Baxter $\eta$-deformation) of the $O(3)$ sigma model there was formulated the scattering theory as an integrable deformation of the sine-Liouville CFT. This scattering theory successfully reproduces the trigonometric $S$-matrix in the vicinity of the special point in the parameter space of the theory, where the $S$-matrix degenerates to the graded permutation operator. Since then, this logic was extended to the trigonometric deformations of all $O(N)$ sigma models \cite{Litvinov:2018bou}. In addition, other deformations of $O(N)$ sigma models with even $N$ were investigated \cite{Bychkov:2025ftt,Bychkov:2025vex}, as well as the dual description of other coset models, such as $SU(N)/U(N-1)$ \cite{Litvinov:2019rlv} and $SU(N)/SO(N)$ \cite{Alexandrov:2026ifj}.

However, the examples above include only the cases, where the target space manifold of the sigma model is purely bosonic. As it was outlined in \cite{Alfimov:2020jpy,Alfimov:2026acp}, for the purpose of building dual description of $q$-deformed superstring theories such as type IIB $AdS_5 \times S^5$ and others (see \cite{Arutyunov:2013ega,Arutyunov:2015mqj,Arutyunov:2015qva} for details), it is interesting and important to understand how this correspondence works for the cases, when the target space is a supermanifold. One of the most natural steps in this direction as it was argued in \cite{Alfimov:2020jpy}, is to consider instead of the deformed sphere for $O(N)$ models the deformed superspheres, i.e. $OSp(N|2m)$ models. This question was addressed by one of the authors in \cite{Alfimov:2020jpy}, where the case of asymptotically free $N-2m-2>0$ orthosymplectic models was studied.

The difference between the $O(N)$ and $OSp(N|2m)$ cases lies not only in the fact that the orthosymplectic models are not asymptotically free for $N-2m-2 \leq 0$, which is a key ingredient for building the dual description, but also has a much richer set of possible trigonometric deformations. As we confine ourselves to the case of odd $N=2n+1$, the possible $\eta$-deformations could be classified by distinguished Dynkin diagrams and their number is $n+1$. In \cite{Alfimov:2020jpy} the corresponding scattering theories were built for a part of these deformations only, and the main objective of the present paper is to fill this gap. Namely, in that article the cases $OSp(5|2)$ and $OSp(7|2)$ were considered in details. For the first of them one Toda-type theory description was written and for the second two dual Lagrangians were produced. In both cases there was established perturbative correspondece with the certain trigonometrically deformed orthosymplectic solutions \cite{Bazhanov:1984gu} of the Yang-Baxter equations. However, as it was shown in \cite{Alfimov:2020jpy}, the $OSp(5|2)$ and $OSp(7|2)$ have $3$ and $5$ different $\eta$-deformations respectively. In the present manuscript we address this discrepancy by finding the scattering theories of Toda type corresponding to the majority of remaining deformations, extending the whole approach to the case of odd $N=2n+1$ and $m=1$.

The main instrument to build the scattering theories of Toda type, corresponding to $\eta$-deformations of two-dimensional sigma models, is the language of screening charges, which allows to describe both sides of the correspondence. Basics of this approach in the case of $O(N)$ models were formulated in \cite{Litvinov:2016mgi,Litvinov:2018bou}. Its key foundation is the understanding of the deformed sigma model and dual Toda type theory as certain integrable perturbation of the coset CFT $\frac{\mathfrak{so}(N)_{-b^2-N+2}}{\mathfrak{so}(N-1)_{-b^2-N+2}}$, where $b^2$ could considered as some continuous parameter. One can encode such a CFT in the equivalent sets of exponential charges called screenings or screening charges. By considering integrable deformations of these CFTs, also determined by additional screening charges, it is possible to reproduce the trigonometric $S$-matrix from Toda-type Lagrangian from one side, and also show that the correct screenings appear in the UV limit of the deformed sigma model on the other side, thus confirming the validity of the dual description approach.

In application to the $OSp(N|2m)$ case this question was investigated in \cite{Alfimov:2020jpy} and further developed in \cite{Alfimov:2026acp}, where a general method to generate the sets of screenings for difference deformations of $OSp(N|2m)$ sigma models was presented. The first difference is that the underlying coset CFT is $\frac{\mathfrak{osp}(N|2m)_{w(b^2)}}{\mathfrak{osp}(N-1|2m)_{w(b^2)}}$, where $w(b^2)$ is some level depending on the continuous parameter $b^2$. As in the case of the deformed $O(N)$ sigma models, it is essential to study the properties of the integrable deformations of the mentioned coset CFT. Based on it, we are going to write down as many dual Toda theories for as many different deformations as we can. To achieve this goal we will compare the Wakimoto screening charges appearing in the UV limit of the sigma models actions on one hand and calculate the $S$-matrix from Toda-type Lagrangians , checking their coincidence with the known trigonometric solutions of the Yang-Baxter equation on the other hand.

This paper is organized as follows. In section \bref{sec:diagrams} we briefly explain the emergence of the systems of screening charges corresponding to the coset CFTs of $\frac{\widehat{\mathfrak{osp}}(N|2m)_w}{\widehat{\mathfrak{osp}}(N-1|2m)_w}$ type and how they could be obtained from the $\frac{\widehat{\mathfrak{so}}(N)_w}{\widehat{\mathfrak{so}}(N-1)_w}$ by the so-called ``blow-up'' or the injection transformation. Using these diagrams, in the section \bref{sec:btozero} we construct integrable Toda-type field theories dual to $OSp(2n+1|2)$ sigma models in the weak-coupling ($b\rightarrow0$) regime for all except for $3$ screening diagrams for each $n$. In the section \bref{sec:btoinfty} we consider different $\eta$-deformations of $OSp(2n+1|2)$ sigma models, study their UV limits and show that they are consistent with the systems of screening charges describing them as integrable field theories. The section \bref{sec:S-matrix} is devoted to the comparison of the exact triginometric solution of the Yang-Baxter equation associated with the quantum ($q$-deformed version) $OSp(N|2m)$ symmetry, with the perturbative $S$-matrix calculated from the Toda-type Lagrangians dual to the $\eta$-deformed sigma models in question. In the section \bref{sec:Conclusions} we briefly outline the obtained results.









\section{The diagrams and injections}
\label{sec:diagrams}

We consider CFTs which (in addition to the conformal symmetry) exhibit an additional symmetry associated with the currents $W_s(z)$ of integer spin $s$. The interaction in such a theory is defined by a set of screening operators of the form $e^{(\boldsymbol{\alpha}_{r}\cdot\boldsymbol{\varphi}(\xi))}$ such as 
\begin{equation}\label{comm-cond}
  \oint_{\mathcal{C}_{z}} d\xi \, e^{(\boldsymbol{\alpha}_{r}\cdot\boldsymbol{\varphi}(\xi))}W_{s}(z)=0\quad\text{for all}\quad r=1,\dots,N~,
\end{equation}
where $\mathcal{C}_{z}$ is the contour encircling the point $z$.

The constructing of the integrable $OSP(2n+1|2)$ theory starts from a $\frac{\widehat{\mathfrak{so}}(2n+1)_{w}}{\widehat{\mathfrak{so}}(2n)_{w}}$ CFT which exhibits the non-trivial current of spin 4 \cite{Litvinov:2016mgi, Litvinov:2018bou, Fateev:2018yos}. In this case, the roots $\boldsymbol{\alpha}_r, r = \overline{1,2n}$ are fermionic ($(\boldsymbol{\alpha}_r \cdot \boldsymbol{\alpha}_r) = -1$) and form so-called balalaika diagram \cite{Litvinov:2018bou}
\begin{equation}\label{diagram-O(2n+1)}
\begin{picture}(300,100)(220,80)
    \Thicklines
    \unitlength 5pt
    \put(48,32){\circle{2}}
    \put(48,18){\circle{2}}
    \put(54.4,24,4){\line(-1,-1){7}}
    \put(54.4,25,6){\line(-1,1){7}}
    \put(47.4,31.4){\line(1,1){1.2}}
    \put(47.4,18.6){\line(1,-1){1.2}}
    \put(48,19){\line(0,1){12}}
    \put(55,25){\circle{2}}
    \put(54.4,24,4){\line(1,1){1.2}}
    \put(54.4,25,6){\line(1,-1){1.2}}
    \put(66,25){\line(1,0){8}}
    \put(56,25){\line(1,0){8}}
    \put(65,25){\circle{2}}
    \put(64.4,24,4){\line(1,1){1.2}}
    \put(64.4,25,6){\line(1,-1){1.2}}
    \put(75,25){\circle{2}}
    \put(74.4,24,4){\line(1,1){1.2}}
    \put(74.4,25,6){\line(1,-1){1.2}}
    \put(76,25){\line(1,0){2}}
    \put(80,25){\circle{.2}}
    \put(81,25){\circle{.2}}
    \put(82,25){\circle{.2}}
    \put(83,25){\circle{.2}}
    \put(84,25){\circle{.2}}
    \put(85,25){\circle{.2}}
    \put(87,25){\line(1,0){2}}
    \put(90,25){\circle{2}}
    \put(89.4,24,4){\line(1,1){1.2}}
    \put(89.4,25,6){\line(1,-1){1.2}}
    \put(91,25){\line(1,0){8}}
    \put(100,25){\circle{2}}
    \put(99.4,24,4){\line(1,1){1.2}}
    \put(99.4,25,6){\line(1,-1){1.2}}
    \put(51.5,20){$\scriptstyle{-b^{2}}$}
    \put(51.5,29){$\scriptstyle{-b^{2}}$}
    \put(43,24.7){$\scriptstyle{1+2b^{2}}$}
    \put(58.5,22.5){$\scriptstyle{1+b^{2}}$}
    \put(93.5,22.5){$\scriptstyle{1+b^{2}}$}
    \put(69,22.5){$\scriptstyle{-b^{2}}$}
    \put(45.5,16){$\scriptstyle{\boldsymbol{\alpha}_{1}}$}
    \put(45.5,33.5){$\scriptstyle{\boldsymbol{\alpha}_{2}}$}
     \put(54.3,27){$\scriptstyle{\boldsymbol{\alpha}_{3}}$}
     \put(64,27){$\scriptstyle{\boldsymbol{\alpha}_{4}}$}
     \put(74,27){$\scriptstyle{\boldsymbol{\alpha}_{5}}$}
      \put(88.6,27){$\scriptstyle{\boldsymbol{\alpha}_{2n-1}}$}
     \put(98.6,27){$\scriptstyle{\boldsymbol{\alpha}_{2n}}$}
  \end{picture}
\end{equation}
where
\begin{equation}\label{vectors-O(2n+1)-conformal}
\begin{aligned}
&  \boldsymbol{\alpha}_{1}=b\boldsymbol{E}_{1}+i\beta\boldsymbol{e}_{1} ~,\qquad && \boldsymbol{\alpha}_{2}=b\boldsymbol{E}_{1}-i\beta\boldsymbol{e}_{1}~,\\
&   \boldsymbol{\alpha}_{2k-1}=-b\boldsymbol{E}_{k-1}+i\beta\boldsymbol{e}_{k}~,\qquad  &&
\boldsymbol{\alpha}_{2k}=b\boldsymbol{E}_{k}-i\beta\boldsymbol{e}_{k}~,\qquad k=2,\dots,n~,
\end{aligned}
\end{equation}
a set of vectors $(\boldsymbol{E}_{i},\boldsymbol{e}_{i})$, $i=1,\dots,n$ forms an orthonormal basis of $\mathbb{R}^{2n}$. 

The extended symmetry of the theory is described by the $W$-algebra which can be realized not only in terms of screening operators, associated with roots \eqref{vectors-O(2n+1)-conformal}, but also in terms of dressed screenings \cite{Litvinov:2018bou} 
\be
\boldsymbol{\beta}_{k, k+1} = \frac{2 (\boldsymbol{\alpha}_k + \boldsymbol{\alpha}_{k+1}) }{(\boldsymbol{\alpha}_k + \boldsymbol{\alpha}_{k+1})^2}. 
\ee In contrast to the usual screenings $\mathcal{S}=\oint dz\,e^{(\boldsymbol{\alpha}_{k}\cdot\boldsymbol{\varphi})}$, they have the form
\be
\mathcal{S}_{B}=\oint dz\,(\boldsymbol{\alpha}_{k}\cdot\partial\boldsymbol{\varphi})e^{(\boldsymbol{\beta}_{k, k+1}\cdot\boldsymbol{\varphi})}. 
\ee
It is also worth noticing that the above-mentioned CFTs (as well as their integrable deformations) can be constructed using the different principles, see \cite{Alfimov:2026acp}.

The CFTs with the $\frac{\widehat{\mathfrak{osp}}(N|2m)_w}{\widehat{\mathfrak{osp}}(N-1|2m)_w}$ symmetry can be found from $\frac{\widehat{\mathfrak{so}}(N)_w}{\widehat{\mathfrak{so}}(N-1)_w}$ CFTs by applying the injection transformation \cite{Alfimov:2020jpy}. We describe it in detail below, here is important that  the injection transformation  can be applied to  different roots in the diagram \eqref{diagram-O(2n+1)}, leaving us with several $\frac{\widehat{\mathfrak{osp}}(N|2m)_w}{\widehat{\mathfrak{osp}}(N-1|2m)_w}$ CFTs. But, as it was shown in \cite{Alfimov:2026acp}, these CFTs are related by the flip transformation \cite{bershtein2018plane, Litvinov:2016mgi}.

Regarding the integrable $\frac{\widehat{\mathfrak{osp}}(N|2m)_w}{\widehat{\mathfrak{osp}}(N-1|2m)_w}$ theories they can be obtained by perturbing the $\frac{\widehat{\mathfrak{osp}}(N|2m)_w}{\widehat{\mathfrak{osp}}(N-1|2m)_w}$ CFTs, but the perturbations differ for two regimes: $b\rightarrow0$ and $b\rightarrow\infty$. For the first case, we perturb the  $\frac{\widehat{\mathfrak{osp}}(N|2m)_w}{\widehat{\mathfrak{osp}}(N-1|2m)_w}$ CFTs by the root 
\be
\label{cper}
\boldsymbol{\alpha}_{2n+1}=-b\boldsymbol{E}_{n}-i\beta\boldsymbol{e}_{n},
\ee which behaves well in the limit $b\rightarrow0$. For the second case, one needs to consider the screening operators $\boldsymbol{\beta}_{k, k+1}$ as a perturbation. 

\paragraph{The injection ("blow-up") transformation.}

Here we  describe in details the injection ("blow-up") transformation ($\mathfrak{J}_{\boldsymbol{\alpha}}$) introduces in \cite{Alfimov:2020jpy}. We present how the transformation acts on any odd root $\boldsymbol{\alpha}_{2i+1}, i = \overline{0,n}$, for even roots the construction works in the same way. 

We distinguish three groups of the roots $\boldsymbol{\alpha}_i$: the first one contains all the roots in the middle of the diagram $\boldsymbol{\alpha}_{2k+1}, k = \overline{2,n-1}$ which are connected only with neighbors, the second one - two "near the boundary" roots  $\boldsymbol{\alpha}_3$ and $\boldsymbol{\alpha}_{2n-1}$, which are connected to the three other roots and the third group -  two boundary roots $\boldsymbol{\alpha}_1$ and $\boldsymbol{\alpha}_{2n+1}$. Originally, in \cite{Alfimov:2020jpy} the injection transformation was described only for the first group. 

The injection transformation for the first group works as follows. We take one root $\boldsymbol{\alpha}_{2k+1}$ and replace it with the pair of  fermionic roots, depending on the new basis vector $\boldsymbol{\epsilon}$
\begin{equation}\label{blow-up-transformationm}
   \boldsymbol{\alpha}_{2k+1}=-b\boldsymbol{E}_{k}+i\beta\boldsymbol{e}_{k+1}\overset{\mathfrak{J}_{\boldsymbol{\alpha}}}{\longrightarrow} \{\boldsymbol{\beta}^{(k)}_{1},\boldsymbol{\beta}^{(k)}_{2}\}=
   \Big\{-\frac{1}{b}\boldsymbol{E}_{k}+\frac{i\beta}{b}\boldsymbol{\epsilon},~\frac{ib}{\beta}\boldsymbol{\epsilon}-\frac{i}{\beta}\boldsymbol{e}_{k+1}\Big\}~.
\end{equation}
The injection of the root $\boldsymbol{\alpha}_{2k+1}$ changes only the part of the diagram between $\boldsymbol{\alpha}_{2k}$ and $\boldsymbol{\alpha}_{2k+2}$ and can be graphically represented as follows 
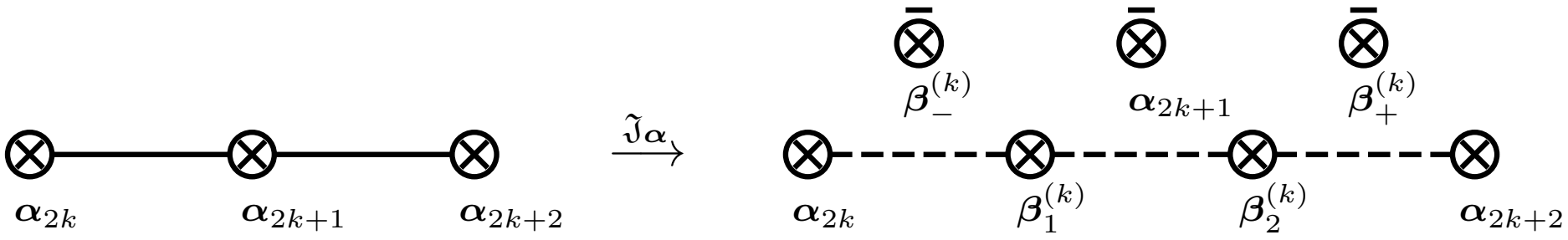
\begin{equation}\label{Blow-up-picture-middle}
\begin{picture}(300,40)(250,122)
    \Thicklines
    \unitlength 5pt 
    \put(45,25){\circle{2}}
    \put(55,25){\circle{2}}
    \put(46,25){\line(1,0){8}}
    \put(44.4,24,4){\line(1,1){1.2}}
    \put(44.4,25,6){\line(1,-1){1.2}}
    \put(54.4,24,4){\line(1,1){1.2}}
    \put(54.4,25,6){\line(1,-1){1.2}}
    \put(64.4,24,4){\line(1,1){1.2}}
    \put(64.4,25,6){\line(1,-1){1.2}}
    \put(65,25){\circle{2}}
    \put(56,25){\line(1,0){8}}
    \put(44.3,22){$\scriptstyle{\boldsymbol{\alpha}_{2k}}$}
    \put(54.5,22){$\scriptstyle{\boldsymbol{\alpha}_{2k+1}}$}
    \put(64.3,22){$\scriptstyle{\boldsymbol{\alpha}_{2k+2}}$}
     \put(71,24.5){$\overset{\mathfrak{J}_{\boldsymbol{\alpha}}}{\longrightarrow}$}
     \put(80,25){\circle{2}}
     \put(79.4,24,4){\line(1,1){1.2}}
     \put(79.4,25,6){\line(1,-1){1.2}}
     \put(81,25){\line(1,0){1}}
     \put(82.4,25){\line(1,0){1}}
     \put(83.8,25){\line(1,0){1}}
     \put(85.2,25){\line(1,0){1}}
     \put(86.6,25){\line(1,0){1}}
     \put(88,25){\line(1,0){1}}
     \put(90,25){\circle{2}}
     \put(89.4,24,4){\line(1,1){1.2}}
     \put(89.4,25,6){\line(1,-1){1.2}}
     \put(91,25){\line(1,0){1}}
     \put(92.4,25){\line(1,0){1}}
     \put(93.8,25){\line(1,0){1}}
     \put(95.2,25){\line(1,0){1}}
     \put(96.6,25){\line(1,0){1}}
     \put(98,25){\line(1,0){1}}
     \put(100,25){\circle{2}}
     \put(99.4,24,4){\line(1,1){1.2}}
     \put(99.4,25,6){\line(1,-1){1.2}}
     \put(101,25){\line(1,0){1}}
     \put(102.4,25){\line(1,0){1}}
     \put(103.8,25){\line(1,0){1}}
     \put(105.2,25){\line(1,0){1}}
     \put(106.6,25){\line(1,0){1}}
     \put(108,25){\line(1,0){1}}
     \put(110,25){\circle{2}}
     \put(109.4,24,4){\line(1,1){1.2}}
     \put(109.4,25,6){\line(1,-1){1.2}} 
     \put(79.3,22){$\scriptstyle{\boldsymbol{\alpha}_{2k}}$}
    \put(89.4,22){$\scriptstyle{\boldsymbol{\beta}^{(k)}_{1}}$}
     \put(99.4,22){$\scriptstyle{\boldsymbol{\beta}^{(k)}_{2}}$}
    \put(109.3,22){$\scriptstyle{\boldsymbol{\alpha}_{2k+2}}$}
    \put(85,30){\circle{2}}
    \put(84.4,31.5){\line(1,0){1.2}}
    \put(84.4,29,4){\line(1,1){1.2}}
    \put(84.4,30,6){\line(1,-1){1.2}}
    \put(84.3,27){$\scriptstyle{\boldsymbol{\beta}^{(k)}_{-}}$}
    \put(95,30){\circle{2}}
    \put(94.4,31.5){\line(1,0){1.2}}
    \put(94.4,29,4){\line(1,1){1.2}}
    \put(94.4,30,6){\line(1,-1){1.2}}
    \put(94.4,27){$\scriptstyle{\boldsymbol{\alpha}_{2k+1}}$}
    \put(105,30){\circle{2}}
    \put(104.4,31.5){\line(1,0){1.2}}
    \put(104.4,29,4){\line(1,1){1.2}}
    \put(104.4,30,6){\line(1,-1){1.2}}
    \put(104.3,27){$\scriptstyle{\boldsymbol{\beta}^{(k)}_{+}}$}
  \end{picture}
     \vspace{8mm}
\end{equation}
where the dressed fermionic screenings are 
\begin{equation}
   \boldsymbol{\beta}^{(k)}_{-}=\frac{i}{\beta}\boldsymbol{e}_{k}-\frac{ib}{\beta}\boldsymbol{\epsilon},\qquad   \boldsymbol{\beta}^{(k)}_{+}=\frac{1}{b}\boldsymbol{E}_{k}-\frac{i\beta}{b}\boldsymbol{\epsilon}.
\end{equation}

We see that for such a transformation the "injected" root $\boldsymbol{\alpha}_{2k+1}$ becomes the dressed screenings for the pair $\{\boldsymbol{\beta}^{(k)}_{1},\boldsymbol{\beta}^{(k)}_{2}\}$. 

The injection transformation for the second group of the root $\boldsymbol{\alpha}_3$ and $\boldsymbol{\alpha}_{2n-1}$ is more tricky. We describe it for the first one, and for the second one it will be the same, but mirrored. 

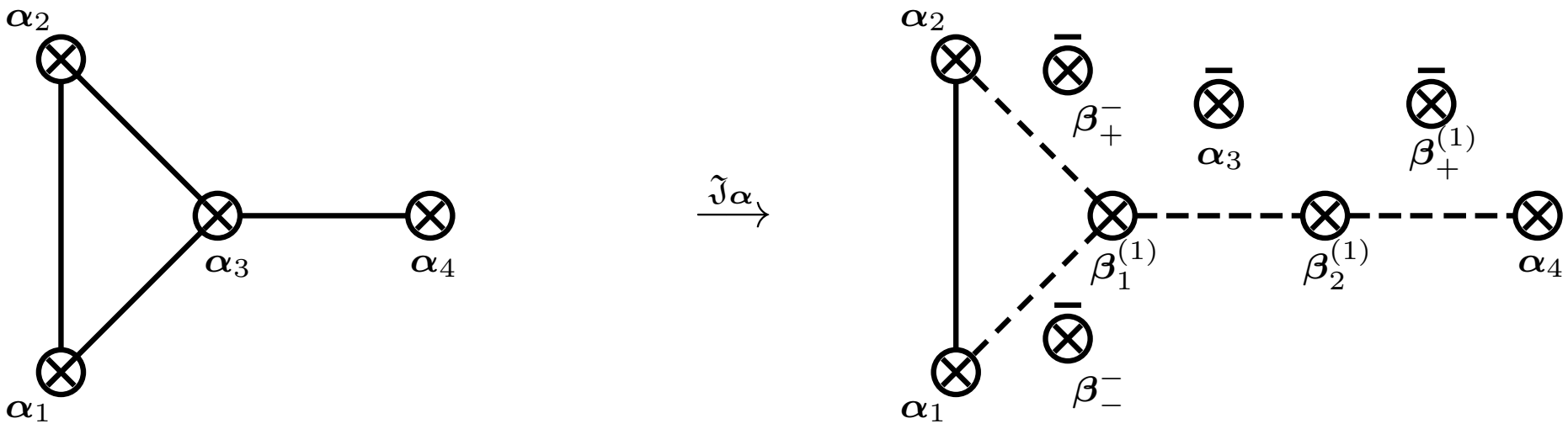
\begin{equation}
\begin{picture}(300,90)(275,88)
    \Thicklines
    \unitlength 5pt
\put(54.4,24,4){\line(-1,-1){7}}
    \put(54.4,25,6){\line(-1,1){7}}
   
    \put(48,32){\circle{2}}
    \put(48,18){\circle{2}}
     \put(47.4,31.4){\line(1,1){1.2}}
    \put(47.4,18.6){\line(1,-1){1.2}}
    \put(48.6,31.4){\line(-1,1){1.2}}
    \put(48.6,18.6){\line(-1,-1){1.2}}

    \put(48,19){\line(0,1){12}}

    \put(55,25){\circle{2}}
    \put(54.4,24,4){\line(1,1){1.2}}
    \put(54.4,25,6){\line(1,-1){1.2}}
   
    \put(56,25){\line(1,0){7.5}}
    
    \put(64.5,25){\circle{2}}
    \put(63.9,24,4){\line(1,1){1.2}}
    \put(63.9,25,6){\line(1,-1){1.2}}
   
    \put(45.5,16){$\scriptstyle{\boldsymbol{\alpha}_{1}}$}
    \put(45.5,33.5){$\scriptstyle{\boldsymbol{\alpha}_{2}}$}
     \put(54.4,22.5){$\scriptstyle{\boldsymbol{\alpha}_{3}}$}
     \put(63.6,22.5){$\scriptstyle{\boldsymbol{\alpha}_{4}}$}
    
    \put(76.25,24.5){$\overset{\mathfrak{J}_{\boldsymbol{\alpha}}}{\longrightarrow}$}

\put(93.0,31.5){\circle{2}}
\put(92.4,33){\line(1,0){1.2}}
\put(92.4, 30,9){\line(1,1){1.2}}
\put(92.4,32.1){\line(1,-1){1.2}}
\put(93.2,28.8){$\scriptstyle{\boldsymbol{\beta}^{-}_{+}}$}

\put(93.0,19.5){\circle{2}}
\put(92.4,21){\line(1,0){1.2}}
\put(92.4,18,9){\line(1,1){1.2}}
\put(92.4,20.1){\line(1,-1){1.2}}
\put(93.2,16.7){$\scriptstyle{\boldsymbol{\beta}^{-}_{-}}$} 

    \put(88,32){\circle{2}}
    \put(88,18){\circle{2}}
    \put(87.4,31.4){\line(1,1){1.2}}
    \put(87.4,32.6){\line(1,-1){1.2}}
    \put(87.4,18.6){\line(1,-1){1.2}}
    \put(87.4,17,4){\line(1,1){1.2}}
    \put(88,19){\line(0,1){12}}

    \put(94.4,24,4){\line(-1,-1){0.6}}
    \put(93.4,23,4){\line(-1,-1){0.6}}
    \put(92.4,22,4){\line(-1,-1){0.6}}
    \put(91.4,21,4){\line(-1,-1){0.6}}
    \put(90.4,20,4){\line(-1,-1){0.6}}
    \put(89.4,19,4){\line(-1,-1){0.6}}
    
    \put(94.4,25,6){\line(-1,1){0.6}}
    \put(93.4,26,6){\line(-1,1){0.6}}
    \put(92.4,27,6){\line(-1,1){0.6}}
    \put(91.4,28,6){\line(-1,1){0.6}}
    \put(90.4,29,6){\line(-1,1){0.6}}
    \put(89.4,30,6){\line(-1,1){0.6}}

    \put(95,25){\circle{2}}
    \put(94.4,24,4){\line(1,1){1.2}}
    \put(94.4,25,6){\line(1,-1){1.2}}
    \put(94,22.2){$\scriptstyle{\boldsymbol \beta}^{(1)}_{1}$}

    \put(103.5,22.2){$\scriptstyle{\boldsymbol \beta}^{(1)}_{2}$}
    
    \put(96,25){\line(1,0){1.0}}
    \put(97.4,25){\line(1,0){1.0}}
    \put(98.8,25){\line(1,0){1.0}}
    \put(100.2,25){\line(1,0){1.0}}
    \put(101.6,25){\line(1,0){1.0}}
    \put(103,25){\line(1,0){0.6}}

    \put(99.75,30){\circle{2}}
    \put(99.15,30.6){\line(1,-1){1.2}}
    \put(99.15,29.4){\line(1,1){1.2}}
    \put(99.15,31.5){\line(1,0){1.2}}
    \put(98.75,27.3){$\scriptstyle{\boldsymbol \alpha}_{3}$}
   
    \put(109.25,30){\circle{2}}
    \put(108.65,30.6){\line(1,-1){1.2}}
    \put(108.65,29.4){\line(1,1){1.2}}
    \put(108.65,31.5){\line(1,0){1.2}}
    \put(108.25,27.3){$\scriptstyle{\boldsymbol \beta}^{(1)}_{+}$}

    \put(104.5,25){\circle{2}}
    \put(103.9,24,4){\line(1,1){1.2}}
    \put(103.9,25,6){\line(1,-1){1.2}}

    \put(105.5,25){\line(1,0){1.0}}
    \put(106.9,25){\line(1,0){1.0}}
    \put(108.3,25){\line(1,0){1.0}}
    \put(109.8,25){\line(1,0){1.0}}
    \put(111.2,25){\line(1,0){1.0}}
    \put(112.6,25){\line(1,0){0.5}}

    \put(114,25){\circle{2}}
    \put(113.4,24,4){\line(1,1){1.2}}
    \put(113.4,25,6){\line(1,-1){1.2}}
   
    \put(85.5,16){$\scriptstyle{\boldsymbol{\alpha}_{1}}$}
    \put(85.5,33.5){$\scriptstyle{\boldsymbol{\alpha}_{2}}$}
     \put(113.1,22.5){$\scriptstyle{\boldsymbol{\alpha}_{4}}$}
  \end{picture}
  \vspace{8mm}
\end{equation}
We see that here we again replace the root $\boldsymbol{\alpha}_3$ by the pair of new roots $\{\boldsymbol{\beta}^{(1)}_1,\boldsymbol{\beta}^{(1)}_2\}$ so the injected root becomes the dressed fermionic screening for them. The difference with the previous case is that the new root $\boldsymbol{\beta}^{(1)}_1$ connects with both roots $\boldsymbol{\alpha}_1$ and $\boldsymbol{\alpha}_2$, which leads to the appearance of two dressed fermionic screenings  $\boldsymbol{\beta}^{-}_{\pm}$ instead of one. leads to the appearance of two dressed fermionic screenings The screenings are given by 
\be
\boldsymbol{\beta}_{-}^{\pm}=\pm\frac{i}{\beta}\boldsymbol{e}_{1}-\frac{ib}{\beta}\boldsymbol{\epsilon}, \qquad \boldsymbol{\beta}^{(1)}_{+} = \frac{1}{b}\boldsymbol{E}_{1}-\frac{i\beta}{b}\boldsymbol{\epsilon}, 
\ee
and $\{\boldsymbol{\beta}^{(1)}_{1},\boldsymbol{\beta}^{(1)}_{2} \}$ are determined by \eqref{blow-up-transformationm} for $k=1$.

For the third group of roots $\boldsymbol{\alpha}_1$ and $\boldsymbol{\alpha}_{2n+1}$ we claim that the injection transformation has to be supplemented by the flip transformation \cite{bershtein2018plane, Litvinov:2016mgi} which leads to the following sequence 
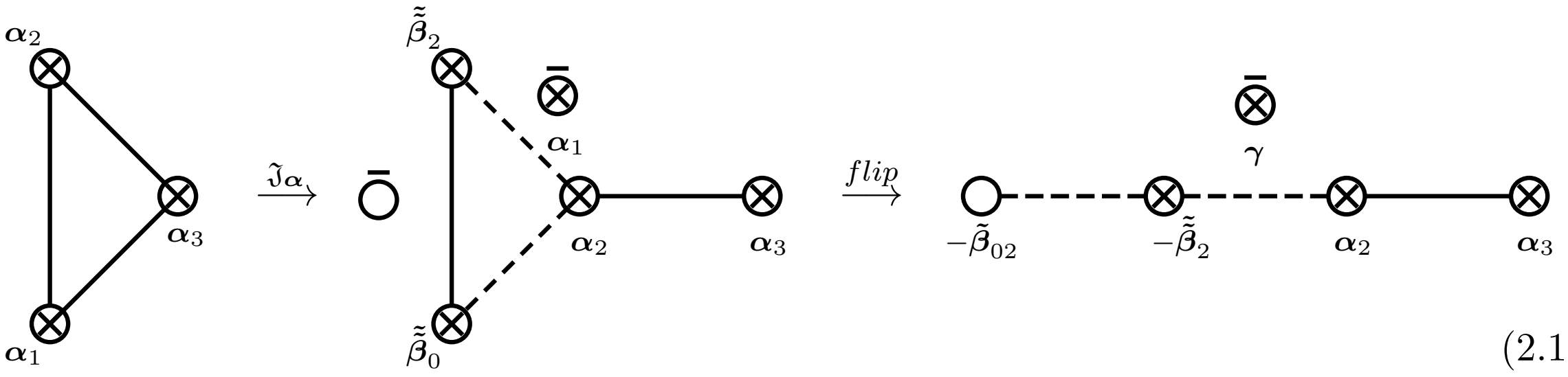
\vspace{4mm}
\begin{equation}\label{OSP(5|2)-new-new}
\begin{picture}(250,90)(125,80)
\Thicklines
\unitlength 5pt
    \put(14.4,24,4){\line(-1,-1){7}}
    \put(14.4,25,6){\line(-1,1){7}}
   
    \put(8,32){\circle{2}}
    \put(8,18){\circle{2}}
    \put(7.4,31.4){\line(1,1){1.2}}
    \put(7.4,18.6){\line(1,-1){1.2}}
    \put(8.6,31.4){\line(-1,1){1.2}}
    \put(8.6,18.6){\line(-1,-1){1.2}}

    \put(8,19){\line(0,1){12}}

    \put(15,25){\circle{2}}
    \put(14.4,24,4){\line(1,1){1.2}}
    \put(14.4,25,6){\line(1,-1){1.2}}

    \put(5.5,16){$\scriptstyle{\boldsymbol{\alpha}_{1}}$}
    \put(5.5,33.5){$\scriptstyle{\boldsymbol{\alpha}_{2}}$}
    \put(14.4,22.5){$\scriptstyle{\boldsymbol{\alpha}_{3}}$}

     \put(19.2,24.5){$\overset{\mathfrak{J}_{\boldsymbol{\alpha}}}{\longrightarrow}$}
    \put(30,32){\circle{2}}
    \put(30,18){\circle{2}}
    \put(29.4,31.4){\line(1,1){1.2}}
    \put(29.4,32.6){\line(1,-1){1.2}}
    \put(29.4,17.4){\line(1,1){1.2}}
    \put(29.4,18.6){\line(1,-1){1.2}}
    \put(30,19){\line(0,1){12}}
    \put(36.4,24,4){\line(-1,-1){0.6}}
    \put(35.4,23,4){\line(-1,-1){0.6}}
    \put(34.4,22,4){\line(-1,-1){0.6}}
    \put(33.4,21,4){\line(-1,-1){0.6}}
    \put(32.4,20,4){\line(-1,-1){0.6}}
    \put(31.4,19,4){\line(-1,-1){0.6}}

\put(35.8,30.5){\circle{2}}
\put(35.2,29,9){\line(1,1){1.2}}
\put(35.2,31.1){\line(1,-1){1.2}}
\put(35.2,32){\line(1,0){1.2}}
\put(35.2,27.5){$\scriptstyle{\boldsymbol{\alpha}_1}$}

    \put(36.4,25,6){\line(-1,1){0.6}}
    \put(35.4,26,6){\line(-1,1){0.6}}
    \put(34.4,27,6){\line(-1,1){0.6}}
    \put(33.4,28,6){\line(-1,1){0.6}}
    \put(32.4,29,6){\line(-1,1){0.6}}
    \put(31.4,30,6){\line(-1,1){0.6}}
    \put(37,25){\circle{2}}
    \put(36.4,24,4){\line(1,1){1.2}}
    \put(36.4,25,6){\line(1,-1){1.2}}
    \put(38,25){\line(1,0){8}}
    \put(47,25){\circle{2}}
    \put(46.4,24,4){\line(1,1){1.2}}
    \put(46.4,25,6){\line(1,-1){1.2}}
    \put(26,24.8){\circle{2}}
    \put(25.4,26.3){\line(1,0){1.2}}

    \put(27.5,16){$\scriptstyle{\boldsymbol{\tilde{ \tilde \beta}}_{0}}$}
    \put(27.5,33.5){$\scriptstyle{\boldsymbol{\tilde{\tilde \beta}}_{2}}$}
    \put(36.5,22){$\scriptstyle{\boldsymbol{\alpha}_{2}}$}
    \put(46.3,22){$\scriptstyle{\boldsymbol{\alpha}_{3}}$}
    \put(51.2,24.5){$\overset{flip}{\longrightarrow}$}
\put(79,25){\circle{2}}
\put(78.4,24,4){\line(1,1){1.2}}
\put(78.4,25,6){\line(1,-1){1.2}}
\put(80,25){\line(1,0){8}}
\put(89,25){\circle{2}}
\put(88.4,24,4){\line(1,1){1.2}}
\put(88.4,25,6){\line(1,-1){1.2}}
\put(69,25){\circle{2}}
\put(68.4,24,4){\line(1,1){1.2}}
\put(68.4,25,6){\line(1,-1){1.2}}
\put(70,25){\line(1,0){1}}
\put(71.4,25){\line(1,0){1}}
\put(72.8,25){\line(1,0){1}}
\put(74.2,25){\line(1,0){1}}
\put(75.6,25){\line(1,0){1}}
\put(77,25){\line(1,0){1}}

\put(78.3,22){$\scriptstyle{\boldsymbol{\alpha}_{2}}$}
\put(88.3,22){$\scriptstyle{\boldsymbol{\alpha}_{3}}$}
\put(68.3,22){$\scriptstyle-{\boldsymbol{\tilde{\tilde\beta}}_{2}}$}

\put(74,30){\circle{2}}
\put(73.4,29,4){\line(1,1){1.2}}
\put(73.4,30,6){\line(1,-1){1.2}}
\put(73.4,31.5){\line(1,0){1.2}}
\put(73.4,27){$\scriptstyle{\boldsymbol{\gamma}}$}

\put(59,25){\circle{2}}
\put(60,25){\line(1,0){1}}
\put(61.4,25){\line(1,0){1}}
\put(62.8,25){\line(1,0){1}}
\put(64.2,25){\line(1,0){1}}
\put(65.6,25){\line(1,0){1}}
\put(67.0,25){\line(1,0){1}}
\put(57,22){$\scriptstyle{-\boldsymbol{\tilde \beta}_{02}}$}
\end{picture}
\end{equation}
where
\be
\label{str}
\boldsymbol{\tilde{\tilde{\beta}}}_0 = -\frac{i}{\beta} \boldsymbol{e}_1 - \frac{i b}{\beta} \boldsymbol{\epsilon}\;, \quad \boldsymbol{\tilde{\tilde{\beta}}}_2 = -\frac{i}{\beta} \boldsymbol{e}_1 + \frac{i b}{\beta} \boldsymbol{\epsilon}\;, \quad \boldsymbol{\gamma} = \frac{\boldsymbol{E}_1}{b} - \frac{i \beta}{b} \boldsymbol{\epsilon}, \quad \boldsymbol{\tilde \beta}_{02} = -\frac{i\beta}{b} \boldsymbol{\epsilon}. 
\ee
Here a few comments are in order. In the fist step we introduce the screenings $\boldsymbol{\tilde{\tilde{\beta}}}_0$ and $\boldsymbol{\tilde{\tilde{\beta}}}_2$  so the screening associated with $\boldsymbol{\alpha}_1$ becomes the dressed. On the second step, we perform the flip transformation in the following way: in \eqref{OSP(5|2)-new-new} we take the root $\boldsymbol{\tilde{\tilde {\beta}}}_2$ \eqref{str} and consider the flip transformation which prescribes  $\boldsymbol{\tilde{\tilde {\beta}}}_2 \rightarrow \boldsymbol{\tilde{\tilde {\beta}}}^{f}_2 = - \boldsymbol{\tilde{\tilde {\beta}}}_2$ and $\boldsymbol{\tilde{\tilde {\beta}}}_0 \rightarrow \boldsymbol{\tilde{\tilde {\beta}}}_2 + \boldsymbol{\tilde{\tilde {\beta}}}_0$. But, instead of taking roots $\boldsymbol{\tilde{\tilde {\beta}}}^f_2$ and $\boldsymbol{\tilde{\tilde {\beta}}}^f_0$, we take $\boldsymbol{\tilde{\tilde {\beta}}}^f_2$ and $-\boldsymbol{\tilde{\beta}}_{02}$, but the latter becomes the undressed screening after the flip.

To conclude, let us discuss the general way to construct the diagram, which describes the integrable $\frac{\widehat{\mathfrak{osp}}(N|2m)_w}{\widehat{\mathfrak{osp}}(N-1|2m)_w}$ theory. For a such theory, we have $2n+1$ different injections, which change a certain part of the diagram \eqref{diagram-O(2n+1)} perturbed by \eqref{cper} in a way we described. The other parts of the diagram remain the same.

\section{The weak-coupling  ($b\rightarrow 0$)  regime}
\label{sec:btozero}

In this section, we construct integrable $OSp(2n+1|2)$ field (Toda-type) theories based on the diagrams introduced in Section \bref{sec:diagrams}. These renormalizable theories generalize affine $B^\vee(n-1)$ Toda theories \cite{Zamolodchikov:1989hfa, Braden:1989bu} by incorporating fermionic degrees of freedom.

The construction proceeds in several steps. First, we select a diagram and identify the interaction terms in terms of screening operators that remain well-defined in the weak-coupling limit $b\to 0$. In the cases considered below, these screening operators are associated with the roots $\boldsymbol{\alpha}_i$, $i=\overline{1,2n+1}$, of the chosen diagram. Depending on the diagram, the corresponding screenings can be either dressed or undressed. 

Next, we fermionize a subset of the bosonic fields following the prescription of \cite{Alfimov:2020jpy}. This yields Lagrangians written in terms of fields that are suitable for the analysis of factorized scattering, which is the subject of Section \bref{sec:S-matrix} and Appendix \bref{sec:Perturbative-S-matrix}. The resulting Lagrangians generally require additional counterterms to ensure a regular ultraviolet behavior. We determine these counterterms, present the corresponding renormalized Lagrangians, and discuss their properties.

We begin with the $OSp(5|2)$ and $OSp(7|2)$ theories, considered in subsections \bref{sec:btozero52} and \bref{sec:btozero72}, respectively. We then use these examples to formulate the general construction for $OSp(2n+1|2)$ in subsection \bref{sec:btozero2n+1_2}.

\subsection{The weak-coupling Lagrangians for $OSp(5|2)$}
\label{sec:btozero52}

The $OSp(5|2)$ case was previously studied in \cite{Alfimov:2020jpy}, but only one weak-coupling Lagrangian was presented. Here we extend that analysis by considering all  the diagrams introduced in the previous section.

\begin{figure}[H]
  \centering
\begin{minipage}{.5\textwidth}
        \begin{picture}(200,100)(125,80)
\Thicklines
\unitlength 5pt
\put(32,32){\circle{2}}
\put(32,18){\circle{2}}
\put(31.4,31.4){\line(1,1){1.2}}
\put(31.4,32.6){\line(1,-1){1.2}}
\put(31.4,17.4){\line(1,1){1.2}}
\put(31.4,18.6){\line(1,-1){1.2}}
\put(32,19){\line(0,1){12}}
\put(38.4,24,4){\line(-1,-1){0.6}}
\put(37.4,23,4){\line(-1,-1){0.6}}
\put(36.4,22,4){\line(-1,-1){0.6}}
\put(35.4,21,4){\line(-1,-1){0.6}}
\put(34.4,20,4){\line(-1,-1){0.6}}
\put(33.4,19,4){\line(-1,-1){0.6}}
\put(38.4,25,6){\line(-1,1){0.6}}
\put(37.4,26,6){\line(-1,1){0.6}}
\put(36.4,27,6){\line(-1,1){0.6}}
\put(35.4,28,6){\line(-1,1){0.6}}
\put(34.4,29,6){\line(-1,1){0.6}}
\put(33.4,30,6){\line(-1,1){0.6}}

\put(39,25){\circle{2}}
\put(38.4,24,4){\line(1,1){1.2}}
\put(38.4,25,6){\line(1,-1){1.2}}

\put(40,25){\line(1,0){1}}
\put(41.4,25){\line(1,0){1}}
\put(42.8,25){\line(1,0){1}}
\put(44.2,25){\line(1,0){1}}
\put(45.6,25){\line(1,0){1}}
\put(47,25){\line(1,0){1}}

{\color{red}
\put(49,25){\circle{2}}
\put(48.4,24,4){\line(1,1){1.2}}
\put(48.4,25,6){\line(1,-1){1.2}}
}

\put(29.5,16){$\scriptstyle{\boldsymbol{\tilde{\beta}}_{0}}$}
\put(29.5,33.5){$\scriptstyle{\boldsymbol{\tilde{\beta}}_{2}}$}
\put(56.5,16){$\scriptstyle{\boldsymbol{\alpha}_{5}}$}
\put(56.5,33.5){$\scriptstyle{\boldsymbol{\alpha}_{4}}$}
\put(38.5,22){$\scriptstyle{\boldsymbol{\tilde \beta}_{1}}$}
\put(48.3,22){$\scriptstyle{\boldsymbol{\alpha}_{3}}$}
{\color{red}
\put(37.5,30.5){\circle{2}}
\put(36.9,32){\line(1,0){1.2}}
\put(36.9,29,9){\line(1,1){1.2}}
\put(36.9,31.1){\line(1,-1){1.2}}}
\put(37.4,27.8){$\scriptstyle{\boldsymbol{\alpha}_{2}}$}

{\color{red}
\put(37.5,20.5){\circle{2}}
\put(36.9,22){\line(1,0){1.2}}
\put(36.9,19,9){\line(1,1){1.2}}
\put(36.9,21.1){\line(1,-1){1.2}}}
\put(37.7,17.7){$\scriptstyle{\boldsymbol{\alpha}_{1}}$}

{\color{red}
\put(56,32){\circle{2}}
\put(56,18){\circle{2}}
\put(55.4,31.4){\line(1,1){1.2}}
\put(55.4,32.6){\line(1,-1){1.2}}
\put(55.4,17.4){\line(1,1){1.2}}
\put(55.4,18.6){\line(1,-1){1.2}}
}
\put(56,19){\line(0,1){12}}
\put(49.6,24,4){\line(1,-1){5}}
\put(50.6,23,4){\line(1,-1){0.6}}
\put(51.6,22,4){\line(1,-1){0.6}}
\put(52.6,21,4){\line(1,-1){0.6}}
\put(53.6,20,4){\line(1,-1){0.6}}
\put(54.6,19,4){\line(1,-1){0.6}}
\put(49.6,25,6){\line(1,1){5}}
\put(50.6,26,6){\line(1,1){0.6}}
\put(51.6,27,6){\line(1,1){0.6}}
\put(52.6,28,6){\line(1,1){0.6}}
\put(53.6,29,6){\line(1,1){0.6}}
\put(54.6,30,6){\line(1,1){0.6}}
\end{picture}    
    \end{minipage}%
    \begin{minipage}{0.5\textwidth}
       \begin{picture}(200,100)(125,80)
\Thicklines
\unitlength 5pt
{\color{red}
\put(32,32){\circle{2}}
\put(32,18){\circle{2}}
\put(31.4,31.4){\line(1,1){1.2}}
\put(31.4,32.6){\line(1,-1){1.2}}
\put(31.4,17.4){\line(1,1){1.2}}
\put(31.4,18.6){\line(1,-1){1.2}}
}

\put(32,19){\line(0,1){12}}
\put(38.4,24,4){\line(-1,-1){0.6}}
\put(37.4,23,4){\line(-1,-1){0.6}}
\put(36.4,22,4){\line(-1,-1){0.6}}
\put(35.4,21,4){\line(-1,-1){0.6}}
\put(34.4,20,4){\line(-1,-1){0.6}}
\put(33.4,19,4){\line(-1,-1){0.6}}
\put(38.4,25,6){\line(-1,1){0.6}}
\put(37.4,26,6){\line(-1,1){0.6}}
\put(36.4,27,6){\line(-1,1){0.6}}
\put(35.4,28,6){\line(-1,1){0.6}}
\put(34.4,29,6){\line(-1,1){0.6}}
\put(33.4,30,6){\line(-1,1){0.6}}
\put(39,25){\circle{2}}
\put(38.4,24,4){\line(1,1){1.2}}
\put(38.4,25,6){\line(1,-1){1.2}}

\put(40,25){\line(1,0){1}}
\put(41.4,25){\line(1,0){1}}
\put(42.8,25){\line(1,0){1}}
\put(44.2,25){\line(1,0){1}}
\put(45.6,25){\line(1,0){1}}
\put(47,25){\line(1,0){1}}
\put(49,25){\circle{2}}
\put(48.4,24,4){\line(1,1){1.2}}
\put(48.4,25,6){\line(1,-1){1.2}}

\put(29.5,16){$\scriptstyle{\boldsymbol{\alpha}_{1}}$}
\put(29.5,33.5){$\scriptstyle{\boldsymbol{\alpha}_{2}}$}
\put(56.5,16){$\scriptstyle{\boldsymbol{\alpha}_{5}}$}
\put(56.5,33.5){$\scriptstyle{\boldsymbol{\alpha}_{4}}$}
\put(38.3,22){$\scriptstyle{\boldsymbol{\beta}_{1}}$}
\put(48.3,22){$\scriptstyle{\boldsymbol{\beta}_{2}}$}

{\color{red}
\put(44,30){\circle{2}}
\put(43.4,31.5){\line(1,0){1.2}}
\put(43.4,29,4){\line(1,1){1.2}}
\put(43.4,30,6){\line(1,-1){1.2}}}
\put(43.4,27){$\scriptstyle{\boldsymbol{\alpha}_{3}}$}

{\color{red}
\put(56,32){\circle{2}}
\put(56,18){\circle{2}}
\put(55.4,31.4){\line(1,1){1.2}}
\put(55.4,32.6){\line(1,-1){1.2}}
\put(55.4,17.4){\line(1,1){1.2}}
\put(55.4,18.6){\line(1,-1){1.2}}
}

\put(56,19){\line(0,1){12}}
\put(49.6,24,4){\line(1,-1){0.6}}
\put(50.6,23,4){\line(1,-1){0.6}}
\put(51.6,22,4){\line(1,-1){0.6}}
\put(52.6,21,4){\line(1,-1){0.6}}
\put(53.6,20,4){\line(1,-1){0.6}}
\put(54.6,19,4){\line(1,-1){0.6}}
\put(49.6,25,6){\line(1,1){0.6}}
\put(50.6,26,6){\line(1,1){0.6}}
\put(51.6,27,6){\line(1,1){0.6}}
\put(52.6,28,6){\line(1,1){0.6}}
\put(53.6,29,6){\line(1,1){0.6}}
\put(54.6,30,6){\line(1,1){0.6}}
\end{picture}
    \end{minipage}
    \caption{The diagrams, corresponding to two weak-coupling $OSp(5|2)$ theories $\left(\mathcal{L}_{{\scriptscriptstyle{OSp(5|2)}}}^{(\boldsymbol{\alpha}_1, \boldsymbol{\alpha}_2)} ~ \text{and} ~ \mathcal{L}_{{\scriptscriptstyle{OSp(5|2)}}}^{(\boldsymbol{\alpha}_3)} \right)$. The screenings, participating in the interaction, are depicted in red.} 
\label{fig:wn23}
    \end{figure}
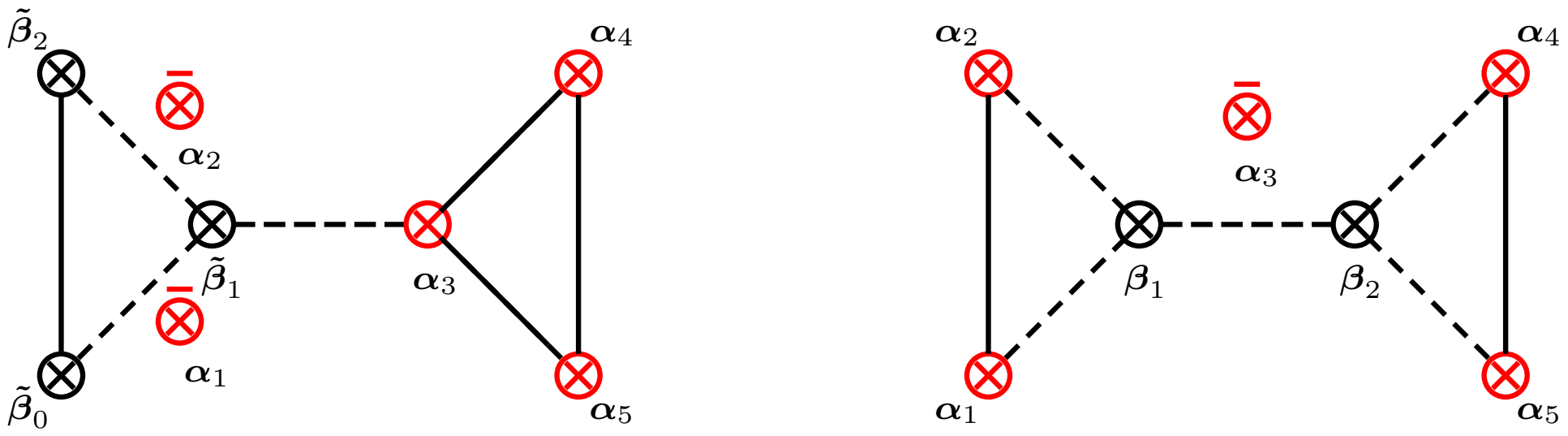

Consider the two diagrams shown in Fig.~\bref{fig:wn23}. The left diagram corresponds to the simultaneous injection of the roots $\boldsymbol{\alpha}_1$ and $\boldsymbol{\alpha}_2$, whereas the right diagram corresponds to the injection of $\boldsymbol{\alpha}_3$. Here and below we  denote the corresponding Lagrangians by $\mathcal{L}_{\scriptscriptstyle{OSp(2n+1|2)}}^{(\blacksquare)}$, where $\blacksquare$ specifies the set of roots corresponding to the dressed screenings.
 
We first consider the configuration represented by the right
diagram in Fig.~\bref{fig:wn23}, which was studied in
\cite{Alfimov:2020jpy}. The corresponding theory is obtained
by perturbing the free theory of the fields
$(\Phi_i,\varphi_i)$, $i=1,2$, with the undressed screenings
associated with $\boldsymbol{\alpha}_{1,2}$ and
$\boldsymbol{\alpha}_{4,5}$, together with the dressed
screening associated with $\boldsymbol{\alpha}_3$.

Next, we fermionize a subset
of the bosonic fields according to the prescription
described in Appendix A of \cite{Alfimov:2020jpy}.
 The corresponding fermionization rules are
\begin{equation}\label{boson-fermion-boson-correspondence-old}
\begin{aligned}
&\left\{\frac{1}{8\pi}(\partial_\mu\varphi_i)^2,e^{i\beta\varphi_i},e^{-i\beta\varphi_i}\right\}
\rightarrow
\left\{i\bar{\psi_i}\gamma^{\mu}\partial_\mu\psi_i+\frac{\pi b^2}{2(1+b^2)}(\bar{\psi_i}\gamma^{\mu}\psi_i)^2,\bar{\psi_i}\gamma_{+}\psi_i,\bar{\psi_i}\gamma_{-}\psi_i\right\}, \quad i = 1, 2, 
\\
&\left\{\frac{1}{8\pi}(\partial_\mu\Phi_1)^2,e^{b\Phi_1},e^{-b\Phi_1}\big(\partial\Phi_1-i\beta\partial\epsilon\big)\big(\bar{\partial}\Phi_1-i\beta\bar{\partial}\epsilon\big)\right\}
\\ &\hspace{119pt}
\rightarrow\left\{i\bar{\uppsi}\gamma^{\mu}\partial_\mu\uppsi-\frac{\pi b^2}{2(1+b^2)}(\bar{\uppsi}\gamma^{\mu}\uppsi)^2,\bar{\uppsi}\gamma_{+}\uppsi,\bar{\uppsi}\gamma_{-}\uppsi\right\}~,
\end{aligned}
\end{equation}
where $\psi_i$ and $\uppsi$ are fermionic and bosonic Dirac spinors respectively and
\begin{equation}
  \gamma_{\pm}=\frac{1\pm\gamma_5}{2} ~.
\end{equation}
 Denoting the remaining bosonic field $\Phi_2 \equiv \Phi$, we have the Lagrangian in the following form 
\begin{equation}\begin{split}\label{OSP(5|2)-Lagrangian3}
\mathcal{L}_{{\scriptscriptstyle{OSp(5|2)}}}^{(\boldsymbol{\alpha}_3)}
& =\frac{1}{8\pi}(\partial_{\mu}\Phi)^{2}+i\bar{\psi}_{1}\gamma^{\mu}\partial_{\mu}\psi_{1}+i\bar{\psi}_{2}\gamma^{\mu}\partial_{\mu}\psi_{2}+i\bar{\uppsi}\gamma^{\mu}\partial_{\mu}\uppsi
\\ & \ \
+ \frac{\pi b^{2}}{2(1+b^{2})}\Bigl((\bar{\psi}_{1}\gamma^{\mu}\psi_{1})^{2}+
(\bar{\psi}_{2}\gamma^{\mu}\psi_{2})^{2}-(\bar{\uppsi}\gamma^{\mu}\uppsi)^2\Bigr)
\\ & \ \
+ \Lambda_{1}(\bar{\psi}_{1}\psi_{1})(\bar{\uppsi}\gamma_{+}\uppsi)+\Lambda_{2}(\bar{\uppsi}\gamma_{-}\uppsi)(\bar{\psi}_{2}\gamma_{+}\psi_{2})+\Lambda_{3}(\bar{\psi}_{2}\gamma_{-}\psi_{2})\bigl(e^{b\Phi}+e^{-b\Phi}\bigr)
\\ & \ \
+ \lambda_1\Lambda_{1}^{2}(\bar{\uppsi}\gamma_{+}\uppsi)^{2}+\lambda_2\Lambda_{1}\Lambda_{2}(\bar{\psi}_{1}\psi_{1})(\bar{\psi}_{2}\gamma_{+}\psi_{2})
+\lambda_3\Lambda_{2}\Lambda_{3}(\bar{\uppsi}\gamma_{-}\uppsi)\bigl(e^{b\Phi}+e^{-b\Phi}\bigr)\quad \ \
\\ & \ \
+ \lambda_4\Lambda_{1}^{2}\Lambda_{2}(\bar{\uppsi}\gamma_{+}\uppsi)(\bar{\psi}_{2}\gamma_{+}\psi_{2})+
\lambda_5\Lambda_{1}\Lambda_{2}\Lambda_{3}(\bar{\psi}_{1}\psi_{1})\bigl(e^{b\Phi}+e^{-b\Phi}\bigr)
\\ & \ \
+ \lambda_6\Lambda_{1}^{2}\Lambda_{2}\Lambda_{3}(\bar{\uppsi}\gamma_{+}\uppsi)\bigl(e^{b\Phi}+e^{-b\Phi}\bigr)
+ \lambda_7\Lambda_{1}^{2}\Lambda_{2}^2\Lambda_{3}(\bar{\psi}_{2}\gamma_{+}\psi_{2})\bigl(e^{b\Phi}+e^{-b\Phi}\bigr)
\\ & \ \
+ \lambda_8\Lambda_{1}^{2}\Lambda_{2}^{2}\Lambda_{3}^{2}\bigl(e^{b\Phi}+e^{-b\Phi}\bigr)^{2} ~.
\end{split}\end{equation} Here first two lines are fixed by the rules \eqref{boson-fermion-boson-correspondence-old} applied to the free action. The interaction terms in the third line originate from the screening operators: the first and third terms correspond to the undressed screenings associated with $\boldsymbol{\alpha}_{1,2}$ and $\boldsymbol{\alpha}_{4,5}$, respectively, whereas the second term comes from the dressed screening associated with $\boldsymbol{\alpha}_3$. Here we consider the coupling constants  $\Lambda_{1,2,3}$ are treated as arbitrary parameters and are not fixed from first principles. To obtain the regular UV behaviour, we supplement the interaction terms in the third line by the counterterms in lines 4-7. They are constructed as follows: for two terms containing fermions we have the following counterterm canceling the UV divergencies 
\begin{equation}\begin{gathered}\label{contact-terms}
   \Lambda_1(\bar{\chi}\gamma_{+}\chi) A~~~ \text{and}~~~\Lambda_2(\bar{\chi}\gamma_{-}\chi)B\longrightarrow \lambda_{j}\Lambda_1\Lambda_2 AB~,
\\
   \Lambda_1\bar{\chi}\chi A~~~ \text{and} ~~~\Lambda_2\bar{\chi}\chi B\longrightarrow\lambda_{i}\Lambda_1\Lambda_2 AB~,
\end{gathered}\end{equation} 
where $A$ and $B$ are any two local fields, and $\chi$ denotes any fermion. The procedure \eqref{contact-terms} must be applied iteratively: counterterms generated at one stage need new counterterms to cancel UV divergences. For the theories considered here, this procedure produces a finite set of counterterms. Their coefficients $\lambda_j$ are renormalization-scheme dependent and encode the corresponding loop corrections.

We now consider the configuration in which the screenings
associated with $\boldsymbol{\alpha}_{1,2}$ are dressed,
while those associated with
$\boldsymbol{\alpha}_{3,4,5}$ remain undressed (the left diagram in Fig. \bref{fig:wn23}). In this case, the fermionization prescription must be modified by the replacement $\Phi_1\rightarrow-\Phi_1$ in \eqref{boson-fermion-boson-correspondence-old}. The resulting Lagrangian is
\begin{equation}\begin{split}\label{OSP(5|2)-Lagrangian12}
\mathcal{L}_{{\scriptscriptstyle{OSp(5|2)}}}^{(\boldsymbol{\alpha}_1, \boldsymbol{\alpha}_2)} 
& =\frac{1}{8\pi}(\partial_{\mu}\Phi)^{2}+i\bar{\psi}_{1}\gamma^{\mu}\partial_{\mu}\psi_{1}+i\bar{\psi}_{2}\gamma^{\mu}\partial_{\mu}\psi_{2}+i\bar{\uppsi}\gamma^{\mu}\partial_{\mu}\uppsi
\\ & \ \
+ \frac{\pi b^{2}}{2(1+b^{2})}\Bigl((\bar{\psi}_{1}\gamma^{\mu}\psi_{1})^{2}+
(\bar{\psi}_{2}\gamma^{\mu}\psi_{2})^{2}-(\bar{\uppsi}\gamma^{\mu}\uppsi)^2\Bigr)
\\ & \ \
+ \Lambda_{1}(\bar{\psi}_{1}\psi_{1})(\bar{\uppsi}\gamma_{-}\uppsi)+\Lambda_{2}(\bar{\uppsi}\gamma_{+}\uppsi)(\bar{\psi}_{2}\gamma_{+}\psi_{2})+\Lambda_{3}(\bar{\psi}_{2}\gamma_{-}\psi_{2})\bigl(e^{b\Phi}+e^{-b\Phi}\bigr)
\\ & \ \
+ \lambda_1\Lambda_{1}^{2}(\bar{\uppsi}\gamma_{-}\uppsi)^{2}+\lambda_2\Lambda_{1}\Lambda_{2}(\bar{\psi}_{1}\psi_{1})(\bar{\psi}_{2}\gamma_{+}\psi_{2})
+\lambda_3\Lambda_{2}\Lambda_{3}(\bar{\uppsi}\gamma_{+}\uppsi)\bigl(e^{b\Phi}+e^{-b\Phi}\bigr)\quad \ \
\\ & \ \
+ \lambda_4\Lambda_{1}^{2}\Lambda_{2}(\bar{\uppsi}\gamma_{-}\uppsi)(\bar{\psi}_{2}\gamma_{+}\psi_{2})+
\lambda_5\Lambda_{1}\Lambda_{2}\Lambda_{3}(\bar{\psi}_{1}\psi_{1})\bigl(e^{b\Phi}+e^{-b\Phi}\bigr)
\\ & \ \
+ \lambda_6\Lambda_{1}^{2}\Lambda_{2}\Lambda_{3}(\bar{\uppsi}\gamma_{-}\uppsi)\bigl(e^{b\Phi}+e^{-b\Phi}\bigr)
+ \lambda_7\Lambda_{1}^{2}\Lambda_{2}^2\Lambda_{3}(\bar{\psi}_{2}\gamma_{+}\psi_{2})\bigl(e^{b\Phi}+e^{-b\Phi}\bigr)
\\ & \ \
+ \lambda_8\Lambda_{1}^{2}\Lambda_{2}^{2}\Lambda_{3}^{2}\bigl(e^{b\Phi}+e^{-b\Phi}\bigr)^{2} ~.
\end{split}\end{equation}
The counterterms are generated by the same prescription
as in the previous case and are displayed in lines 4-7.

In \cite{Alfimov:2020jpy}, it was conjectured that,
after an appropriate choice of renormalization scheme
and a suitable rescaling of the fields, the Lagrangian
\eqref{OSP(5|2)-Lagrangian3} can be cast into the form
\begin{equation}\begin{split}\label{OSP(5|2)-Lagrangian-scaled3}
\mathcal{L}^{(\boldsymbol{\alpha}_3)}_{\scriptscriptstyle{OSp(5|2)}} & = 
\frac{1}{8\pi}(\partial_{\mu}\Phi)^{2}+i\sum_{k=1}^2\bar{\psi}_{k}\gamma^{\mu}\partial_{\mu}\psi_{k}+i\bar{\uppsi}\gamma^{\mu}\partial_{\mu}\uppsi
\\ & \ \ +\frac{\pi b^{2}}{2(1+b^{2})}\Bigl(\sum_{k=1}^2(\bar{\psi}_{k}\gamma^{\mu}\psi_{k})^{2}-(\bar{\uppsi}\gamma^{\mu}\uppsi)^2\Bigr)
\\ & \ \ 
+
\big(4\pi b^{2}+\dots\big)\Big(\big(\bar{\psi}_{1}\psi_{1}\big)\big(\bar{\uppsi}\gamma_{+}\uppsi\big)+\frac{1}{2}\big(\bar{\uppsi}\gamma_{+}\uppsi\big)^2+
\big(\bar{\psi}_{1}\psi_{1}+\bar{\uppsi}\uppsi\big)\bar{\psi}_{2}\gamma_{+}\psi_{2}\Big)
\\ & \ \ - M\cosh b\Phi\left(\bar{\psi}_{1}\psi_{1}+\bar{\psi}_{2}\psi_{2}+\bar{\uppsi}\uppsi\right)+
\frac{M^{2}}{8\pi b^{2}}\sinh^{2}(b\Phi)~.
\end{split}\end{equation}
Applying the same logic, we rewrite \eqref{OSP(5|2)-Lagrangian12} in the form 
\begin{equation}\begin{split}\label{OSP(5|2)-Lagrangian-scaled12}
\mathcal{L}^{(\boldsymbol{\alpha}_1, \boldsymbol{\alpha}_2)}_{\scriptscriptstyle{OSp(5|2)}} & = 
\frac{1}{8\pi}(\partial_{\mu}\Phi)^{2}+i\sum_{k=1}^2\bar{\psi}_{k}\gamma^{\mu}\partial_{\mu}\psi_{k}+i\bar{\uppsi}\gamma^{\mu}\partial_{\mu}\uppsi
\\ & \ \ +\frac{\pi b^{2}}{2(1+b^{2})}\Bigl(\sum_{k=1}^2(\bar{\psi}_{k}\gamma^{\mu}\psi_{k})^{2}-(\bar{\uppsi}\gamma^{\mu}\uppsi)^2\Bigr)
\\ & \ \ 
+
\big(4\pi b^{2}+\dots\big)\Big(\big(\bar{\psi}_{1}\psi_{1}\big)\big(\bar{\uppsi}\gamma_{-}\uppsi\big)+\frac{1}{2}\big(\bar{\uppsi}\gamma_{-}\uppsi\big)^2+
\big(\bar{\psi}_{1}\psi_{1}+\bar{\uppsi}\uppsi\big)\bar{\psi}_{2}\gamma_{+}\psi_{2}\Big)
\\ & \ \ - M\cosh b\Phi\left(\bar{\psi}_{1}\psi_{1}+\bar{\psi}_{2}\psi_{2}+\bar{\uppsi}\uppsi\right)+
\frac{M^{2}}{8\pi b^{2}}\sinh^{2}(b\Phi)~.
\end{split}\end{equation}
A few comments are in order. First, in both \eqref{OSP(5|2)-Lagrangian-scaled3} and \eqref{OSP(5|2)-Lagrangian-scaled12}, the fields $(\uppsi,\psi_2, \psi_1,\Phi,\psi_1^*,\psi_2^*, \uppsi^*)$ form an $OSp(5|2)$ multiplet. This multiplet structure constrains the coefficients of the interaction terms. All particles belonging to the multiplet have the same mass $M$ in the limit $b\to0$. Moreover, the spectrum satisfies the UV finiteness condition $\dps \sum_{b} m^2_b = \sum_{f} m^2_f$ (see also \cite{Fateev:2019xuq}). 

Second, the two Lagrangians \eqref{OSP(5|2)-Lagrangian3} and \eqref{OSP(5|2)-Lagrangian12} differ only in the chirality of the symplectic-fermion bilinears: $\bar{\uppsi}\gamma_{+}\uppsi$ in the first Lagrangian are replaced by $\bar{\uppsi}\gamma_{-}\uppsi$ in the second. This suggests that the two Lagrangians describe the same theory. Indeed, in Section \bref{sec:S-matrix} and Appendix \bref{sec:Perturbative-S-matrix}, we show that the corresponding theories have identical
perturbative $2\to2$ S-matrices.\footnote{In section \bref{sec:S-matrix} we see that the tree-level S-matrix satisfies the classical YB equation if we have  determined the  coupling constants in the four-fermion interaction to be $4\pi b^2$ at leading order in $b$.} We see that the same correspondence between Lagrangians related by an exchange of the two chiral components of the symplectic fermion occurs for the all integrable  $OSp(2n+1|2)$ theories.

\begin{figure}[H]
  \centering
\begin{minipage}{.48\textwidth}
\centering
        \begin{picture}(200,100)(125,80)
    \Thicklines
    \unitlength 5pt
    \unitlength 5pt

\put(24,25){\circle{2}}
\put(22,22){$\scriptstyle{\boldsymbol{\tilde \beta}_{02}}$}

\put(25,25){\line(1,0){1}}
\put(26.4,25){\line(1,0){1}}
\put(27.8,25){\line(1,0){1}}
\put(29.2,25){\line(1,0){1}}
\put(30.6,25){\line(1,0){1}}
\put(32.0,25){\line(1,0){1}}

\put(34,25){\circle{2}}
\put(33.4,24,4){\line(1,1){1.2}}
\put(33.4,25,6){\line(1,-1){1.2}}

\put(35,25){\line(1,0){1}}
\put(36.4,25){\line(1,0){1}}
\put(37.8,25){\line(1,0){1}}
\put(39.2,25){\line(1,0){1}}
\put(40.6,25){\line(1,0){1}}
\put(42,25){\line(1,0){1}}

{\color{red}
\put(44,25){\circle{2}}
\put(43.4,24,4){\line(1,1){1.2}}
\put(43.4,25,6){\line(1,-1){1.2}}}

\put(45,25){\line(1,0){8}}

{\color{red}
\put(54,25){\circle{2}}
\put(53.4,24,4){\line(1,1){1.2}}
\put(53.4,25,6){\line(1,-1){1.2}}
}

\put(61.5,16){$\scriptstyle{\boldsymbol{\alpha}_{5}}$}
\put(61.5,33.5){$\scriptstyle{\boldsymbol{\alpha}_{4}}$}
\put(53.3,22){$\scriptstyle{\boldsymbol{\alpha}_{3}}$}
\put(43.3,22){$\scriptstyle{\boldsymbol{\alpha}_{2}}$}
\put(33.3,22){$\scriptstyle{\boldsymbol{\beta}^{(1)}_{-}}$}

\put(54.6,24,4){\line(1,-1){7}}
\put(54.6,25,6){\line(1,1){7}}

{\color{red}
\put(61,32){\circle{2}}
\put(61,18){\circle{2}}
\put(60.4,31.4){\line(1,1){1.2}}
\put(60.4,32.6){\line(1,-1){1.2}}
\put(60.4,17.4){\line(1,1){1.2}}
\put(60.4,18.6){\line(1,-1){1.2}}}
\put(61,19){\line(0,1){12}}
\end{picture}
\end{minipage} \begin{minipage}{.48\textwidth}
\begin{picture}(200,100)(125,80)
\Thicklines
\unitlength 5pt
{ \color{red}
\put(32,32){\circle{2}}
\put(32,18){\circle{2}}
\put(31.4,31.4){\line(1,1){1.2}}
\put(31.4,18.6){\line(1,-1){1.2}}
\put(31.4,32.6){\line(1,-1){1.2}}
\put(31.4,17.4){\line(1,1){1.2}}
}

\put(32,19){\line(0,1){12}}
\put(38.4,24,4){\line(-1,-1){5.6}}
\put(38.4,25,6){\line(-1,1){5.6}}

{\color{red}
\put(39,25){\circle{2}}
\put(38.4,24,4){\line(1,1){1.2}}
\put(38.4,25,6){\line(1,-1){1.2}}
}
\put(40,25){\line(1,0){1}}
\put(41.4,25){\line(1,0){1}}
\put(42.8,25){\line(1,0){1}}
\put(44.2,25){\line(1,0){1}}
\put(45.6,25){\line(1,0){1}}
\put(47,25){\line(1,0){1}}
\put(49,25){\circle{2}}
\put(48.4,24,4){\line(1,1){1.2}}
\put(48.4,25,6){\line(1,-1){1.2}}

\put(29.5,16){$\scriptstyle{\boldsymbol{\alpha}_{1}}$}
\put(29.5,33.5){$\scriptstyle{\boldsymbol{\alpha}_{2}}$}
\put(56.5,16){$\scriptstyle{\boldsymbol{\beta}_{5}}$}
\put(56.5,33.5){$\scriptstyle{\boldsymbol{\beta}_{6}}$}
\put(38.5,22.5){$\scriptstyle{\boldsymbol{ \alpha}_{3}}$}
\put(48.3,22.5){$\scriptstyle{\boldsymbol{\beta}_{4}}$}

{\color{red}
\put(50.8,30.5){\circle{2}}
\put(50.2,32){\line(1,0){1.2}}
\put(50.2,29,9){\line(1,1){1.2}}
\put(50.2,31.1){\line(1,-1){1.2}}}
\put(49.3,27.9){$\scriptstyle{\boldsymbol{\alpha}_{4}}$}
{\color{red}
\put(50.8,20.5){\circle{2}}
\put(50.2,22){\line(1,0){1.2}}
\put(50.2,19,9){\line(1,1){1.2}}
\put(50.2,21.1){\line(1,-1){1.2}}}
\put(49.3,17.7){$\scriptstyle{\boldsymbol{\alpha}_{5}}$}

\put(56,32){\circle{2}}
\put(56,18){\circle{2}}
\put(55.4,31.4){\line(1,1){1.2}}
\put(55.4,32.6){\line(1,-1){1.2}}
\put(55.4,17.4){\line(1,1){1.2}}
\put(55.4,18.6){\line(1,-1){1.2}}
\put(56,19){\line(0,1){12}}
\put(49.6,24,4){\line(1,-1){0.6}}
\put(50.6,23,4){\line(1,-1){0.6}}
\put(51.6,22,4){\line(1,-1){0.6}}
\put(52.6,21,4){\line(1,-1){0.6}}
\put(53.6,20,4){\line(1,-1){0.6}}
\put(54.6,19,4){\line(1,-1){0.6}}
\put(49.6,25,6){\line(1,1){0.6}}
\put(50.6,26,6){\line(1,1){0.6}}
\put(51.6,27,6){\line(1,1){0.6}}
\put(52.6,28,6){\line(1,1){0.6}}
\put(53.6,29,6){\line(1,1){0.6}}
\put(54.6,30,6){\line(1,1){0.6}}
\end{picture}
\end{minipage}
\caption{The diagrams, corresponding to the weak-coupling theories $\left(\mathcal{L}_{{\scriptscriptstyle{OSp(5|2)}}}^{(\boldsymbol{\alpha}_1)} ~ \text{and} ~ \mathcal{L}_{{\scriptscriptstyle{OSp(5|2)}}}^{(\boldsymbol{\alpha}_4, \boldsymbol{\alpha}_5)} \right)$.  The screenings, participating in the interaction, are in red.}
    \label{fig:wn145}
\end{figure}
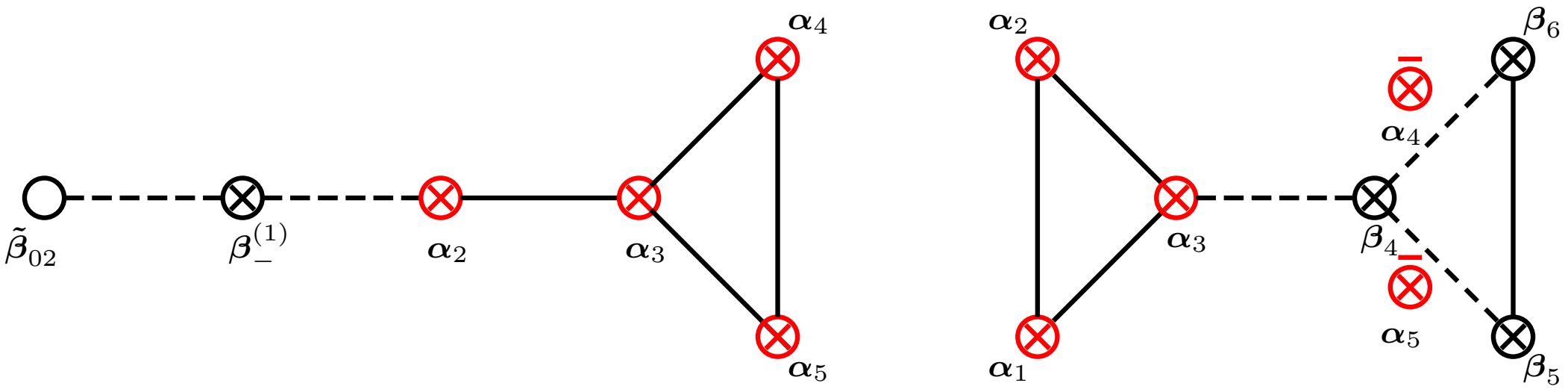

To complete the analysis for the $OSp(5|2)$ case, let us consider the three remaining diagrams. Two of them are shown in Fig. \bref{fig:wn145}. In the left diagram, only the screening associated with $\boldsymbol{\alpha}_1$ is dressed, while all remaining screenings are undressed. In the right diagram, the screenings associated with $\boldsymbol{\alpha}_{4,5}$ are dressed, and all other screenings are undressed.
We see the fermionization rule \eqref{boson-fermion-boson-correspondence-old} cannot be applied to either configuration. Indeed, for the left diagram in Fig.\bref{fig:wn145}, the dressed screening $\boldsymbol{\alpha}_1$ and the undressed screening $\boldsymbol{\alpha}_2$ both have the factor $e^{b \Phi_1}$ (with the same sign in the exponent) and the rule \eqref{boson-fermion-boson-correspondence-old} does not tell you, how to fermionize such screenings. Next, for the right diagram in Fig. \bref{fig:wn145} we have two dressed screenings $\boldsymbol{\alpha}_{4,5}$ with different signs in the exponents - again, the rule \eqref{boson-fermion-boson-correspondence-old} does not tell you, how to fermionize such screenings. 

In the first case, the dressed screening associated with $\boldsymbol{\alpha}_1$ and the undressed screening associated with $\boldsymbol{\alpha}_2$ contain the same exponential factor $e^{b\Phi_1}$. The  prescription \eqref{boson-fermion-boson-correspondence-old} does not specify how to fermionize this
combination. In the second case, the two dressed screenings associated with $\boldsymbol{\alpha}_{4,5}$ involve exponential factors with opposite signs in their exponents. Again, the prescription \eqref{boson-fermion-boson-correspondence-old} does not provide a corresponding fermionization for such the case. 

\begin{figure}[H] \centering ~~~~~~~~~~~~~~~~~~~~~~~~~~~~~~~~~~~~~~~~~~~~~~~~~~~~~~~~~~~~~~~
\begin{picture}(300,90)(275,88)
    \Thicklines
    \unitlength 5pt
     \put(54.4,24,4){\line(-1,-1){7}}
    \put(54.4,25,6){\line(-1,1){7}}
   {\color{red}
    \put(48,32){\circle{2}}
    \put(48,18){\circle{2}}
     \put(47.4,31.4){\line(1,1){1.2}}
    \put(47.4,18.6){\line(1,-1){1.2}}
    \put(48.6,31.4){\line(-1,1){1.2}}
    \put(48.6,18.6){\line(-1,-1){1.2}}
    }
  
    \put(48,19){\line(0,1){12}}

    {\color{red}
    \put(55,25){\circle{2}}
    \put(54.4,24,4){\line(1,1){1.2}}
    \put(54.4,25,6){\line(1,-1){1.2}}
    }
    \put(56,25){\line(1,0){7.5}}
    {\color{red}
    \put(64.5,25){\circle{2}}
    \put(63.9,24,4){\line(1,1){1.2}}
    \put(63.9,25,6){\line(1,-1){1.2}}}

    \put(65.5,25){\line(1,0){1.0}}
    \put(66.9,25){\line(1,0){1.0}}
    \put(68.3,25){\line(1,0){1.0}}
    \put(69.7,25){\line(1,0){1.0}}
    \put(71.1,25){\line(1,0){1.0}}
    \put(72.5,25){\line(1,0){0.6}}

    \put(74,25){\circle{2}}
    \put(73.4,24,4){\line(1,1){1.2}}
    \put(73.4,25,6){\line(1,-1){1.2}}
    
    \put(75,25){\line(1,0){1.0}}
    \put(76.4,25){\line(1,0){1.0}}
    \put(77.8,25){\line(1,0){1.0}}
    \put(79.2,25){\line(1,0){1.0}}
    \put(80.6,25){\line(1,0){1.0}}
    \put(82,25){\line(1,0){0.6}}

    \put(83.5,25){\circle{2}}

    \put(45.5,16){$\scriptstyle{\boldsymbol{\alpha}_{1}}$}
    \put(45.5,33.5){$\scriptstyle{\boldsymbol{\alpha}_{2}}$}
     \put(54.4,22.5){$\scriptstyle{\boldsymbol{\alpha}_{3}}$}
     \put(63.6,22.5){$\scriptstyle{\boldsymbol{\alpha}_{4}}$}
     \put(73.1,22.5){$\scriptstyle{\boldsymbol{\beta}^{(2)}_{1}}$}
     \put(82.6,22.3){$\scriptstyle{\boldsymbol{ \tilde{\beta}}_{5}}$}
     
  \end{picture}
    \caption{The diagram, corresponding to the weak-coupling theory $\mathcal{L}_{{\scriptscriptstyle{OSp(5|2)}}}^{(\boldsymbol{\alpha}_5)}$. The screenings, participating in the interaction, are in red.}
    \label{fig:w5}
\end{figure}
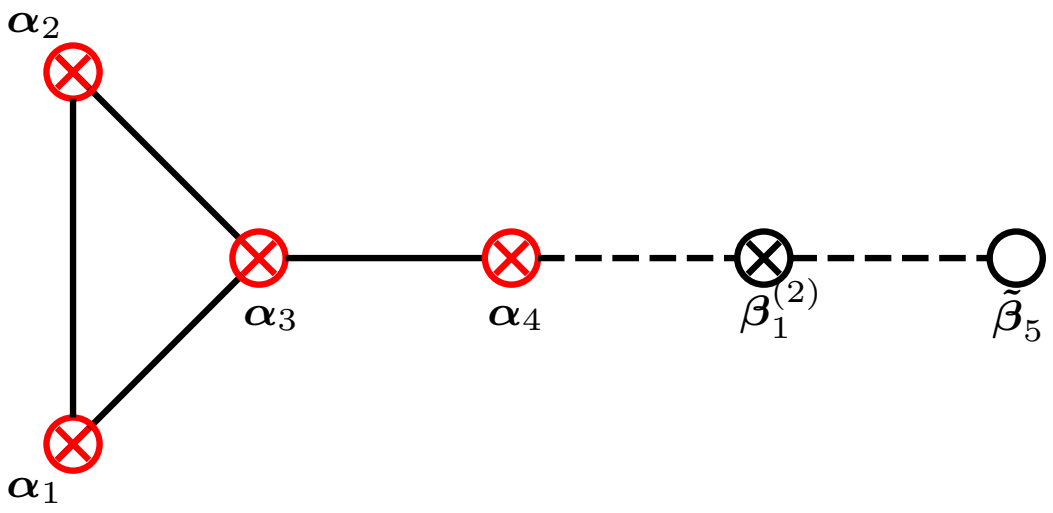

The last configuration in the $OSp(5|2)$ case is shown in Fig.~\bref{fig:w5}. Here, the screening associated with $\boldsymbol{\alpha}_5$ is dressed, while all remaining screenings are undressed. Although the fermionization prescription can be applied in this case, the resulting Lagrangian is pathological in the sense that it contains three-point interactions involving the field $\Phi$.
We therefore restrict the subsequent analysis to configurations that admit a suitable fermionization prescription and lead to acceptable weak-coupling Lagrangians. More precisely, for general $OSp(2n+1|2)$, we consider the simultaneous injection of the roots $\boldsymbol{\alpha}_{1,2}$ and the individual injections of $\boldsymbol{\alpha}_k$, with $k=\overline{3,2n-1}$. These configurations give rise to $2n-2$ Lagrangians. The remaining three configurations, corresponding to the injection of $\boldsymbol{\alpha}_1$, the simultaneous injection of $\boldsymbol{\alpha}_{n-1}$ and $\boldsymbol{\alpha}_n$, and the injection of $\boldsymbol{\alpha}_n$, require either a different fermionization prescription or a more complicated choice of screening operators. We leave their construction and analysis for future work.
\subsection{The weak-coupling Lagrangians for $OSp(7|2)$}
\label{sec:btozero72}

We now extend the preceding construction to the$OSp(7|2)$ case. Following the classification discussed above, we consider four configurations:one corresponding to the simultaneous injection of $\boldsymbol{\alpha}_{1,2}$ and three corresponding to the injections of $\boldsymbol{\alpha}_3$, $\boldsymbol{\alpha}_4$, and $\boldsymbol{\alpha}_5$. We do not display the corresponding diagrams,since the choice of dressed screenings is fixed by our notation: in each configuration, the screenings associated with the injected roots are dressed, whereas all remaining screenings associated with the remaining $\boldsymbol{\alpha}_i$ are undressed.

We begin with the configurations in which the dressed screenings correspond to $\boldsymbol{\alpha}_{1,2}$ and $\boldsymbol{\alpha}_3$, respectively. The fermionization prescription for these cases is a direct generalization of \eqref{boson-fermion-boson-correspondence-old}:
\begin{equation}\label{boson-fermion-boson-correspondence-old-3}
\begin{aligned}
&\left\{\frac{1}{8\pi}(\partial_\mu\varphi_i)^2,e^{i\beta\varphi_i},e^{-i\beta\varphi_i}\right\}
\rightarrow
\left\{i\bar{\psi_i}\gamma^{\mu}\partial_\mu\psi_i+\frac{\pi b^2}{2(1+b^2)}(\bar{\psi_i}\gamma^{\mu}\psi_i)^2,\bar{\psi_i}\gamma_{+}\psi_i,\bar{\psi_i}\gamma_{-}\psi_i\right\},  ~ i = \overline{1,3},  
\\
&\left\{\frac{1}{8\pi}(\partial_\mu\Phi_1)^2,e^{b\Phi_1},e^{-b\Phi_1}\big(\partial\Phi_1-i\beta\partial\epsilon\big)\big(\bar{\partial}\Phi_1-i\beta\bar{\partial}\epsilon\big)\right\}
\\ &\hspace{119pt}
\rightarrow\left\{i\bar{\uppsi}\gamma^{\mu}\partial_\mu\uppsi-\frac{\pi b^2}{2(1+b^2)}(\bar{\uppsi}\gamma^{\mu}\uppsi)^2,\bar{\uppsi}\gamma_{+}\uppsi,\bar{\uppsi}\gamma_{-}\uppsi\right\}~,
\end{aligned}
\end{equation}
and there are two remaining bosonic fields $\Phi_2$ and $\Phi_3$, which we redenote by $\Phi_1$ and $\Phi_2$ following notations in \cite{Alfimov:2020jpy}. The (renormalized) Lagrangians have the form  
\begin{align}\label{OSP(7|2)-Lagrangian-alpha12}
\mathcal{L}_{\scriptscriptstyle{OSp(7|2)}}^{(\boldsymbol{\alpha}_1, \boldsymbol{\alpha}_2)}
& =\frac{1}{8\pi}\sum_{k=1}^2(\partial_{\mu}\Phi_k)^{2}+i\sum_{k=1}^3\bar{\psi}_{k}\gamma^{\mu}\partial_{\mu}\psi_{k}+i\bar{\uppsi}\gamma^{\mu}\partial_{\mu}\uppsi\notag
\\ & \ \ 
+\frac{\pi b^{2}}{2(1+b^{2})}\Bigl(\sum_{k=1}^3(\bar{\psi}_{k}\gamma^{\mu}\psi_{k})^{2}-(\bar{\uppsi}\gamma^{\mu}\uppsi)^2\Bigr)\notag
\\ & \ \ 
+
\left(4\pi b^{2}+\dots\right)\Big(\big(\bar{\psi}_{1}\psi_{1}\big)\big(\bar{\uppsi}\gamma_{-}\uppsi\big)+\frac{1}{2}\big(\bar{\uppsi}\gamma_{-}\uppsi\big)^2+
\left(\bar{\psi}_{1}\psi_{1}+\bar{\uppsi}\uppsi\right)\bar{\psi}_{2}\gamma_{+}\psi_{2}\Big) \qquad\notag
\\ & \ \
- M\Big(e^{b\Phi_1}\left(\bar{\psi}_{1}\psi_{1}+\bar{\psi}_{2}\psi_{2}+\bar{\uppsi}\uppsi\right)+e^{-b\Phi_1}\bar{\psi}_3\gamma_{+}\psi_3+\cosh b\Phi_2\big(\bar{\psi}_3\gamma_{-}\psi_3\big)\Big)\notag
\\ & \ \ +\frac{M^2}{8\pi b^2}\left(e^{2b\Phi_1}+2e^{-b\Phi_1}\cosh b\Phi_2\right), 
\end{align}
and 
\begin{align}\label{OSP(7|2)-Lagrangian-alpha3}
\mathcal{L}_{\scriptscriptstyle{OSp(7|2)}}^{(\boldsymbol{\alpha}_3)}
& =\frac{1}{8\pi}\sum_{k=1}^2(\partial_{\mu}\Phi_k)^{2}+i\sum_{k=1}^3\bar{\psi}_{k}\gamma^{\mu}\partial_{\mu}\psi_{k}+i\bar{\uppsi}\gamma^{\mu}\partial_{\mu}\uppsi\notag
\\ & \ \ 
+\frac{\pi b^{2}}{2(1+b^{2})}\Bigl(\sum_{k=1}^3(\bar{\psi}_{k}\gamma^{\mu}\psi_{k})^{2}-(\bar{\uppsi}\gamma^{\mu}\uppsi)^2\Bigr)\notag
\\ & \ \ 
+
\left(4\pi b^{2}+\dots\right)\Big(\big(\bar{\psi}_{1}\psi_{1}\big)\big(\bar{\uppsi}\gamma_{+}\uppsi\big)+\frac{1}{2}\big(\bar{\uppsi}\gamma_{+}\uppsi\big)^2+
\left(\bar{\psi}_{1}\psi_{1}+\bar{\uppsi}\uppsi\right)\bar{\psi}_{2}\gamma_{+}\psi_{2}\Big) \qquad\notag
\\ & \ \
- M\Big(e^{b\Phi_1}\left(\bar{\psi}_{1}\psi_{1}+\bar{\psi}_{2}\psi_{2}+\bar{\uppsi}\uppsi\right)+e^{-b\Phi_1}\bar{\psi}_3\gamma_{+}\psi_3+\cosh b\Phi_2\big(\bar{\psi}_3\gamma_{-}\psi_3\big)\Big)\notag
\\ & \ \ +\frac{M^2}{8\pi b^2}\left(e^{2b\Phi_1}+2e^{-b\Phi_1}\cosh b\Phi_2\right). 
\end{align} As in the $OSp(5|2)$ case, we see that the Lagrangians \eqref{OSP(7|2)-Lagrangian-alpha12} and \eqref{OSP(7|2)-Lagrangian-alpha3} are related by the change $\bar{\uppsi}\gamma_{+}\uppsi \leftrightarrow \bar{\uppsi}\gamma_{-}\uppsi$.  

We now consider the configurations corresponding to the injection of $\boldsymbol{\alpha}_4$ and $\boldsymbol{\alpha}_5$, respectively. In these two cases, we fermionize the field $\Phi_2$ instead of $\Phi_1$ and relabel the remaining bosonic field $\Phi_3$ as $\Phi_2$. After including the required counterterms and rescaling the fields, we obtain the following two renormalized Lagrangians:
\begin{align}
\mathcal{L}_{\scriptscriptstyle{OSp(7|2)}}^{(\boldsymbol{\alpha}_4)}
& =\frac{1}{8\pi}\sum_{k=1}^2(\partial_{\mu}\Phi_k)^{2}+i\sum_{k=1}^3\bar{\psi}_{k}\gamma^{\mu}\partial_{\mu}\psi_{k}+i\bar{\uppsi}\gamma^{\mu}\partial_{\mu}\uppsi\notag
\\ & \ \  +\frac{\pi b^{2}}{2(1+b^{2})}\Bigl(\sum_{k=1}^3(\bar{\psi}_{k}\gamma^{\mu}\psi_{k})^{2}-(\bar{\uppsi}\gamma^{\mu}\uppsi)^2\Bigr)\notag
\\ & \ \
+
\left(4\pi b^{2}+\dots\right)\Big(\big(\bar{\uppsi}\gamma_{-}\uppsi\big)\big(\bar{\psi}_2\gamma_{-}\psi_2\big)+\big(\bar{\uppsi}\gamma_{+}\uppsi\big)\big(\bar{\psi}_3\gamma_{+}\psi_3\big)+\big(\bar{\psi}_2\gamma_{-}\psi_2\big)\big(\bar{\psi}_3\gamma_{+}\psi_3\big)\Big)\notag
\\ & \ \ -
M\Big(e^{b\Phi_1}\bar{\psi}_{1}\psi_{1}+e^{-b\Phi_1}\big(\bar{\uppsi}\gamma_{-}\uppsi+\bar{\psi}_2\gamma_{+}\psi_2+\bar{\psi}_3\gamma_{+}\psi_3\big)\notag
\\ & \hspace{90pt} +\cosh b\Phi_2\big(\bar{\uppsi}\gamma_{+}\uppsi+\bar{\psi}_2\gamma_{-}\psi_2+\bar{\psi}_3\gamma_{-}\psi_3\big)\Big)\notag
\\ & \ \
+ \frac{M^2}{8\pi b^2}\left(e^{2b\Phi_1}+2e^{-b\Phi_1}\cosh b\Phi_2\right), \label{OSP(7|2)-Lagrangian-alpha4}
\end{align}
and
\begin{align}
\mathcal{L}_{\scriptscriptstyle{OSp(7|2)}}^{(\boldsymbol{\alpha}_5)}
& =\frac{1}{8\pi}\sum_{k=1}^2(\partial_{\mu}\Phi_k)^{2}+i\sum_{k=1}^3\bar{\psi}_{k}\gamma^{\mu}\partial_{\mu}\psi_{k}+i\bar{\uppsi}\gamma^{\mu}\partial_{\mu}\uppsi\notag
\\ & \ \  +\frac{\pi b^{2}}{2(1+b^{2})}\Bigl(\sum_{k=1}^3(\bar{\psi}_{k}\gamma^{\mu}\psi_{k})^{2}-(\bar{\uppsi}\gamma^{\mu}\uppsi)^2\Bigr)\notag
\\ & \ \
+
\left(4\pi b^{2}+\dots\right)\Big(\big(\bar{\uppsi}\gamma_{+}\uppsi\big)\big(\bar{\psi}_2\gamma_{-}\psi_2\big)+\big(\bar{\uppsi}\gamma_{-}\uppsi\big)\big(\bar{\psi}_3\gamma_{+}\psi_3\big)+\big(\bar{\psi}_2\gamma_{-}\psi_2\big)\big(\bar{\psi}_3\gamma_{+}\psi_3\big)\Big)\notag
\\ & \ \ -
M\Big(e^{b\Phi_1}\bar{\psi}_{1}\psi_{1}+e^{-b\Phi_1}\big(\bar{\uppsi}\gamma_{+}\uppsi+\bar{\psi}_2\gamma_{+}\psi_2+\bar{\psi}_3\gamma_{+}\psi_3\big)\notag
\\ & \hspace{90pt} +\cosh b\Phi_2\big(\bar{\uppsi}\gamma_{-}\uppsi+\bar{\psi}_2\gamma_{-}\psi_2+\bar{\psi}_3\gamma_{-}\psi_3\big)\Big)\notag
\\ & \ \
+ \frac{M^2}{8\pi b^2}\left(e^{2b\Phi_1}+2e^{-b\Phi_1}\cosh b\Phi_2\right),\label{OSP(7|2)-Lagrangian-alpha5}
\end{align}
which are related by the change $\bar{\uppsi}\gamma_{+}\uppsi \leftrightarrow \bar{\uppsi}\gamma_{-}\uppsi$. 

Let us now compare the four $OSp(7|2)$ Lagrangians. First, in all four theories, the fields $(\uppsi,\psi_3,\psi_2,\psi_1, \Phi_2, \psi_1^*,\psi_2^*,\psi_3^*, \uppsi^*)$ form an $OSp(7|2)$ multiplet and have the same mass in the limit $b\to0$. The scalar field $\Phi_1$, on the other hand, has a different mass and does not belong to the fundamental particle multiplet.

Second, the four configurations give rise to only two distinct Lagrangians, up to the exchange of the two chiral components of the symplectic fermion. More precisely, \eqref{OSP(7|2)-Lagrangian-alpha12} and \eqref{OSP(7|2)-Lagrangian-alpha3} form one pair, while \eqref{OSP(7|2)-Lagrangian-alpha4} and \eqref{OSP(7|2)-Lagrangian-alpha5} form the other. The first pair corresponds to one S-matrix, and the second pair to another. In \cite{Alfimov:2020jpy}, it was conjectured that these two S matrices are different. We establish the corresponding pairing of the theories in Section \bref{sec:S-matrix}.

Third, the two representative Lagrangians, \eqref{OSP(7|2)-Lagrangian-alpha3} and \eqref{OSP(7|2)-Lagrangian-alpha5}, differ only in their four-fermion interactions and their fermion-fermion-boson ("Yukawa-like interactions"). In other words, their kinetic terms and purely bosonic Toda potentials have the same form. In both cases, setting all fermionic fields to zero reduces the theory to affine $B^\vee(2)$ Toda theory.

\subsection{The weak-coupling Lagrangians: $OSp(2n+1|2)$ case}
\label{sec:btozero2n+1_2}
Motivated by the $OSp(5|2)$ and $OSp(7|2)$ examples, we now formulate the general structure of the
$OSp(2n+1|2)$ theories in the weak-coupling regime. As in the previous subsections, we do not consider the configurations corresponding to $\boldsymbol{\alpha}_1$, $\boldsymbol{\alpha}_{n-1},\boldsymbol{\alpha}_n$ (injected simultaneously), and $\boldsymbol{\alpha}_n$. As it was noticed in the end of Section \bref{sec:btozero52}, we consider 
$2n-2$ weak-coupling Lagrangians in total.

The fermionization rule for the theories described by $\mathcal{L}_{\scriptscriptstyle{OSp(2n+1|2)}}^{(\boldsymbol{\alpha}_{2k+1})}$ reads 
\begin{equation}\label{boson-fermion-boson-correspondence-general}
\begin{aligned}
&\left\{\frac{1}{8\pi}(\partial_\mu\varphi_i)^2,e^{i\beta\varphi_i},e^{-i\beta\varphi_i}\right\}
\rightarrow
\left\{i\bar{\psi_i}\gamma^{\mu}\partial_\mu\psi_i+\frac{\pi b^2}{2(1+b^2)}(\bar{\psi_i}\gamma^{\mu}\psi_i)^2,\bar{\psi_i}\gamma_{+}\psi_i,\bar{\psi_i}\gamma_{-}\psi_i\right\}, \quad i = \overline{1,n}, 
\\
&\left\{\frac{1}{8\pi}(\partial_\mu\Phi_k)^2,e^{b\Phi_k},e^{-b\Phi_k}\big(\partial\Phi_k-i\beta\partial\epsilon\big)\big(\bar{\partial}\Phi_k-i\beta\bar{\partial}\epsilon\big)\right\}
\\ &\hspace{119pt}
\rightarrow\left\{i\bar{\uppsi}\gamma^{\mu}\partial_\mu\uppsi-\frac{\pi b^2}{2(1+b^2)}(\bar{\uppsi}\gamma^{\mu}\uppsi)^2,\bar{\uppsi}\gamma_{+}\uppsi,\bar{\uppsi}\gamma_{-}\uppsi\right\}~. 
\end{aligned}
\end{equation}
For configurations with an even-indexed injected
root $\mathcal{L}_{\scriptscriptstyle{OSp(2n+1|2)}}^{(\boldsymbol{\alpha}_{2k})}$, the corresponding prescription is obtained
by the replacement $\Phi_k\rightarrow-\Phi_k$. 

The resulting $2n-2$ Lagrangians can be organized into $n-1$ pairs. The two members of each pair are related by exchanging the two chiral components of the symplectic fermion
\be
\label{btozero-pair-correspondence}
\mathcal{L}_{\scriptscriptstyle{OSp(2n+1|2)}}^{(\boldsymbol{\alpha}_1 \boldsymbol{\alpha}_2)} \leftrightarrow \mathcal{L}_{\scriptscriptstyle{OSp(2n+1|2)}}^{( \boldsymbol{\alpha}_3)}, \quad \mathcal{L}_{\scriptscriptstyle{OSp(2n+1|2)}}^{(\boldsymbol{\alpha}_{2k})} \leftrightarrow \mathcal{L}_{\scriptscriptstyle{OSp(2n+1|2)}}^{(\boldsymbol{\alpha}_{2k+1})},  \quad \text{after} \quad \bar \uppsi \gamma_{-} \uppsi \leftrightarrow \bar \uppsi \gamma_{+} \uppsi, 
\ee
where $k = \overline{2, n-1}$. We conjecture that the two theories in each pair have identical S-matrices. The $2n-2$ Lagrangians describe only $n-1$ independent scattering theories. This pairing is the generalization of the correspondence observed explicitly in the $OSp(5|2)$ and $OSp(7|2)$ examples.

The corresponding Lagrangians consist of four terms
\be
\label{OSp(2n+1|2)-general}
\mathcal{L}_{\scriptscriptstyle{OSp(2n+1|2)}}^{(\boldsymbol{\alpha}_{2k+1})} = \mathcal{L}_{\scriptscriptstyle{OSp(2n+1|2)}}^{(G.)} + \mathcal{L}_{\scriptscriptstyle{OSp(2n+1|2)}}^{(T.)} + \mathcal{L}_{\scriptscriptstyle{OSp(2n+1|2)}}^{(Y.)k}  + \mathcal{L}_{\scriptscriptstyle{OSp(2n+1|2)}}^{(S.)k},
\ee
where $\mathcal{L}_{\scriptscriptstyle{OSp(2n+1|2)}}^{(G.)}$ comes from the fermionization \eqref{boson-fermion-boson-correspondence-general} of the free theory 
\be
\ba{c} \label{LOSpG}
\dps \mathcal{L}_{\scriptscriptstyle{OSp(2n+1|2)}}^{(G.)} = \frac{1}{8\pi}\sum_{j=1}^{n-1}(\partial_{\mu}\Phi_j)^{2}+i\sum_{j=1}^n\bar{\psi}_{j}\gamma^{\mu}\partial_{\mu}\psi_{j}+i\bar{\uppsi}_k\gamma^{\mu}\partial_{\mu}\uppsi_k \\
\\
\dps + \frac{\pi b^{2}}{2(1+b^{2})}\Bigl(\sum_{j=1}^n(\bar{\psi}_{j}\gamma^{\mu}\psi_{j})^{2}-(\bar{\uppsi}\gamma^{\mu}\uppsi)^2\Bigr), 
\ea
\ee
and the "Toda-Like" Lagrangian is 
\be
\label{LOSpT}
\dps \mathcal{L}_{\scriptscriptstyle{OSp(2n+1|2)}}^{(T.)} = \frac{M^2}{8\pi b^2}\Big(e^{2b\Phi_1}+2\sum_{j=2}^{n-2}e^{b(\Phi_j-\Phi_{j-1})}+2e^{-b\Phi_{n-2}}\cosh\Phi_{n-1}\Big).
\ee Both contributions \eqref{LOSpG} and \eqref{LOSpT} have a universal form: they are independent of the injected root and are therefore common to all the theories considered here. The third and fourth terms in \eqref{OSp(2n+1|2)-general}, describing the boson-fermion-fermion ("Yukawa-like") and  the four-fermion interactions, depend explicitly
on the choice of injected root. Namely, the four-fermion interaction for the case of $k=1$ is
\be \mathcal{L}_{\scriptscriptstyle{OSp(2n+1|2)}}^{(S.)1} = \left(4\pi b^{2}+\dots\right)\Big(\big(\bar{\psi}_{1}\psi_{1}\big)\big(\bar{\uppsi}\gamma_{-}\uppsi\big)+\frac{1}{2}\big(\bar{\uppsi}\gamma_{-}\uppsi\big)^2
+\left(\bar{\psi}_{1}\psi_{1}+\bar{\uppsi}\uppsi\right)\bar{\psi}_{2}\gamma_{+}\psi_{2}\Big). 
\ee
and for the case of $k=\overline{2, n-1}$
\be
\ba{c}
\dps \mathcal{L}_{\scriptscriptstyle{OSp(2n+1|2)}}^{(S.)k} = (4 \pi b^2 + ...) \Big(\big(\bar{\uppsi}\gamma_{-}\uppsi\big)\big(\bar{\psi}_{k}\gamma_{-}\psi_{k}\big)+\big(\bar{\uppsi}\gamma_{+}\uppsi\big)\big(\bar{\psi}_{k+1}\gamma_{+}\psi_{k+1}\big)
\\
\\
+\big(\bar{\psi}_{k}\gamma_{-}\psi_{k+1}\big)\big(\bar{\psi}_{k}\gamma_{+}\psi_{k+1}\big)\Big). 
\ea
\ee
The explicit form of the the "Yukawa-like" term for $k= 1$ is 
\be
\ba{c}
\mathcal{L}_{\scriptscriptstyle{OSp(2n+1|2)}}^{(Y.)1} = -M\Big(e^{b\Phi_2}\left(\bar{\psi}_{1}\psi_{1}+\bar{\psi}_{2}\psi_{2}+\bar{\uppsi}\uppsi\right) \\
\\
\dps + \sum^{n}_{j=3} e^{-b\Phi_{j-1}} \bar \psi_{j} \gamma_{+} \psi_{j} +  \sum^{n-1}_{j=3} e^{b\Phi_j} \bar \psi_{j} \gamma_{-} \psi_{j} +\cosh b\Phi_n\big(\bar{\psi}_n\gamma_{-}\psi_n\big)\Big), 
\ea
\ee
for $k=\overline{2,n-2}$
\be
\ba{c}
\dps \mathcal{L}_{\scriptscriptstyle{OSp(2n+1|2)}}^{(Y.)k} =  -M \Big(e^{b\Phi_1} \bar \psi_{1} \psi_{1} + \sum^{n}_{j=2, ~ j \neq k+1} e^{-b\Phi_{j-1}} \bar \psi_{j} \gamma_{+} \psi_{j} +  \sum^{n-1}_{j=2, ~ j \neq k} e^{b\Phi_j} \bar \psi_{j} \gamma_{-} \psi_{j} 
\\
\\ 
+e^{b\Phi_{k+1}} \big(\bar{\psi}_k\gamma_{-}\psi_k+ \bar{\psi}_{k+1}\gamma_{-}\psi_{k+1}+\bar{\uppsi}\gamma_{-}\uppsi \big) + e^{-b\Phi_{k-1}} \big(\bar{\psi}_{k}\gamma_{+}\psi_{k}  + \bar{\psi}_{k+1}\gamma_{+}\psi_{k+1} +\bar{\uppsi}\gamma_{+}\uppsi\big) 
\\
\\
+\cosh b \Phi_{n} \left( \bar \psi_{n} \gamma_{-} \psi_{n} \right)\Big), 
\ea
\ee
and for $k=n-1$
\be
\ba{c}
\dps \mathcal{L}_{\scriptscriptstyle{OSp(2n+1|2)}}^{(Y.)(n-2)} = -
M\Big(e^{b\Phi_1}\bar{\psi}_{1}\psi_{1} + \sum^{n-3}_{j=1} e^{-b\Phi_{j-1}} \bar \psi_{j} \gamma_{+} \psi_{j} +  \sum^{n-2}_{j=2} e^{b\Phi_j} \bar \psi_{j} \gamma_{-} \psi_{j} \\
\\
+e^{-b\Phi_{n-2}}\big(\bar{\uppsi}\gamma_{+}\uppsi+\bar{\psi}_{n-1}\gamma_{+}\psi_{n-1}+\bar{\psi}_n\gamma_{+}\psi_n\big) +\cosh b\Phi_n\big(\bar{\uppsi}\gamma_{-}\uppsi+\bar{\psi}_{n-1}\gamma_{-}\psi_{n-1}+\bar{\psi}_n\gamma_{-}\psi_n\big)\Big). 
\ea
\ee

Let us summarize the main properties of the
$OSp(2n+1|2)$ theories constructed above. First, a Lagrangian for $OSp(2n+1|2m)$ was presented in \cite{Alfimov:2020jpy}. However, the explicit structure of the Yukawa-like and four-fermion interactions was not fully specified there. By specializing to $m=1$, we have obtained explicit expressions for these interactions. For particular values of $n$ and $k$, our general construction reproduces the Lagrangians \eqref{OSP(5|2)-Lagrangian-scaled3}, \eqref{OSP(7|2)-Lagrangian-alpha3}, and \eqref{OSP(7|2)-Lagrangian-alpha5}.

Second, the $(2n+3)$ fundamental particles $(\uppsi,\psi_{n-i},\Phi_{n-1},\psi^*_{i}, \uppsi^*)$, with $i=\overline{1,n}$, form an $OSp(2n+1|2)$ multiplet. The UV finiteness condition is satisfied with the contribution of the additional massive scalar fields $\Phi_j$, $j=\overline{1,n-2}$. Furthermore, setting all fermionic fields to zero reduces the Lagrangian to affine $B^\vee(n-1)$ Toda theory. The remaining undetermined parameter is the coefficient of the four-fermion interaction in higher orders in $b$. 

Third, the main observation of this section is the correspondence between the theories described by $\mathcal{L}_{\scriptscriptstyle{OSp(2n+1|2)}}^{ (\boldsymbol{\alpha}_{2k})}$ and $\mathcal{L}_{\scriptscriptstyle{OSp(2n+1|2)}}^{ (\boldsymbol{\alpha}_{2k+1})}$. These theories are related by exchanging the two chiral components of the symplectic fermion and are conjectured to have identical S-matrices; see Section \bref{sec:S-matrix}.

Throughout this section, we have focused on the theories selected by the odd-root injection configurations and their corresponding partners. Interestingly, the same set of diagrams also defines the theories in the strong-coupling regime, which we study in the next section.

\section{The strong-coupling  ($b\rightarrow \infty$)  regime}
\label{sec:btoinfty}
In this section we introduce the Lagrangians of the $\eta$-deformed $OSp(2n+1|2)$ sigma models and find their expansions near the UV fixed point (in Section \bref{sec:general-scaling}). Then, in Section \bref{sec:strong-coupling-diagrams}, we explain how these expansions can be reconstructed by using the screening charges associated to the diagrams, described in Section \bref{sec:diagrams}. 

\subsection{YB deformed $OSp(2n+1|2)$ sigma models from YB deformed $O(2n+3)$}
The integrable $\eta$-deformations of sigma models were first introduced for the principal chiral model in \cite{Klimcik:2008eq} and subsequently generalized to sigma models on symmetric spaces $G/H$ in \cite{Delduc:2013fga}. These deformations preserve classical integrability while modifying the geometry of the target space. The resulting models are known to be one-loop renormalizable \cite{Valent:2009nv}.

The action of the $\eta$-deformed $OSp(2n+1|2)$ sigma model has the following form
\be
S_{\eta} = \frac{1}{4 \pi } \int d^2 \xi ~ \mathcal{L}_{\scriptscriptstyle{OSp(2n+1|2)}} ~, \qquad \mathcal{L}_{\scriptscriptstyle{OSp(2n+1|2)}} = \left(G_{MN}(\eta) + B_{MN}(\eta)\right) \partial_{+} z^M \partial_{-} z^N,  
\ee
where  $z^M= (x^{\mu},\psi^a)$ are coordinate on the target superspace, and 
\be
\partial_{-} = \partial_1 - i \partial_2, \qquad \partial_{+} = \partial_1 + i \partial_2,
\ee The explicit expressions for the components of the metric and the Kalb-Ramond field were obtained in \cite{Alfimov:2020jpy}. In the present work, however, we adopt a different approach, which will allow us to study the model in a form better suited to the analysis developed below. Also, here and below we assume  the analytically-continued regime, where
\be
\eta =  i \kappa,
\ee
so all sigma models are parametrized by $\kappa$, but we continue to use the term "$\eta$-deformed sigma-model" for such cases. 

In the $OSp(2n+1|2)$ case, there are $(n+1)$ distinct $\eta$-deformations, labeled by $p=\overline{0,n}$. As observed in \cite{Alfimov:2020jpy}, the Lagrangians of all these deformations can be obtained from the Lagrangian of the $\eta$-deformed $O(2n+3)$ sigma model
 \be\label{L_of_deformed_O(2n+3)}
\mathcal{L}_{\scriptscriptstyle{O(2n+3)}} = \frac{\kappa}{\nu} \sum _{k=1}^{n+1} \frac{ \Sigma_k \left(A_k + \kappa r_k \Sigma_k B_k\right)}{1-\kappa^2 r_k^2 \T_k}, 
\ee
Here, the coordinates are $(r_k, \phi_k)$, with $k = \overline{1,n+1}$, and we use the following shorthand notation
\be
A_k = \frac{\partial_{+} r_k \partial_{-}r_k}{1-r_k^2} + (1-r_k^2) \partial_{+} \phi_k  \partial_{-} \phi_k, \quad B_k = i \left( \partial_{+} r_k \partial_{-} \phi_k -  \partial_{+} \phi_k \partial_{-} r_k \right), 
\ee 
and 
\be \label{var_for_sm}
\Sigma_i =  \prod _{j=1}^{i-1} r_j^2, \qquad \T_i = \prod _{j=1}^{i-1} r_j^4. 
\ee
To obtain the Lagrangian of the $p$-th $\eta$-deformed $OSp(2n+1|2)$ model from \eqref{L_of_deformed_O(2n+3)}, we single out one coordinate pair for fermionization and introduce its stereographic
coordinate $z_p = \sqrt{\frac{2(1-r_p)}{1+r_p}} e^{i \phi_p}$. We then replace the pair using the symplectic fermions $\psi^a, ~ a=1,2$ as follows
\be
\label{fermionization_of_O(2n+3)}
\bar z_p z_p \rightarrow -\frac{1}{2}\psi \cdot \psi, \quad  \partial_{+} z_p \partial_{-} \bar z_p + \partial_{+} \bar z_p \partial_{-} z_p \rightarrow  - \partial_{+} \psi \cdot \partial_{-} \psi, \quad 
\partial_{+} z_p \partial_{-} \bar z_p - \partial_{+} \bar z_p \partial_{-} z_p \rightarrow  i \partial_{+} \psi \wedge \partial_{-} \psi,
\ee
where for symplectic fermions
\be
\xi \cdot \chi = \epsilon_{a b} \xi^a \chi^b, \qquad \xi \wedge \chi = \delta_{a b} \xi^a \chi^b. 
\ee Finally, we shift the indices of $(r_m, \phi_m)$ for $m = \overline{p+1,n+1}$ according to $m \rightarrow m-1$. The resulting Lagrangian, $\mathcal{L}^{(p)}_{\scriptscriptstyle{OSp(2n+1|2)}}$, takes the form
\be \label{p-deformation_of_OSp(2n+1|2)}
\ba{c}
\mathcal{L}^{(p)}_{\scriptscriptstyle{OSp(2n+1|2)}} =  \dps \frac{\kappa }{\nu} \sum _{i=1}^p \frac{\Sigma_i \left(A_i + \kappa  r_i \Sigma_i B_i   \right)}{1-\kappa^2 r_i^2 \T_i} - 
\\
\\
\dps \frac{\kappa }{\nu} \frac{\Sigma_{p+1} \left( \left( 1 - \kappa^2 \T_{p+1}\right) + \frac{1}{2} \psi \cdot \psi \left( 1+ \kappa^2 \T_{p+1} \right) \right)}{\left(1 - \kappa^2 \T_{p+1} \right)^2} \big[
\partial_+\psi\cdot\partial_-\psi
- i\kappa \Sigma_{p+1} (1+\frac{1}{2}\psi\cdot\psi)  \partial_+ \psi \wedge \partial_- \psi\big] \\
\\
\dps  + \frac{\kappa}{\nu} \sum_{i=p+1}^n \Sigma_i \frac{ \left( 1 - \kappa^2 r^2_i  \T_i + \psi \cdot \psi ( 1 + \kappa^2 r^2_i  \T_i)\right)\left(A_i + \kappa r_i  \Sigma_i (1 + \psi \cdot \psi ) B_i   \right)}{\left(1-\kappa^2 r_i^2 \T_i \right)^2}. 
\ea
\ee
Several comments are in order. First, the Lagrangian \eqref{p-deformation_of_OSp(2n+1|2)} contains three contributions. The first is the $\eta$-deformed $O(2p+1)$ Lagrangian (which is absent when $p=0$); the second contains the kinetic terms for the symplectic fermions; and the third comprises the $(n-p)$ remaining contributions inherited from the original $O(2n+3)$ Lagrangian, with the replacement $r_p^2 \rightarrow (1 + \psi \cdot \psi)$. Second, the different $\eta$-deformations correspond to different $\mathcal{R}$-operators. For $p=0$, the $\mathcal{R}$-operator is associated with the root system of the distinguished Dynkin diagram of $OSp(2n+1|2)$, which has one odd root and $n$ even roots. For $p=1,\ldots,n$, the corresponding $\mathcal{R}$-operators are associated with Dynkin diagrams obtained by performing an odd reflection with respect to an isotropic root.

In what follows, we study the expansion of \eqref{p-deformation_of_OSp(2n+1|2)} in $\epsilon$ around the UV fixed point, $\kappa=1$, for general $n$. We refer to this procedure as a \textit{scaling limit}: the coordinates on the target superspace are rescaled so that the resulting action is the sum of the UV CFT action and an interaction proportional to $\epsilon$. We choose the rescaling so that this leading interaction contains the \textit{largest possible} number of screenings. 

\subsection{$OSp(2n+1|2)$ scaling limits}
\label{sec:general-scaling}
Here we present the expansions around $\epsilon=0$ for the different $\eta$-deformations of the $OSp(2n+1|2)$ sigma model. Since the required rescalings depend on the deformation, we first introduce the following fields for later use
\begin{equation}
\label{sub}
X_j = x_j-i\phi_j ~, \quad j = \overline{1,n}~,  \qquad \Theta = \theta^1 - i \theta^2 ~.
\end{equation}  In the scaling limits, the fields $x_j$ and $\theta^{1,2}$ arise from the rescalings of $r_j$ and $\psi^{1,2}$, respectively, whereas the angular variables $\phi_j$ remain unscaled for all deformations.   

The scaling limits differ among the various deformations. To determine the appropriate rescalings, we use the following ansatz for the all deformation except $p=0$ and $p=n-1$ has the form
\be
\label{p-th-general-limit}
r_i = \exp \left(-\epsilon^{\lambda_i} \exp (-2 x_i)\right), \quad i =\overline{1,n}, \quad \psi^{1,2} = 2\epsilon^{\frac{\lambda_f}{2}} \theta^{1,2}, \quad \kappa = 1 - \frac{\epsilon^{\lambda_d}}{2}.  
\ee
 The scaling limit of the $p=0$ deformation differs from \eqref{p-th-general-limit} only in the coefficient in front of fermions
\be
\label{0-th-general-limit}
r_i = \exp \left(-\epsilon^{\lambda_i} \exp (-2 x_i)\right), \quad i=\overline{1,n}, \quad \psi^{1,2} =  \epsilon^{\frac{\lambda_f}{2}} \theta^{1,2}, \quad \kappa = 1 - \frac{\epsilon^{\lambda_d}}{2}.
\ee
By contrast, the ansatz for the $p=n-1$ deformation is modified as follows 
\be
\label{n-1-th-general-limit}
r_i = \exp \left(-\epsilon^{\lambda_i-1} \exp (-2 x_i)\right), \quad i=\overline{1,n-1},\quad r_n = \tanh x_n, \quad \psi^{1,2} =  \epsilon^{\frac{\lambda_f-1}{2}} \theta^{1,2}, \quad \kappa = 1 - \frac{\epsilon^{\lambda_d}}{2},
\ee
In \eqref{p-th-general-limit}, \eqref{0-th-general-limit} and \eqref{n-1-th-general-limit} the indices $\lambda_i$, $\lambda_f$ and  $\lambda_d$ are functions of $p$ and $n$.
 At the UV point, $\epsilon=0$, the deformed sigma model is described by a CFT whose action contains the free bosonic fields $X_i$ and $X_i^*$, together with a fermionic sector. Accordingly, the exponents must satisfy the following ordering
\be
\lambda_d > \lambda_1 > \lambda_2 > ... > \lambda_n \geq 0, \qquad \lambda_f = \lambda_p. 
\ee
Although the  condition above does not determine a scaling limit uniquely, our definition of the scaling limit imposes an additional requirement: every field must participate in the interaction at first order in $\epsilon$. This condition fixes the exponents to be
\be
\label{best-limit}
\lambda_i = n-i+1, \quad \lambda_d = n+1.
\ee
Now we present the resulting Lagrangians in the scaling limit. Applying \eqref{p-th-general-limit} and \eqref{best-limit} to the Lagrangian \eqref{p-deformation_of_OSp(2n+1|2)} for $p=n$, we get 
\be
\ba{c} \label{n-th-Lagrangians-limits}
 \mathcal{\tilde L}^{(n)}_{\scriptscriptstyle{OSp(2n+1|2)}} = \dps \frac{1}{\nu} \Big(\sum^n_{j=1} \partial_{+} X_j \partial_{-} X^*_j + i e^{2 x_{n}} (1 - i e^{2 x_{n}} \Theta \Theta^*) \partial_{+} \Theta \partial_{-} \Theta^* \Big)
 \\ 
 \\ \dps  - \frac{\epsilon}{\nu} \Big( \frac{e^{2 x_{1}}}{2}   \partial_{+} X_1 \partial_{-} X^*_1 + 2 \sum^{n}_{j=2} e^{-2 x_{j-1} + 2 x_{j}} \partial_{+} X_j \partial_{-} X^*_j   
 \\
\\
+  i e^{-2 x_{n-1} + 4 x_n}(1-2 i e^{2x_n}\Theta\Theta^*)\partial_{+}\Theta\partial_{-}\Theta^* \Big) + O(\epsilon^2).   
 \ea
\ee
For the case $p=n-1$ we substitute \eqref{n-1-th-general-limit} and \eqref{best-limit} into \eqref{p-deformation_of_OSp(2n+1|2)}. This gives
\be
\ba{c} \label{n-1-th-Lagrangians-limits}
 \mathcal{\tilde L}^{(n-1)}_{\scriptscriptstyle{OSp(2n+1|2)}} = \dps \frac{1}{\nu} \Big(\sum^n_{j=1} \partial_{+} X_j \partial_{-} X^*_j + i e^{2 x_{n-1}} (1 - i e^{2 x_{n-1}} \Theta \Theta^*) \partial_{+} \Theta \partial_{-} \Theta^* \Big)
 \\ 
 \\ \dps  - \frac{\epsilon}{\nu} \Big(e^{-2x_{n-1}+2x_n}(1+2ie^{2x_{n-1}}\Theta\Theta^*)\partial_+X_n\partial_-X_n^*
+ e^{-2x_{n-1}-2x_n}(1+2ie^{2x_{n-1}}\Theta\Theta^*)\partial_+X_n^*\partial_-X_n
 \\
\\
+ \dps \sum^{n-1}_{j=2} 2 e^{-2 x_{j-1} + 2 x_{j}} \partial_{+} X_j \partial_{-} X^*_j +  i e^{-2 x_{n-2} + 4 x_{n-1}}(1-2 i e^{2x_{n-1}}\Theta\Theta^*)\partial_{+}\Theta\partial_{-}\Theta^* \Big) + O(\epsilon^2).   
 \ea
\ee
Applying \eqref{p-th-general-limit} and \eqref{best-limit} to \eqref{p-deformation_of_OSp(2n+1|2)}, we get $(p=\overline{1,n-2})$
\be
\ba{c} \label{p-th-Lagrangians-limits}
 \mathcal{\tilde L}^{(p)}_{\scriptscriptstyle{OSp(2n+1|2)}} = \dps \frac{1}{\nu} \Big(\sum^n_{j=1} \partial_{+} X_j \partial_{-} X^*_j + i e^{2 x_{p}} (1 - i e^{2 x_{p}} \Theta \Theta^*) \partial_{+} \Theta \partial_{-} \Theta^* \Big)
 \\ 
 \\ \dps  - \frac{\epsilon}{\nu} \Big( \frac{e^{2 x_{1}}}{2}   \partial_{+} X_1 \partial_{-} X^*_1  + e^{-2x_{p}+2x_{p+1}}(1+2ie^{2x_{p}}\Theta\Theta^*)\partial_+X_{p+1}\partial_-X_{p+1}^*
 \\
\\
\dps + \sum^{n}_{j=2, j \neq p} 2 e^{-2 x_{j-1} + 2 x_{j}} \partial_{+} X_j \partial_{-} X^*_j +  i e^{-2 x_{p-1} + 4 x_p}(1-2 i e^{2x_p}\Theta\Theta^*)\partial_{+}\Theta\partial_{-}\Theta^* \Big) + O(\epsilon^2).  
 \ea
\ee
Finally, for $p=0$, the resulting Lagrangian is
\be
\ba{c} \label{0-th-Lagrangians-limits}
 \mathcal{\tilde L}^{(0)}_{\scriptscriptstyle{OSp(2n+1|2)}} = \dps \frac{1}{\nu} \Big(\sum^n_{j=1} \partial_{+} X_j \partial_{-} X^*_j + i (1 - i \Theta \Theta^*) \partial_{+} \Theta \partial_{-} \Theta^* \Big)
 \\ 
 \\ \dps  - \frac{\epsilon}{\nu} \Big( \frac{e^{2 x_{1}}}{2} (1+2i\Theta\Theta^*)  \partial_{+} X_1 \partial_{-} X^*_1 + 2 \sum^{n}_{j=2} e^{-2 x_{j-1} + 2 x_{j}} \partial_{+} X_j \partial_{-} X^*_j \Big) + O(\epsilon^2).   
 \ea
\ee
Several observations follow from these expressions. First, we see that for all Lagrangians \eqref{n-th-Lagrangians-limits}, \eqref{n-1-th-Lagrangians-limits} and \eqref{p-th-Lagrangians-limits} the zeroth order in $\epsilon$ are all reproduced by the WZW action on the supercoset $OSp(2n+1|2)/OSp(2n|2)$. Indeed, consider the WZW action 
\be
\label{WZW}
S = \frac{k}{8 \pi} \int_{S^2} d^2 x \tr (J_{+} J_{-}) + \frac{k}{12 \pi}\int_B d^3 x \tr ( g^{-1} \partial g)^3,
\ee
where $\partial B = S^2$ and choose the group element in the form
\be
\label{ge}
g = e^{X} e^{\Theta}, \qquad X \in \mathbb{g}_0 =\mathbb{so}(2n+1) \oplus \mathbb{sp}(2), \quad \Theta \in \mathbb{g}_1,
\ee
where $\mathbb{g}_0$ and $\mathbb{g}_1$ are bosonic and fermionic parts of the algebra $OSp(2n+1|2)$. Since $X$ belongs to representation $\mathbb{g}_0$ hence $X = \sum^n_{i=1} X_i r^{(i)}$, where $r^{(i)}$ is a generator of $\mathbb{sp}(2)$ for each components. For  the $p$-th deformation we assume that $[r^{(i)}, \Theta] = \delta_{p i} \Theta $. Taking it into account and putting $k = \frac{1}{\nu}$, \eqref{WZW} with \eqref{ge} gives us
\be
S = \frac{1}{4 \pi} \int d^2 x \Big(\sum^n_{j=1} \partial_{+} X_j \partial_{-} X^*_j + i e^{2 x_{p}} (1 - i e^{2 x_{p}} \Theta \Theta^*) \partial_{+} \Theta \partial_{-} \Theta^* \Big), 
\ee
where $x_p = \Re (X_p)$ which is in accordance with \eqref{sub}. 
Second, for all deformations one can verify that the terms  in the second order in $\epsilon$ can be generated as counterterms between screenings in the first order in $\epsilon$. 

From such a general point of view, it is useful to illustrate the general procedure in the two lowest-rank cases,$OSp(5|2)$ and $OSp(7|2)$. Next, we concretely present how their scaling limits fit into the general framework. 

\subsubsection{$OSp(5|2)$ and $OSp(7|2)$ scaling limits}
\label{sec:scaling_limits_low}

The scaling limits for this case were studied in \cite{Alfimov:2020jpy} (see Section 4.3). For completeness, we collect here the expansions around $\epsilon=0$ for its three $\eta$-deformations. These limits differ in several respects from the general $OSp(2n+1|2)$ scaling limits described in Section \bref{sec:general-scaling}. Nevertheless, the resulting Lagrangians fit naturally into the general framework developed there. 
The scaling limit for the zeroth deformation has the form
\begin{align}
    \begin{split} \label{n2p0}
         r_1 = & \exp(-\epsilon e^{-2 x_1}) ~, \qquad r_2 = \tanh x_2 ~, \qquad \psi^a = \epsilon \theta^a ~, \qquad \kappa = 1-\frac{\epsilon^2}{2}, \\
         \tilde{\mathcal{L}}^{(0)}_{\scriptscriptstyle{OSp(5|2)}} & = \frac{1}{\nu}\Big(\partial_+X_1\partial_- X_1^* + \partial_+ X_2 \partial_- X_2^*  +i(1-i\Theta\Theta^*)\partial_+\Theta \partial_- \Theta^*\Big)
\\ & \ \ - \frac{\epsilon}{\nu} \Big(\frac12e^{2x_1}(1 + 2 i \Theta\Theta^*)\partial_+ X_1 \partial_- X_1^*
\\ & \qquad\ \ + e^{-2x_1+2x_2}\partial_+ X_2\partial_-X_2^*
+ e^{-2x_1-2x_2}\partial_+X_2^*\partial_- X_2 \Big) + O(\epsilon^2) ~.
    \end{split}
    \end{align}
 This limit is different in comparison to the general one \eqref{0-th-general-limit} and looks more like \eqref{n-1-th-general-limit}. Due to this, the Lagrangian \eqref{n2p0} has an additional screening $e^{-2x_1-2x_2}\partial_+X_2^*\partial_- X_2$ in comparison to \eqref{0-th-Lagrangians-limits}.

The scaling limit for the first ($p=1$) deformation differs form the general case \eqref{n-1-th-general-limit} only in $\lambda_d$. It is given by
\begin{align}
\begin{split} \label{n2p1}
r_1 & = \exp(-\epsilon e^{-2x_1}) ~, \qquad r_2 = \tanh x_2 ~, \qquad  \psi^a = 2\epsilon^{\frac12} \theta^a ~, \qquad \kappa = 1-\frac{\epsilon^2}{2} ~,
\\
\tilde{\mathcal{L}}^{(1)}_{\scriptscriptstyle{OSp(5|2)}} & = \frac{1}{\nu}\big(\partial_+X_1\partial_-X_1^* + \partial_+ X_2 \partial_- X_2^*
+ie^{2x_1}(1-ie^{2x_1}\Theta\Theta^*)\partial_+\Theta\partial_-\Theta^*\big)
\\ & \ \  - \frac{\epsilon}{\nu} \big(
e^{2x_1}\partial_+X_1\partial_-X_1^*
+ e^{-2x_1+2x_2}(1+2ie^{2x_1}\Theta\Theta^*)\partial_+X_2\partial_-X_2^*
\\ & \qquad \qquad \qquad \qquad \quad \ \
+ e^{-2x_1-2x_2}(1+2ie^{2x_1}\Theta\Theta^*)\partial_+X_2^*\partial_-X_2
\\ & \qquad \qquad \qquad \ \
+\frac{i}{4}e^{4x_1}(1-2ie^{2x_1}\Theta\Theta^*)\partial_+\Theta\partial_-\Theta^*
\big) + O(\epsilon^2) ~.
\end{split}
\end{align}
The Lagrangian $\tilde{\mathcal{L}}^{(1)}_{\scriptscriptstyle{OSp(5|2)}}$ structurally looks the same as \eqref{n-1-th-Lagrangians-limits} for $n=2$, but in \eqref{n2p1} coefficients before the first term in the second line and the term in the forth line are different from ones in \eqref{n-1-th-Lagrangians-limits}.

For the case of the $p=2$ the scaling limit takes the form\footnote{Results, given in \cite{Alfimov:2020jpy}, eq. (4.48), are reproduced after the change $\epsilon \to \epsilon^{\frac{1}{2}}$.} 
\begin{align}
\begin{split}\label{n2p2}
r_1 & = \exp(-\epsilon^2 e^{-2x_1}) ~, \qquad r_2 = \exp(-\epsilon e^{\pm2x_2}) ~, \qquad  \psi^a = 2\epsilon^{\frac12} \theta^a ~, \qquad \kappa = 1-\frac{\epsilon^4}{2} ~,
\\
\tilde{\mathcal{L}}^{(2)}_{\scriptscriptstyle{OSp(5|2)}} & = \frac{1}{\nu}\big(\partial_+X_1\partial_-X_1^* + \partial_+ X_2 \partial_- X_2^*\big)
+ie^{2x_2}(1-ie^{2x_2}\Theta\Theta^*)\partial_+\Theta\partial_-\Theta^*\big)
\\ &  \ \  - \frac{\epsilon}{\nu} \big(
2e^{-2x_1\pm2x_2}\partial_+ X_2\partial_- X_2^*
+i e^{-2 x_1 + 4 x_2}(1-2ie^{2x_2}\Theta\Theta^*)\partial_+\Theta\partial_-\Theta^*
\big) + O(\epsilon^2) ~, 
\end{split}
\end{align}
and again, it differs from \eqref{p-th-general-limit} only in $\lambda_d$. The Lagrangian \eqref{n2p2} coincides with \eqref{n-th-Lagrangians-limits} for $n=2$. 

\paragraph{$OSp(7|2)$.} For this case we have 4 different $\eta$-deformations. They perfectly fit into the general procedure, described in \bref{sec:general-scaling}, here we list corresponding  scaling limits and Lagrangians for future needs. For all deformations we set $\kappa = 1-\frac{\epsilon^4}{2}$ and:
\begin{enumerate}
    \item $p=3$
\be
r_1 = \exp( - \epsilon^3 e^{-2 x_1}), \quad r_2 = \exp(- \epsilon^2 e^{-2 x_2}), \quad r_3 = \exp(- \epsilon e^{\pm2 x_3}), \quad \psi^a = 2 \epsilon^{\frac{1}{2}} \theta^a, \quad 
\ee
\be
\ba{c} \label{n3p3}
\dps \mathcal{\tilde L}_{\scriptscriptstyle{OSp(7|2)}}^{(3)} = \frac{1}{\nu} \Big(\sum^{3}_{i=1} \partial_{+} X_{i} \partial_{-} X_{i}^* +ie^{2x_3}(1-ie^{2x_3}\Theta\Theta^*)\partial_+\Theta\partial_-\Theta^*\Big)
\\  
\\
\dps -\frac{\epsilon}{\nu} \Big(\frac{1}{2} e^{-2 x_1 } \partial_{+} X_{1} \partial_{-} X_{1}^* + 2 e^{-2 x_1 + 2 x_2} \partial_{+} X_{2} \partial_{-} X_{2}^* + 2 e^{-2 x_2 \pm 2 x_3} \partial_{+} X_{3} \partial_{-} X_{3}^* 
\\
\\
+ i e^{-2 x_2 + 4 x_3}(1-2ie^{2x_2}\Theta\Theta^*)\partial_+\Theta\partial_-\Theta^* \Big)+\cO(\epsilon^2). 
\ea
\ee
\item $p=2$
\be
r_1 = \exp(- \epsilon^2 e^{-2 x_1}), \quad r_2 = \exp(- \epsilon e^{-2 x_2}), \quad r_3 = \tanh  x_3, \quad \psi^a = 2 \epsilon^{\frac{1}{2}} \theta^a, 
\ee
\be
\ba{c}\label{n3p2}
\dps \mathcal{\tilde L}_{\scriptscriptstyle{OSp(7|2)}}^{(2)} = \frac{1}{\nu} \Big(\sum^{3}_{i=1} \partial_{+} X_{i} \partial_{-} X_{i}^* +ie^{2x_2}(1-ie^{2x_2}\Theta\Theta^*)\partial_+\Theta\partial_-\Theta^*\Big)
\\  
\\
\dps -\frac{\epsilon}{\nu} \Big( (1+ 2 i \Theta\Theta^*) e^{-2x_2 + 2 x_3} \partial_{+} X_{3} \partial_{-} X_{3}^* + (1+ 2 i \Theta\Theta^*) e^{-2 x_3 - 2 x_2} \partial_{+} X_{3}^* \partial_{-} X_{3} \\
\\
+ 2 e^{-2x_1 + 2x_2}\partial_{+} X_{2} \partial_{-} X_{2}^* + i e^{-2 x_1 + 4 x_2}(1-2ie^{2x_2}\Theta\Theta^*)\partial_+\Theta\partial_-\Theta^* \Big) +\cO(\epsilon^2).
\ea
\ee
\item $p=1$
\be
r_1 = \exp(- \epsilon^3 e^{-2 x_1}), \quad r_2 = \exp(- \epsilon^2 e^{-2 x_2}), \quad r_3 = \exp(- \epsilon e^{-2 x_3}), \quad \psi^a = 2 \epsilon^{\frac{3}{2}} \theta^a, 
\ee
\be
\ba{c}\label{n3p1}
\dps \mathcal{\tilde L}_{\scriptscriptstyle{OSp(7|2)}}^{(1)} = \frac{1}{\nu} \Big(\sum^{3}_{i=1} \partial_{+} X_{i} \partial_{-} X_{i}^* +ie^{2x_1}(1-ie^{2x_1}\Theta\Theta^*)\partial_+\Theta\partial_-\Theta^*\Big)
\\  
\\
\dps -\frac{\epsilon}{\nu}  \Big(\frac{1}{2} e^{-2 x_1 } \partial_{+} X_{1} \partial_{-} X_{1}^* + 2 e^{-2 x_1 + 2 x_2} (1 + 2 i e^{2x_1}\Theta \Theta^*) \partial_{+} X_{2}^* \partial_{-} X_{2}   \\
\\
\dps +2 e^{-2 x_2 + 2x_3} \partial_{+} X_{3} \partial_{-} X_{3}^* + \frac{i}{4} e^{4 x_1}(1-2ie^{2x_1}\Theta\Theta^*)\partial_+\Theta\partial_-\Theta^*
\Big) + \cO(\epsilon^2).
\ea
\ee
\item $p=0$
\be
r_1 = \exp(- \epsilon^3 \epsilon^{-2 x_1}), \quad r_2 = \exp(- \epsilon^2 e^{-2 x_2}), \quad r_3 = \exp(- \epsilon e^{-2 x_3}), \quad \psi^a =  \epsilon^2 \theta^a, 
\ee
\be
\ba{c} \label{n3p0}
\dps \mathcal{\tilde L}_{\scriptscriptstyle{OSp(7|2)}}^{(0)} = \frac{1}{\nu} \left(\sum^{3}_{i=1} \partial_{+} X_{i} \partial_{-} X_{i}^* +i(1-i\Theta\Theta^*)\partial_+\Theta\partial_-\Theta^*\right)
\\  
\\
\dps -\frac{\epsilon}{\nu}  \Big(\frac{1}{2} e^{-2 x_1 } (1 + 2i \Theta\Theta^*)\partial_{+} X_{1} \partial_{-} X_{1}^* + 2 e^{-2 x_1 + 2 x_2} \partial_{+} X_{2}^* \partial_{-} X_{2}  + 2 e^{2 x_3 - 2x_2} \partial_{+} X_{3} \partial_{-} X_{3}^*  \Big)+\cO(\epsilon^2). 
\ea
\ee
\end{enumerate}

These Lagrangians indeed match the results of Section \bref{sec:general-scaling} for $n=3$: \eqref{n3p3} coincides with \eqref{n-th-Lagrangians-limits}, \eqref{n3p2} is \eqref{n-1-th-Lagrangians-limits}, \eqref{n3p1} becomes \eqref{p-th-Lagrangians-limits} for $p=1$ and \eqref{n3p0} is \eqref{0-th-Lagrangians-limits}. 

\subsection{Theories in the strong-coupling limit from the diagrams} \label{sec:strong-coupling-diagrams}
 
In this section we explain how to reconstruct the Lagrangians obtained in the scaling limits of the previous section from the theories associated with the diagrams introduced in Section \bref{sec:diagrams}. To date, such a correspondence was established only for one deformation of $OSp(5|2)$ \eqref{n2p1} in \cite{Alfimov:2020jpy}. The action of theories, presented here, have a different normalization in comparison to sigma-model Lagrangians above 
\be
S = \frac{1}{4\pi}\int d^2 x \mathcal{L}^{\sigma} , \qquad S = \int d^2 x \mathcal{L}^{diagrams}
\ee

\subsubsection{Short review}

We begin with a brief recall of the procedure for obtaining the actions from the diagrams, which was introduced in \cite{Alfimov:2020jpy}. We perturb the free theory of the fields $\Phi_i, \varphi_i$ and $\boldsymbol{\epsilon}$ 
 by appropriate screenings that are light in the strong coupling regime $b\to \infty$. Notice that typically such theories require infinitely many counterterms. 
 
In contrast to the weak-coupling regime $b\rightarrow0$, we fermionize only field $\epsilon$ (the free part and the imaginary exponents) as follows
\begin{equation}\label{sigma model-boson-fermion-correspondence}
\left\{\frac{1}{8\pi}(\partial_\mu \boldsymbol{\epsilon})^2,e^{\pm\frac{i\beta}{b}\boldsymbol{\epsilon}}\right\}
\rightarrow
\left\{i\bar{\vartheta}\gamma^{\mu}\partial_{\mu}\vartheta+\frac{\pi}{2(1+b^2)}(\bar{\vartheta}\gamma^{\mu}\vartheta)^2,\bar{\vartheta}\gamma_{\pm}\vartheta\right\}~.
\end{equation}
Hence, any Lagrangian we deal with can be schematically presented in the form
\be
\label{L-diagrams}
\mathcal{L} = \mathcal{L}_{\scriptscriptstyle{\text{free}}}+ \mathcal{L}_{\scriptscriptstyle{\text{screenings}}} + \mathcal{L}_{\scriptscriptstyle{\text{1st-order}}}, 
\ee
where $\mathcal{L}_{\scriptscriptstyle{\text{free}}}$ is a free action of bosonic fields $(\Phi_i, \varphi_i), ~ i = \overline{1,n}$, $\mathcal{L}_{\scriptscriptstyle{\text{screenings}}}$ stands for screenings containing the bosonic fields, and $\mathcal{L}_{\scriptscriptstyle{\text{1st-order}}}$ has the following form
\be
\label{FO_action}
    \mathcal{L}_{\scriptscriptstyle{\text{1st-order}}}=i\bar{\vartheta}\gamma^{\mu}\partial_{\mu}\vartheta+\frac{\pi}{2(1+b^2)}(\bar{\vartheta}\gamma^{\mu}\vartheta)^2+\bar{\vartheta}\gamma_{+}\vartheta A_{+}+\bar{\vartheta}\gamma_{-}\vartheta A_{-}+\frac{b^2}{4\pi}A_+A_- ~. 
\ee   
In \eqref{FO_action} $A_{\pm}$ depend on the bosonic fields and come from counterterms with free bosonic action and screenings, which were included (before fermionization \eqref{sigma model-boson-fermion-correspondence}) fields $\epsilon$ and $\Phi, \varphi$ together. The last term in \eqref{FO_action} is a counterterm between the third and the fourth terms.  Next, it is convenient to represent $\vartheta = (i \chi,~ \theta^*)^T$ and integrate over $\chi$ (see section 3.2 in \cite{Alfimov:2020jpy} for details), so in the limit of $b\rightarrow\infty$ one obtains
\begin{equation}
\label{L_effective}
\mathcal{L}^{\textrm{eff}}_{\scriptscriptstyle{OSp(2n+1|2)}}= \mathcal{L}_{\scriptscriptstyle{\text{free}}}+ \mathcal{L}_{\scriptscriptstyle{\text{screenings}}} + \frac{b^2}{8\pi}\Big(\partial\theta^*\bar{\partial}\theta \,\Big(A_+^{-1}-\frac{1}{4}A_+^{-2}\theta\theta^*\Big)+\theta\theta^{*}A_-+2A_+A_-\Big)+O(1) ~.
\end{equation}

\subsubsection{Scaling limits of $OSp(2n+1|2)$ deformations from diagrams}

The  diagrams for the all deformation of the $OSp(2n+1|2)$ can be found by various injections of the $O(2n+1)$ diagram. In principle, we can consider the injection of all inner roots ($\boldsymbol{\alpha}_k, k = \overline{3, 2n-1}$), but for the outer roots $\boldsymbol{\alpha}_{1,2}$ and $\boldsymbol{\alpha}_{2n,2n+1}$ there are two situations: the injection of one root and the injection of pair of roots together. As result, we have $(2n-3) + 4 = 2n+1$ different diagrams for  the $OSp(2n+1|2)$ and only $n+1$ different deformations. 

To describe which one of the  $OSp(2n+1|2)$ diagrams correspond to certain deformation, we start from the $p=0$ case, which corresponds to the injection of the root $\boldsymbol{\alpha}_1$. The diagram is  

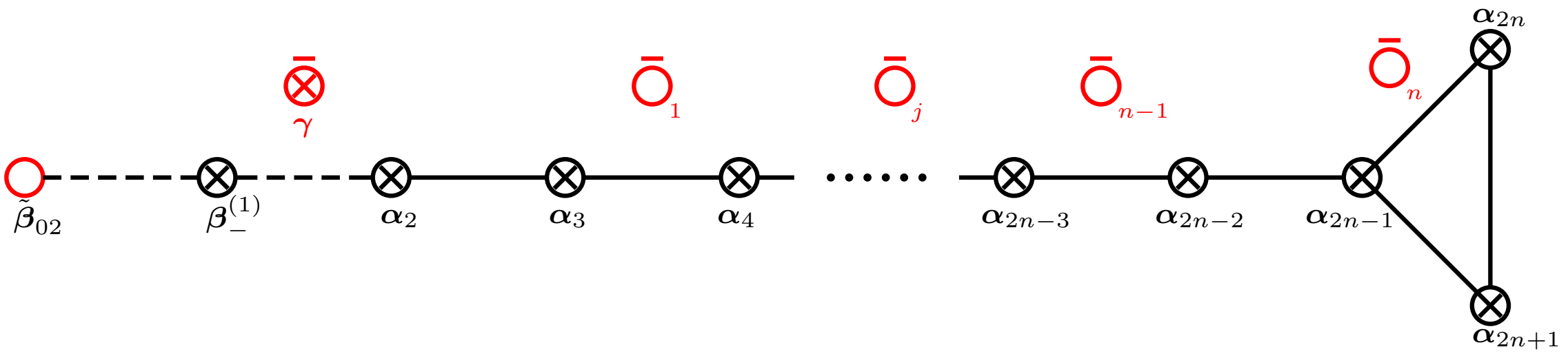
\begin{figure}[H]
    \centering
\begin{picture}(300,90)(275,88)
    \Thicklines
    \unitlength 5pt

   {\color{red} \put(43,25){\circle{2}}}
    
    \put(44,25){\line(1,0){1.0}}
    \put(45.5,25){\line(1,0){1.0}}
    \put(47,25){\line(1,0){1.0}}
    \put(48.5,25){\line(1,0){1.0}}
    \put(50,25){\line(1,0){1.0}}
    \put(51.5,25){\line(1,0){1.0}}

    \put(53.5,25){\circle{2}}
    \put(52.9,24.4){\line(1,1){1.2}}
    \put(52.9,25.6){\line(1,-1){1.2}}

    \put(54.5,25){\line(1,0){1.2}}
    \put(56.2,25){\line(1,0){1.0}}
    \put(57.7,25){\line(1,0){1.0}}
    \put(59.2,25){\line(1,0){1.0}}
    \put(60.7,25){\line(1,0){1.2}}

    {\color{red}
    \put(58.25,30){\circle{2}}
    \put(57.65,29.4){\line(1,1){1.2}}
    \put(57.65,30.6){\line(1,-1){1.2}}
    \put(57.65,31.5){\line(1,0){1.2}}
    \put(57.65, 27.5){$\scriptstyle{\boldsymbol{\gamma}}$}
    }

    \put(63,25){\circle{2}}
    \put(62.4,24,4){\line(1,1){1.2}}
    \put(62.4,25,6){\line(1,-1){1.2}}
    \put(73.5,25){\line(1,0){7.5}}
    \put(64,25){\line(1,0){7.5}}
    
    \put(72.5,25){\circle{2}}
    \put(71.9,24,4){\line(1,1){1.2}}
    \put(71.9,25,6){\line(1,-1){1.2}}

    {\color{red}
    \put(77.25,30){\circle{2}}
    \put(76.65,31.5){\line(1,0){1.2}}
    \put(78.15, 28.5){$\scriptstyle{_1}$}
    }

    \put(82,25){\circle{2}}
    \put(81.4,24,4){\line(1,1){1.2}}
    \put(81.4,25,6){\line(1,-1){1.2}}
    \put(83,25){\line(1,0){2}}
    
    \put(87,25){\circle{.2}}
    \put(88,25){\circle{.2}}
    \put(89,25){\circle{.2}}

    {\color{red}
    \put(90.5,30){\circle{2}}
    \put(89.9,31.5){\line(1,0){1.2}}
    \put(91.4, 28.5){$\scriptstyle{_j}$}
    }
    
    \put(90,25){\circle{.2}}
    \put(91,25){\circle{.2}}
    \put(92,25){\circle{.2}}
    \put(94,25){\line(1,0){2}}
    \put(97,25){\circle{2}}
    \put(96.4,24,4){\line(1,1){1.2}}
    \put(96.4,25,6){\line(1,-1){1.2}}
    \put(98,25){\line(1,0){7.5}}

     {\color{red}
    \put(101.75,30){\circle{2}}
    \put(101.15,31.5){\line(1,0){1.2}}
    \put(102.65, 28.5){$\scriptstyle{_{n-1}}$}
    }
    
    \put(106.5,25){\circle{2}}
    \put(105.9,24,4){\line(1,1){1.2}}
    \put(105.9,25,6){\line(1,-1){1.2}}
    \put(107.5,25){\line(1,0){7.5}}
    \put(116,25){\circle{2}}
    \put(115.4,24,4){\line(1,1){1.2}}
    \put(115.4,25,6){\line(1,-1){1.2}}
    \put(115.4,24,4){\line(1,1){8.2}}
    \put(115.4,25,6){\line(1,-1){8.2}}
    
    {\color{red}
    \put(117.5,31){\circle{2}}
    \put(116.9,32.5){\line(1,0){1.2}}
    \put(118.4, 29.5){$\scriptstyle{_n}$}
    }

    \put(123,32){\circle{2}}
    \put(123,18){\circle{2}}
    \put(122.4,32.6){\line(1,-1){1.2}}
    \put(122.4,17.4){\line(1,1){1.2}}
    \put(123,19){\line(0,1){12}}

    \put(42.4,22.3){$\scriptstyle{\tilde{\boldsymbol{\beta}}_{02}}$}
    \put(52.9,22.3){$\scriptstyle{\boldsymbol{\beta}^{(1)}_{-}}$}
     \put(62.4,22.5){$\scriptstyle{\boldsymbol{\alpha}_{2}}$}
    \put(71.6,22.5){$\scriptstyle{\boldsymbol{\alpha}_{3}}$}
    \put(80.8,22.5){$\scriptstyle{\boldsymbol{\alpha}_{4}}$}
    \put(95.2,22.5){$\scriptstyle{\boldsymbol{\alpha}_{2n-3}}$}
     \put(104.7,22.5){$\scriptstyle{\boldsymbol{\alpha}_{2n-2}}$}
     \put(112.9,22.5){$\scriptstyle{\boldsymbol{\alpha}_{2n-1}}$}
    \put(122,16){$\scriptstyle{\boldsymbol{\alpha}_{2n+1}}$}
    \put(122,33.5){$\scriptstyle{\boldsymbol{\alpha}_{2n}}$}
  \end{picture}
 \caption{The diagram describes the $p=0$ deformation of the $OSp(2n+1|2)$ sigma-model where the screenings participating in the first order interaction are in red. Red circles with the line above and an index $j$ below occur at every step between $\boldsymbol{\alpha}_{2j+1}$ and $\boldsymbol{\alpha}_{2j+2}$ and denote the dressed screeening $\boldsymbol{\beta}_{2j+1, 2j+2}$.}
      \label{fig:s0}
\end{figure}

From this diagram one needs to take red screenings and after the change of the fields it gives us the Lagrangian \eqref{p-th-Lagrangians-limits} for $p=0$.

Next up, we have a diagram of injection of two roots  $\boldsymbol{\alpha}_{1,2}$ together, and after another diagrams of injection $\boldsymbol{\alpha}_k, k = \overline{3,2n-1}$. We claim that the Lagrangian of the $p$-th deformation \eqref{p-th-Lagrangians-limits} can be read off from the diagram, which depicts the injection of the root $\boldsymbol{\alpha}_{2p+1}$. In other words, among all injection diagrams we match the injection of the first root with the $0$-th deformation and then, walking on the diagram to the right, doing the injection of the every second root. In this sense, the injection of the root $\boldsymbol{\alpha}_3$ corresponds to the $p=1$ deformation, and the diagram has the form 

\begin{figure}[H]
    \centering
    \begin{picture}(300,90)(275,88)
    \Thicklines
    \unitlength 5pt
     {\color{red}
    \put(44,24.7){\circle{2}}
    \put(43.4,26.2){\line(1,0){1.2}}
    \put(44.9,23){$\scriptstyle{_0}$}}

    \put(48,32){\circle{2}}
    \put(48,18){\circle{2}}
    \put(47.4,31.4){\line(1,1){1.2}}
    \put(47.4,32.6){\line(1,-1){1.2}}
    \put(47.4,18.6){\line(1,-1){1.2}}
    \put(47.4,17,4){\line(1,1){1.2}}
    \put(48,19){\line(0,1){12}}

    \put(54.4,24,4){\line(-1,-1){0.6}}
    \put(53.4,23,4){\line(-1,-1){0.6}}
    \put(52.4,22,4){\line(-1,-1){0.6}}
    \put(51.4,21,4){\line(-1,-1){0.6}}
    \put(50.4,20,4){\line(-1,-1){0.6}}
    \put(49.4,19,4){\line(-1,-1){0.6}}
    
    \put(54.4,25,6){\line(-1,1){0.6}}
    \put(53.4,26,6){\line(-1,1){0.6}}
    \put(52.4,27,6){\line(-1,1){0.6}}
    \put(51.4,28,6){\line(-1,1){0.6}}
    \put(50.4,29,6){\line(-1,1){0.6}}
    \put(49.4,30,6){\line(-1,1){0.6}}

    {\color{red}
    \put(55,25){\circle{2}}
    \put(54.4,24,4){\line(1,1){1.2}}
    \put(54.4,25,6){\line(1,-1){1.2}}}
    \put(54,22.2){$\scriptstyle{\boldsymbol \beta}^{(1)}_{1}$}

    \put(63.5,22.2){$\scriptstyle{\boldsymbol \beta}^{(1)}_{2}$}
    
    \put(56,25){\line(1,0){1.0}}
    \put(57.4,25){\line(1,0){1.0}}
    \put(58.8,25){\line(1,0){1.0}}
    \put(60.2,25){\line(1,0){1.0}}
    \put(61.6,25){\line(1,0){1.0}}
    \put(63,25){\line(1,0){0.6}}

    {\color{red}
    \put(69.25,30){\circle{2}}
    \put(68.65,30.6){\line(1,-1){1.2}}
    \put(68.65,29.4){\line(1,1){1.2}}
    \put(68.65,31.5){\line(1,0){1.2}}}
    \put(68.25,27.3){$\scriptstyle{\boldsymbol \beta}^{(1)}_{+}$}

    {\color{red}
    \put(44,24.7){\circle{2}}
    \put(43.4,26.2){\line(1,0){1.2}}}

    \put(64.5,25){\circle{2}}
    \put(63.9,24,4){\line(1,1){1.2}}
    \put(63.9,25,6){\line(1,-1){1.2}}

    \put(65.5,25){\line(1,0){1.0}}
    \put(66.9,25){\line(1,0){1.0}}
    \put(68.3,25){\line(1,0){1.0}}
    \put(69.8,25){\line(1,0){1.0}}
    \put(71.2,25){\line(1,0){1.0}}
    \put(72.6,25){\line(1,0){0.5}}

    \put(74,25){\circle{2}}
    \put(73.4,24,4){\line(1,1){1.2}}
    \put(73.4,25,6){\line(1,-1){1.2}}
    \put(75,25){\line(1,0){2}}
    
    \put(79,25){\circle{.2}}
    \put(80,25){\circle{.2}}
    \put(81,25){\circle{.2}}

    {\color{red}
    \put(81.5,30){\circle{2}}
    \put(80.9,31.5){\line(1,0){1.2}}
    \put(82.4,28.5){$\scriptstyle{_{j}}$}}
    
    \put(82,25){\circle{.2}}
    \put(83,25){\circle{.2}}
    \put(84,25){\circle{.2}}
    \put(86,25){\line(1,0){2}}
    \put(89,25){\circle{2}}
    \put(88.4,24,4){\line(1,1){1.2}}
    \put(88.4,25,6){\line(1,-1){1.2}}
    \put(90,25){\line(1,0){7.5}}
    \put(98.5,25){\circle{2}}
    \put(97.9,24,4){\line(1,1){1.2}}
    \put(97.9,25,6){\line(1,-1){1.2}}
    \put(99.5,25){\line(1,0){7.3}}

    {\color{red}
    \put(94,30){\circle{2}}
    \put(93.4,31.5){\line(1,0){1.2}}
    \put(94.9,28.5){$\scriptstyle{_{n-1}}$}}

    {\color{red}
    \put(109,31){\circle{2}}
    \put(108.4,32.5){\line(1,0){1.2}}
    \put(109.9,29.5){$\scriptstyle{_{n}}$}
    }
    
    \put(107,25){\circle{2}}
    \put(106.4,24,4){\line(1,1){1.2}}
    \put(106.4,25,6){\line(1,-1){1.2}}
    \put(106.4,24,4){\line(1,1){8.2}}
    \put(106.4,25,6){\line(1,-1){8.2}}
    \put(114,32){\circle{2}}
    \put(114,18){\circle{2}}
    \put(113.4,32.6){\line(1,-1){1.2}}
    \put(113.4,17.4){\line(1,1){1.2}}
    \put(114,19){\line(0,1){12}}
   
    \put(45.5,16){$\scriptstyle{\boldsymbol{\alpha}_{1}}$}
    \put(45.5,33.5){$\scriptstyle{\boldsymbol{\alpha}_{2}}$}
     \put(73.1,22.5){$\scriptstyle{\boldsymbol{\alpha}_{4}}$}
    \put(86.2,22.5){$\scriptstyle{\boldsymbol{\alpha}_{2n-3}}$}
     \put(95.7,22.5){$\scriptstyle{\boldsymbol{\alpha}_{2n-2}}$}
     \put(103.9,22.5){$\scriptstyle{\boldsymbol{\alpha}_{2n-1}}$}
    \put(113.5,16){$\scriptstyle{\boldsymbol{\alpha}_{2n+1}}$}
    \put(113.5,33.5){$\scriptstyle{\boldsymbol{\alpha}_{2n}}$}
  \end{picture}
  \caption{The diagram describes the $p=1$ deformation of the $OSp(2n+1|2)$ sigma-model where the screenings participating in the first order interaction are in red. Red circles with the line above and an index $j$ below occur at every step between $\boldsymbol{\alpha}_{2j+1}$ and $\boldsymbol{\alpha}_{2j+2}$ and denote the dressed screeening $\boldsymbol{\beta}_{2j+1, 2j+2}$.}
    \label{fig:s1}
    \end{figure}
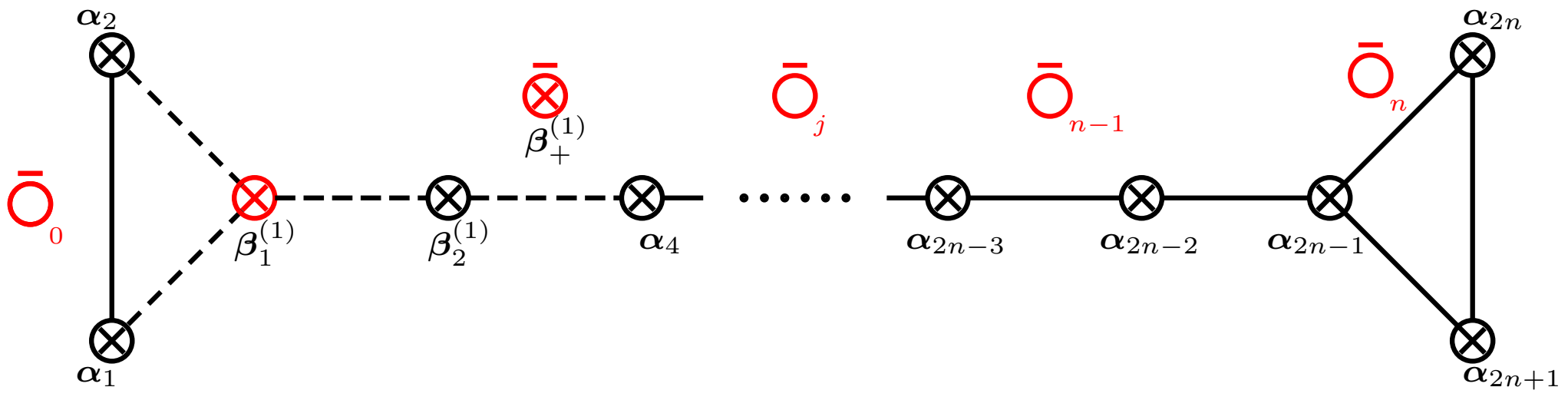

From this diagram one needs to take red screenings and after the change of the fields it gives us the Lagrangian \eqref{p-th-Lagrangians-limits} for $p=1$.

The diagram below shows which screenings we need to take in order to get the Lagrangian of the $p$-th ($p=\overline{2, n-2}$) deformation

\begin{figure}[H]
    \centering
\begin{picture}(300,90)(275,88)
    \Thicklines
    \unitlength 5pt
    \put(48,32){\circle{2}}
    \put(48,18){\circle{2}}
    \put(54.4,24,4){\line(-1,-1){7}}
    \put(54.4,25,6){\line(-1,1){7}}
    \put(47.4,31.4){\line(1,1){1.2}}
    \put(47.4,18.6){\line(1,-1){1.2}}
    \put(48,19){\line(0,1){12}}
    \put(55,25){\circle{2}}
    \put(54.4,24,4){\line(1,1){1.2}}
    \put(54.4,25,6){\line(1,-1){1.2}}
    \put(56,25){\line(1,0){4.65}}
    \put(61.5,25){\circle{2}}
    \put(60.9,24,4){\line(1,1){1.2}}
    \put(60.9,25,6){\line(1,-1){1.2}}
    \put(62.5,25){\line(1,0){2}}
   
     \put(66,25){\circle{.2}}
     \put(67,25){\circle{.2}}
     \put(68,25){\circle{.2}}

    \put(70,25){\line(1,0){2}}
    \put(73,25){\circle{2}} 
    \put(72.4,24,4){\line(1,1){1.2}}
    \put(72.4,25,6){\line(1,-1){1.2}}
    {\color{red}
    \put(81.5,25){\circle{2}} 
    \put(80.9,24,4){\line(1,1){1.2}}
    \put(80.9,25,6){\line(1,-1){1.2}}}
    \put(80.9,22.5){$\scriptstyle{\boldsymbol \beta}^{(p)}_{1}$}

    \put(88.5,25){\circle{2}} 
    \put(87.9,24,4){\line(1,1){1.2}}
    \put(87.9,25,6){\line(1,-1){1.2}}
    \put(96,25){\circle{2}} 
    \put(95.4,24,4){\line(1,1){1.2}}
    \put(95.4,25,6){\line(1,-1){1.2}}
    \put(87.9,22.5){$\scriptstyle{\boldsymbol \beta}^{(p)}_{2}$}
    \put(97,25){\line(1,0){2}}

     \put(74,25){\line(1,0){1}}
     \put(75.5,25){\line(1,0){1}}
     \put(77,25){\line(1,0){1}}
     \put(78.5,25){\line(1,0){1}}
     \put(80,25){\line(1,0){0.5}}

     \put(82.5,25){\line(1,0){1}}
     \put(84,25){\line(1,0){1}}
     \put(85.5,25){\line(1,0){1}}
     \put(87,25){\line(1,0){0.5}}

     \put(89.5,25){\line(1,0){1}}
     \put(91,25){\line(1,0){1}}
     \put(92.5,25){\line(1,0){1}}
     \put(94,25){\line(1,0){1}}



     \put(100.5,25){\circle{.2}}
     \put(101.5,25){\circle{.2}}
     \put(102.5,25){\circle{.2}}
    
    \put(104,25){\line(1,0){2}}
    \put(107,25){\circle{2}}
    \put(106.4,24,4){\line(1,1){1.2}}
    \put(106.4,25,6){\line(1,-1){1.2}}
    \put(108,25){\line(1,0){6}}
    \put(115,25){\circle{2}}
    \put(114.4,24,4){\line(1,1){1.2}}
    \put(114.4,25,6){\line(1,-1){1.2}}
    \put(114.4,24,4){\line(1,1){8.2}}
    \put(114.4,25,6){\line(1,-1){8.2}}
    \put(122,32){\circle{2}}
    \put(122,18){\circle{2}}
    \put(121.4,32.6){\line(1,-1){1.2}}
    \put(121.4,17.4){\line(1,1){1.2}}
    \put(122,19){\line(0,1){12}}

    {\color{red}
    \put(44,24.7){\circle{2}}
    \put(43.4,26.2){\line(1,0){1.2}}
    \put(44.9,23.2){$\scriptstyle{_0}$}}

    {\color{red}
     \put(58,30){\circle{2}}
     \put(57.4,31.5){\line(1,0){1.2}}
    \put(58.9,28.5){$\scriptstyle{_1}$}}
    
    {\color{red}
     \put(65.5,30){\circle{2}}
     \put(64.9,31.5){\line(1,0){1.2}}
    \put(66.4,28.5){$\scriptstyle{_j}$}}

 {\color{red}
     \put(90.25,30){\circle{2}}
     \put(89.65,30.6){\line(1,-1){1.2}}
    \put(89.65,29.4){\line(1,1){1.2}}
     \put(89.65,31.5){\line(1,0){1.2}}}
    \put(89.65,27.5){$\scriptstyle{\boldsymbol \beta}^{(p)}_{+}$}

      {\color{red}
     \put(99.5,30){\circle{2}}
     \put(98.9,31.5){\line(1,0){1.2}}
    \put(100.4,28.5){$\scriptstyle{_j}$}}
   
    {\color{red}
     \put(114,31){\circle{2}}
     \put(113.4,32.5){\line(1,0){1.2}}
    \put(114.9,29.5){$\scriptstyle{_n}$}}

    \put(43.5,16){$\scriptstyle{\boldsymbol{\alpha}_{1}}$}
    \put(43.5,33.5){$\scriptstyle{\boldsymbol{\alpha}_{2}}$}
    \put(52.4,22.5){$\scriptstyle{\boldsymbol{\alpha}_{3}}$}
    \put(58.9,22.5){$\scriptstyle{\boldsymbol{\alpha}_{4}}$}
    
     \put(69.4,22.5){$\scriptstyle{\boldsymbol{\alpha}_{2p}}$}
     \put(91.9,22.5){$\scriptstyle{\boldsymbol{\alpha}_{2p+2}}$}

    \put(102.7,22.5){$\scriptstyle{\boldsymbol{\alpha}_{2n-2}}$}
     \put(108.9,22.5){$\scriptstyle{\boldsymbol{\alpha}_{2n-1}}$}
    \put(117,16){$\scriptstyle{\boldsymbol{\alpha}_{2n+1}}$}
    \put(117,33.5){$\scriptstyle{\boldsymbol{\alpha}_{2n}}$}
  \end{picture}
 \caption{The diagram for the the $p$-th ($p=\overline{2,n-2}$) deformation of the $OSp(2n+1|2)$ sigma-model where the screenings participating in the first order interaction are in red. We see that there is a region with dashed lines between roots $\boldsymbol{\alpha}_{2p}$ and $\boldsymbol{\alpha}_{2p+2}$, corresponding to the injection of the root $\boldsymbol{\alpha}_{2p+1}$. Red circles with the line above and an index $j$ below occur at every step between $\boldsymbol{\alpha}_{2j+1}$ and $\boldsymbol{\alpha}_{2j+2}$ and denote the dressed screeening $\boldsymbol{\beta}_{2j+1, 2j+2}$.}
    \label{fig:sp}
\end{figure}
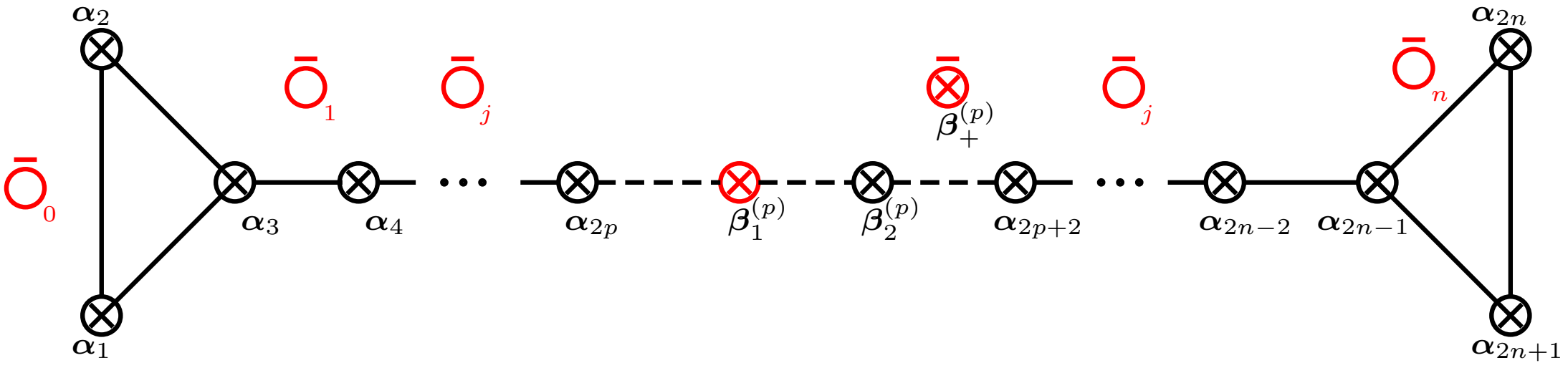

From this diagram one needs to take red screenings and after the change of the fields it gives us the Lagrangian \eqref{p-th-Lagrangians-limits} for the corresponding $p$.

 For the case $p=n-1$ we have the following diagram corresponding to the injection of root $\boldsymbol{\alpha}_{2n-1}$
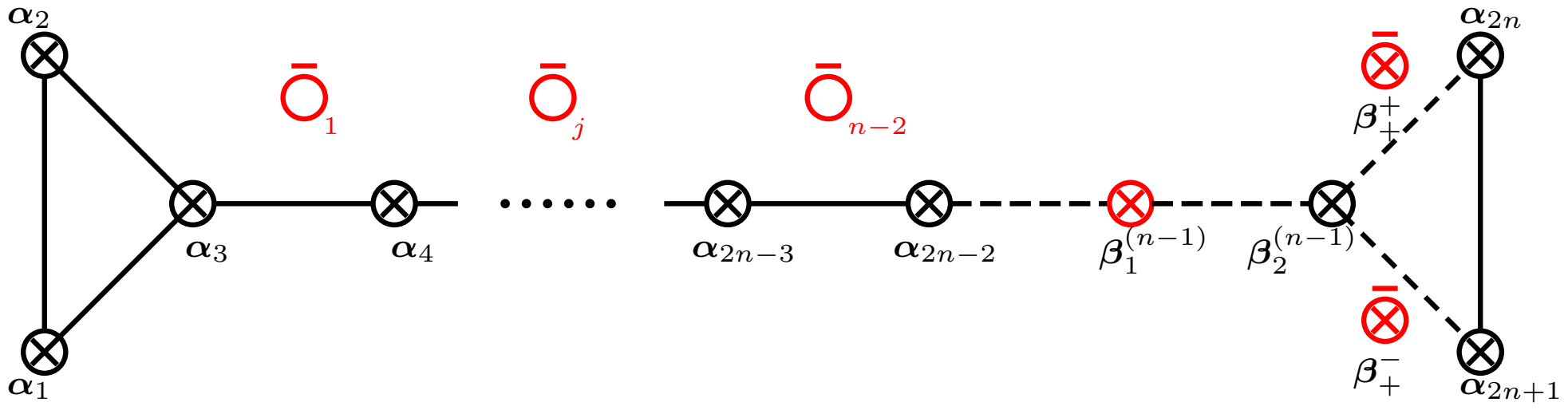
\begin{figure}[H]
    \centering
\begin{picture}(300,90)(275,88)
    \Thicklines
    \unitlength 5pt
    \put(48,32){\circle{2}}
    \put(48,18){\circle{2}}
    \put(54.4,24,4){\line(-1,-1){7}}
    \put(54.4,25,6){\line(-1,1){7}}
    \put(47.4,31.4){\line(1,1){1.2}}
    \put(47.4,18.6){\line(1,-1){1.2}}
    \put(48,19){\line(0,1){12}}
    \put(55,25){\circle{2}}
    \put(54.4,24,4){\line(1,1){1.2}}
    \put(54.4,25,6){\line(1,-1){1.2}}
    \put(65.5,25){\line(1,0){2}}
    \put(56,25){\line(1,0){7.5}}
    \put(64.5,25){\circle{2}}
    \put(63.9,24,4){\line(1,1){1.2}}
    \put(63.9,25,6){\line(1,-1){1.2}}

   {\color{red}
    \put(60.25,30){\circle{2}}
    \put(59.65,31.5){\line(1,0){1.2}}
    \put(61.15,28.5){$\scriptstyle{_1}$}}

  {\color{red}
    \put(71.25,30){\circle{2}}
    \put(70.65,31.5){\line(1,0){1.2}}
    \put(72.15,28.5){$\scriptstyle{_j}$}}
    
     \put(69,25){\circle{.2}}
     \put(70,25){\circle{.2}}
     \put(71,25){\circle{.2}}
     \put(72,25){\circle{.2}}
     \put(73,25){\circle{.2}}
     \put(74,25){\circle{.2}}

    \put(76.5,25){\line(1,0){2}}
    \put(79.5,25){\circle{2}}
    \put(78.9,24,4){\line(1,1){1.2}}
    \put(78.9,25,6){\line(1,-1){1.2}}

    {\color{red}
    \put(84.25,30){\circle{2}}
    \put(83.65,31.5){\line(1,0){1.2}}
    \put(85.15,28.5){$\scriptstyle{_{n-2}}$}}
    
    \put(80.5,25){\line(1,0){7.5}}
    \put(89,25){\circle{2}}
    \put(88.4,24,4){\line(1,1){1.2}}
    \put(88.4,25,6){\line(1,-1){1.2}}
    
    \put(90,25){\line(1,0){1}}
    \put(91.4,25){\line(1,0){1}}
    \put(92.8,25){\line(1,0){1}}
    \put(94.2,25){\line(1,0){1}}
    \put(95.6,25){\line(1,0){1}}
    \put(97,25){\line(1,0){0.6}}

    {\color{red}
    \put(98.5,25){\circle{2}}
    \put(97.9,24,4){\line(1,1){1.2}}
    \put(97.9,25,6){\line(1,-1){1.2}}}

    \put(99.5,25){\line(1,0){1}}
    \put(100.9,25){\line(1,0){1}}
    \put(102.3,25){\line(1,0){1}}
    \put(103.7,25){\line(1,0){1}}
    \put(105.1,25){\line(1,0){1}}
    \put(106.5,25){\line(1,0){0.6}}

    \put(108,25){\circle{2}}
    \put(107.4,24,4){\line(1,1){1.2}}
    \put(107.4,25,6){\line(1,-1){1.2}}
    
    \put(108.4,25,4){\line(1,1){0.6}}
    \put(109.4,26,4){\line(1,1){0.6}}
    \put(110.4,27,4){\line(1,1){0.6}}
    \put(111.4,28,4){\line(1,1){0.6}}
    \put(112.4,29,4){\line(1,1){0.6}}
    \put(113.4,30,4){\line(1,1){0.6}}
    \put(114.4,31,4){\line(1,1){1.2}}

    \put(108.4,24,6){\line(1,-1){0.6}}
    \put(109.4,23,6){\line(1,-1){0.6}}
    \put(110.4,22,6){\line(1,-1){0.6}}
    \put(111.4,21,6){\line(1,-1){0.6}}
    \put(112.4,20,6){\line(1,-1){0.6}}
    \put(113.4,19,6){\line(1,-1){0.6}}
    \put(114.4,18,6){\line(1,-1){1.2}}

 {\color{red}
    \put(110.5,31.5){\circle{2}}
    \put(109.9,30,9){\line(1,1){1.2}}
    \put(109.9,32,1){\line(1,-1){1.2}}
    \put(109.9,33){\line(1,0){1.2}}}
    \put(109,28.6){$\scriptstyle{\boldsymbol \beta}^{+}_{+}$}

     {\color{red}
    \put(110.5,19.5){\circle{2}}
    \put(109.9,18,9){\line(1,1){1.2}}
    \put(109.9,20,1){\line(1,-1){1.2}}
    \put(109.9,21){\line(1,0){1.2}}}
    \put(109,16.6){$\scriptstyle{\boldsymbol \beta}^{-}_{+}$}
 
    \put(115,32){\circle{2}}
    \put(115,18){\circle{2}}
    \put(114.4,32.6){\line(1,-1){1.2}}
    \put(114.4,17.4){\line(1,1){1.2}}
    \put(115,19){\line(0,1){12}}
    
    \put(45.5,16){$\scriptstyle{\boldsymbol{\alpha}_{1}}$}
    \put(45.5,33.5){$\scriptstyle{\boldsymbol{\alpha}_{2}}$}
     \put(53.9,22.5){$\scriptstyle{\boldsymbol{\alpha}_{3}}$}
     \put(63.6,22.5){$\scriptstyle{\boldsymbol{\alpha}_{4}}$}
     \put(77.8,22.5){$\scriptstyle{\boldsymbol{\alpha}_{2n-3}}$}
     \put(87.3,22.5){$\scriptstyle{\boldsymbol{\alpha}_{2n-2}}$}
     \put(97,22.2){$\scriptstyle{\boldsymbol{\beta}^{(n-1)}_{1}}$}
      \put(104,22.2){$\scriptstyle{\boldsymbol{\beta}^{(n-1)}_{2}}$}
    \put(114,16){$\scriptstyle{\boldsymbol{\alpha}_{2n+1}}$}
    \put(114,33.5){$\scriptstyle{\boldsymbol{\alpha}_{2n}}$}
  \end{picture}
    \caption{The diagram for the the $n-1$-th deformation of the $OSp(2n+1|2)$ sigma-model where the screenings participating in the first order interaction are in red. Red circles with the line above and an index $j$ below occur at every step between $\boldsymbol{\alpha}_{2j+1}$ and $\boldsymbol{\alpha}_{2j+2}$ and denote the dressed screeening $\boldsymbol{\beta}_{2j+1, 2j+2}$. }
    \label{fig:snm1}
\end{figure}
From this diagram one needs to take red screenings and after the change of the fields it gives us the Lagrangian \eqref{n-1-th-Lagrangians-limits}.
Finally, for the case $p=n$-th deformation, we take the injection of the last root $\boldsymbol{\alpha}_{2n+1}$ 
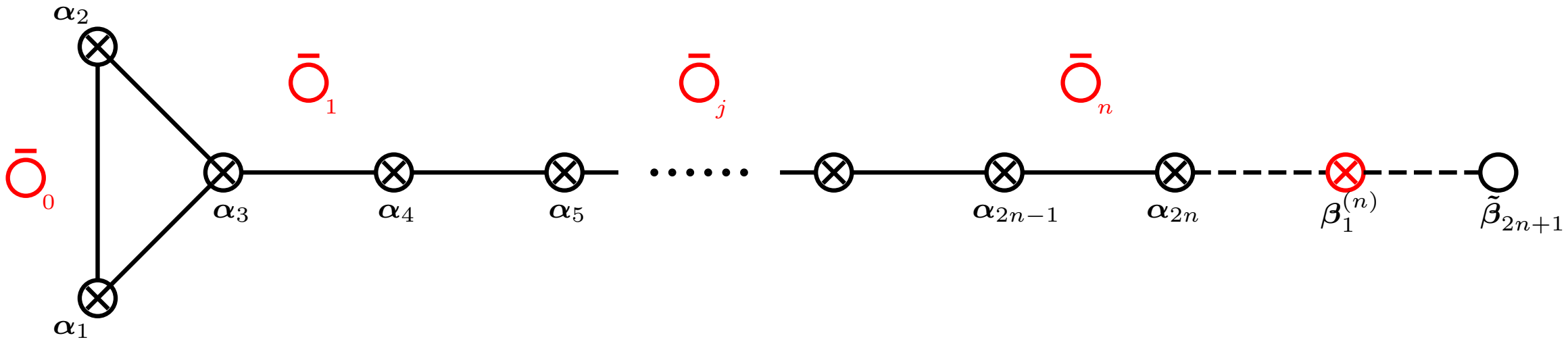
\begin{figure}[H]
    \centering
\begin{picture}(300,90)(275,88)
    \Thicklines
    \unitlength 5pt
    \put(44,32){\circle{2}}
    \put(44,18){\circle{2}}
    \put(50.4,24,4){\line(-1,-1){7}}
    \put(50.4,25,6){\line(-1,1){7}}
    \put(43.4,31.4){\line(1,1){1.2}}
    \put(43.4,18.6){\line(1,-1){1.2}}
    \put(44,19){\line(0,1){12}}

    {\color{red}
    \put(40,24.7){\circle{2}}
    \put(39.4,26.2){\line(1,0){1.2}}
    \put(40.9,23.2){$\scriptstyle{_0}$}}
    
    \put(51,25){\circle{2}}
    \put(50.4,24,4){\line(1,1){1.2}}
    \put(50.4,25,6){\line(1,-1){1.2}}
    \put(61.5,25){\line(1,0){7.5}}
    \put(52,25){\line(1,0){7.5}}
    \put(60.5,25){\circle{2}}
    \put(59.9,24,4){\line(1,1){1.2}}
    \put(59.9,25,6){\line(1,-1){1.2}}
    
     {\color{red}
     \put(55.75,30){\circle{2}}
     \put(55.15,31.5){\line(1,0){1.2}}
    \put(56.65,28.5){$\scriptstyle{_1}$}}
    
    \put(70,25){\circle{2}}
    \put(69.4,24,4){\line(1,1){1.2}}
    \put(69.4,25,6){\line(1,-1){1.2}}
    \put(71,25){\line(1,0){2}}
    \put(75,25){\circle{.2}}
    \put(76,25){\circle{.2}}
    \put(77,25){\circle{.2}}

 {\color{red}
     \put(77.5,30){\circle{2}}
     \put(76.9,31.5){\line(1,0){1.2}}
    \put(78.4,28.5){$\scriptstyle{_j}$}}
    
    \put(78,25){\circle{.2}}
    \put(79,25){\circle{.2}}
    \put(80,25){\circle{.2}}
    \put(82,25){\line(1,0){2}}
    \put(85,25){\circle{2}}
    \put(84.4,24,4){\line(1,1){1.2}}
    \put(84.4,25,6){\line(1,-1){1.2}}
    \put(86,25){\line(1,0){7.5}}
    \put(94.5,25){\circle{2}}
    \put(93.9,24,4){\line(1,1){1.2}}
    \put(93.9,25,6){\line(1,-1){1.2}}
    \put(95.5,25){\line(1,0){7.5}}
    \put(104,25){\circle{2}}
    \put(103.4,24,4){\line(1,1){1.2}}
    \put(103.4,25,6){\line(1,-1){1.2}}

    \put(105, 25){\line(1,0){1.0}}
    \put(106.4, 25){\line(1,0){1.0}}
    \put(107.8, 25){\line(1,0){1.0}}    
    \put(109.2, 25){\line(1,0){1.0}}
    \put(110.6, 25){\line(1,0){1.0}}
    \put(112, 25){\line(1,0){0.5}}

    {\color{red}
    \put(113.5,25){\circle{2}}
    \put(112.9,24,4){\line(1,1){1.2}}
    \put(112.9,25,6){\line(1,-1){1.2}}
    }

    \put(114.5, 25){\line(1,0){1.0}}
    \put(115.9, 25){\line(1,0){1.0}}
    \put(117.3, 25){\line(1,0){1.0}}    
    \put(118.7, 25){\line(1,0){1.0}}
    \put(120.1, 25){\line(1,0){1.0}}

    {\color{red}
    \put(98.75,30){\circle{2}}
    \put(98.15,31.5){\line(1,0){1.2}}
    \put(99.65,28.5){$\scriptstyle{_n}$}}
    \put(122,25){\circle{2}}
    \put(121,22.2){$\scriptstyle{\boldsymbol{\tilde\beta}_{2n+1}}$}

    
    \put(41.5,16){$\scriptstyle{\boldsymbol{\alpha}_{1}}$}
    \put(41.5,33.5){$\scriptstyle{\boldsymbol{\alpha}_{2}}$}
     \put(50.4,22.5){$\scriptstyle{\boldsymbol{\alpha}_{3}}$}
     \put(59.6,22.5){$\scriptstyle{\boldsymbol{\alpha}_{4}}$}
     \put(69.1,22.5){$\scriptstyle{\boldsymbol{\alpha}_{5}}$}
     \put(92.7,22.5){$\scriptstyle{\boldsymbol{\alpha}_{2n-1}}$}
     \put(102.4,22.5){$\scriptstyle{\boldsymbol{\alpha}_{2n}}$}
     \put(112.1,22.2){$\scriptstyle{\boldsymbol{\beta}^{(n)}_{1}}$}
  \end{picture}
    \caption{The diagram for the the $n$-th deformation of the $OSp(2n+1|2)$ sigma-model where the screenings participating in the first order interaction are in red. Red circles with the line above and an index $j$ below occur at every step between $\boldsymbol{\alpha}_{2j+1}$ and $\boldsymbol{\alpha}_{2j+2}$ and denote the dressed screeening $\boldsymbol{\beta}_{2j+1, 2j+2}$. }
    \label{fig:sn}
\end{figure}
From this diagram one needs to take red screenings and after the change of the fields it gives us the Lagrangian \eqref{n-th-Lagrangians-limits}.
\subsubsection{Scaling limits of $OSp(5|2)$ deformations from diagrams}
The case of $OSp(5|2)$ is specific, because the corresponding diagram is the shortest among the others. As we see in Section \bref{sec:scaling_limits_low}, there is a difference for the scaling limits for the case of $OSp(5|2)$ is specific, so let us elaborate it in details. Here and below we work only in the first order in coupling constant $\Lambda$. 

The diagram for the $p=0$ deformation looks usual, but due to the unique limit in \eqref{n2p0} we need to consider two screenings at the right (in contrast to the general case for $p=0$ deformation which predicts one screening). The corresponding diagram is 
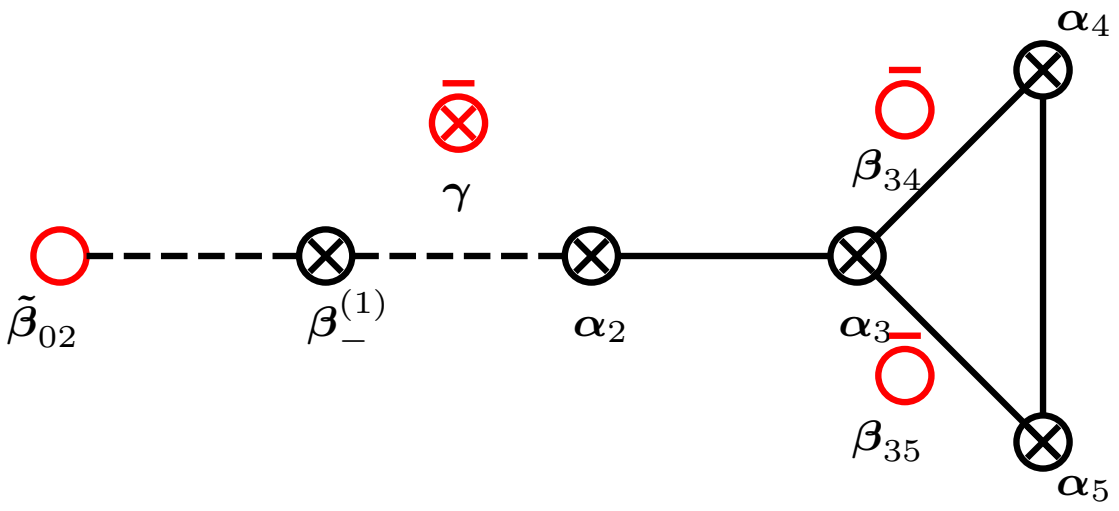
\begin{figure}[H]
    \centering
\begin{picture}(300,60)(140,110)
    \Thicklines
    \unitlength 5pt
    \unitlength 5pt

{\color{red}\put(39,25){\circle{2}}}
\put(37,22){$\scriptstyle{\boldsymbol{\tilde \beta}_{02}}$}

\put(40,25){\line(1,0){1}}
\put(41.4,25){\line(1,0){1}}
\put(42.8,25){\line(1,0){1}}
\put(44.2,25){\line(1,0){1}}
\put(45.6,25){\line(1,0){1}}
\put(47.0,25){\line(1,0){1}}

\put(49,25){\circle{2}}
\put(48.4,24,4){\line(1,1){1.2}}
\put(48.4,25,6){\line(1,-1){1.2}}

\put(50,25){\line(1,0){1}}
\put(51.4,25){\line(1,0){1}}
\put(52.8,25){\line(1,0){1}}
\put(54.2,25){\line(1,0){1}}
\put(55.6,25){\line(1,0){1}}
\put(57,25){\line(1,0){1}}

{\color{red}\put(54,30){\circle{2}}
\put(53.4,29,4){\line(1,1){1.2}}
\put(53.4,30,6){\line(1,-1){1.2}}
\put(53.4,31.5){\line(1,0){1.2}}}
\put(53.4,27){$\scriptstyle{\boldsymbol{\gamma}}$}

\put(59,25){\circle{2}}
\put(58.4,24,4){\line(1,1){1.2}}
\put(58.4,25,6){\line(1,-1){1.2}}

\put(60,25){\line(1,0){8}}

\put(69,25){\circle{2}}
\put(68.4,24,4){\line(1,1){1.2}}
\put(68.4,25,6){\line(1,-1){1.2}}

\put(76.5,16){$\scriptstyle{\boldsymbol{\alpha}_{5}}$}
\put(76.5,33.5){$\scriptstyle{\boldsymbol{\alpha}_{4}}$}
\put(58.3,22){$\scriptstyle{\boldsymbol{\alpha}_{2}}$}
\put(68.3,22){$\scriptstyle{\boldsymbol{\alpha}_{3}}$}
\put(48.3,22){$\scriptstyle{\boldsymbol{\beta}^{(1)}_{-}}$}

\put(76,32){\circle{2}}
\put(76,18){\circle{2}}
\put(75.4,31.4){\line(1,1){1.2}}
\put(75.4,32.6){\line(1,-1){1.2}}
\put(75.4,17.4){\line(1,1){1.2}}
\put(75.4,18.6){\line(1,-1){1.2}}
\put(76,19){\line(0,1){12}}
\put(69.6,24,4){\line(1,-1){7}}
\put(69.6,25,6){\line(1,1){7}}

{\color{red}\put(70.8,30.5){\circle{2}}
 \put(70.2,32){\line(1,0){1.2}}}
\put(68.8,27.9){$\scriptstyle{\boldsymbol{\beta}_{34}}$}

{\color{red}\put(70.8,20.5){\circle{2}}
\put(70.2,22){\line(1,0){1.2}}}
\put(68.8,17.7){$\scriptstyle{\boldsymbol{\beta}_{35}}$}
\end{picture}
\vspace{1cm}
\caption{The diagram for the zeroth deformation of $OSp(5|2)$. The screenings we taking are in red. }
    \label{fig:n2p0}
    \end{figure}
where
\be
\ba{c}
\label{screenings-for-n2p0}
\dps \boldsymbol{\beta}_{34} = \frac{-\boldsymbol{E}_1 + \boldsymbol{E}_2}{b}, \quad \boldsymbol{\beta}_{35} = -\frac{\boldsymbol{E}_1 + \boldsymbol{E}_2}{b}, \quad \boldsymbol{\gamma} = \frac{\boldsymbol{E}_1}{b} - \frac{i \beta}{b} \boldsymbol{\epsilon}, \\
\\
\dps \boldsymbol{\beta}^{(1)}_{-}= \frac{i }{\beta} \boldsymbol{e}_1 - \frac{i b}{\beta} \boldsymbol{\epsilon}, \qquad
\tilde{\boldsymbol{\beta}}_{02}=  \frac{i \beta}{b} \boldsymbol{\epsilon}.   
\ea
\ee
To construct the Lagrangian we take $\boldsymbol{\beta}_{34}$, $\boldsymbol{\beta}_{35}$, $\boldsymbol{\gamma}$ and $\boldsymbol{\tilde \beta}_{02}$. Also, we need to take into account the counterterm between  $\boldsymbol{\gamma}$ and $\tilde{\boldsymbol{\beta}}_{02}$ which gives us the third term in the third line \eqref{dual-Lagrangian-OSp(5|2)0}
\be
\label{dual-Lagrangian-OSp(5|2)0}
\ba{c}
\dps \mathcal{L}^{(0)}_{\scriptscriptstyle{OSp(5|2)}} = \frac{1}{8\pi}\sum_{k=1}^2 \left(\big(\partial_{\mu}\Phi_k\big)^2+\big(\partial_{\mu}\varphi_k\big)^2\right)+ i\bar{\vartheta}\gamma^{\mu}\partial_{\mu}\vartheta+\frac{\pi}{2(1+b^2)}(\bar{\vartheta}\gamma^{\mu}\vartheta)^2
\\ 
\\
+  \Lambda ~ e^{\frac{- \Phi_1 + \Phi_2}{b}} \big|\partial\Phi_2-\frac{i\beta}{b}\partial\varphi_2 \big|^2 + \Lambda ~ e^{\frac{- \Phi_1 - \Phi_2}{b}} \big|\partial\Phi_2+\frac{i\beta}{b}\partial\varphi_2 \big|^2  \\
\\ 
 \dps +\bar{\vartheta}\gamma_{+}\vartheta + \Lambda b^{-2} e^{\frac{\Phi_1}{b}}  \big|\partial\Phi_1-\frac{i\beta}{b}\partial\varphi_1 \big|^2 \big(\bar{\vartheta}\gamma_{-}\vartheta\big) + \frac{ \Lambda}{4\pi} e^{\frac{\Phi_1}{b}}  \big|\partial\Phi_1-\frac{i\beta}{b}\partial\varphi_1 \big|^2.
\ea
\ee
In the limit $b\rightarrow\infty$ it can be cast into the form \eqref{L_effective}, where $A_{+}=1$ and $A_{-} = \Lambda e^{\frac{\Phi_1}{b}}  \big|\partial\Phi_1-\frac{i\beta}{b}\partial\varphi_1 \big|^2 $ 
\be
\ba{c}
\dps \mathcal{L}_{\scriptscriptstyle{OSp(5|2)}}^{\text{eff.} (0)}=
\frac{1}{8\pi}\sum_{k=1}^2 \left(\big(\partial_{\mu}\Phi_k\big)^2+\big(\partial_{\mu}\varphi_k\big)^2\right)+  \Lambda ~ e^{\frac{- \Phi_1 + \Phi_2}{b}} \big|\partial\Phi_2-i\partial\varphi_2 \big|^2   \\
\\
\dps + \Lambda ~ e^{\frac{- \Phi_1 - \Phi_2}{b}} \big|\partial\Phi_2+i\partial\varphi_2 \big|^2 + \frac{b^2}{8\pi} \left( \partial\theta^*\bar{\partial}\theta \, \left(1 -\frac{1}{4} \theta\theta^* \right) + 2 \pi \Lambda b^{-2}  e^{\frac{\Phi_1}{b}} (2 + \theta\theta^*)  \big|\partial\Phi_1-i\partial\varphi_1 \big|^2  \right). 
\ea
\ee
Applying the change
\be
\ba{c}
\label{Change-0}
\dps  \nu = \frac{1}{2} b^{-2}, \quad \epsilon =- 8 \pi \Lambda, \quad X_1 = x_1+i\phi_1 = \frac{\Phi_1}{2b} + i \frac{\varphi_1}{2b}, \quad X_2 = x_2+i\phi_2 = \frac{\Phi_2}{2b} + i \frac{\varphi_2}{2b}, \\
\\
\partial_{-} =  \partial, \quad \partial_+ = \bar \partial, \quad \dps \Theta^* = \frac{\theta}{2 \sqrt{i}},\quad \dps \Theta = \frac{\theta^*}{2\sqrt{i}}, 
\ea
\ee
we get \eqref{n2p0}.

For the $p=1$ deformation we get the following diagram, which is different from the usual diagrams in Fig. \bref{fig:s1}. Since it is too short, in addition to the dashed lines in the left triangle we have two dashed lines connecting $\boldsymbol{\beta}_1$ and roots $\boldsymbol{\alpha}_{1,2}$.  
\begin{figure}[H]
    \centering
\begin{picture}(200,100)(125,80)
\Thicklines
\unitlength 5pt
\put(32,32){\circle{2}}
\put(32,18){\circle{2}}
\put(31.4,31.4){\line(1,1){1.2}}
\put(31.4,32.6){\line(1,-1){1.2}}
\put(31.4,17.4){\line(1,1){1.2}}
\put(31.4,18.6){\line(1,-1){1.2}}
\put(32,19){\line(0,1){12}}
\put(38.4,24,4){\line(-1,-1){0.6}}
\put(37.4,23,4){\line(-1,-1){0.6}}
\put(36.4,22,4){\line(-1,-1){0.6}}
\put(35.4,21,4){\line(-1,-1){0.6}}
\put(34.4,20,4){\line(-1,-1){0.6}}
\put(33.4,19,4){\line(-1,-1){0.6}}
\put(38.4,25,6){\line(-1,1){0.6}}
\put(37.4,26,6){\line(-1,1){0.6}}
\put(36.4,27,6){\line(-1,1){0.6}}
\put(35.4,28,6){\line(-1,1){0.6}}
\put(34.4,29,6){\line(-1,1){0.6}}
\put(33.4,30,6){\line(-1,1){0.6}}
{\color{red}\put(39,25){\circle{2}}
\put(38.4,24,4){\line(1,1){1.2}}
\put(38.4,25,6){\line(1,-1){1.2}}}

\put(40,25){\line(1,0){1}}
\put(41.4,25){\line(1,0){1}}
\put(42.8,25){\line(1,0){1}}
\put(44.2,25){\line(1,0){1}}
\put(45.6,25){\line(1,0){1}}
\put(47,25){\line(1,0){1}}
\put(49,25){\circle{2}}
\put(48.4,24,4){\line(1,1){1.2}}
\put(48.4,25,6){\line(1,-1){1.2}}
{\color{red}\put(28,24.8){\circle{2}}
\put(27.4,26.3){\line(1,0){1.2}}}
\put(27,22){$\scriptstyle{\boldsymbol{\beta}_{12}}$}

\put(29.5,16){$\scriptstyle{\boldsymbol{\alpha}_{1}}$}
\put(29.5,33.5){$\scriptstyle{\boldsymbol{\alpha}_{2}}$}
\put(56.5,16){$\scriptstyle{\boldsymbol{\alpha}_{5}}$}
\put(56.5,33.5){$\scriptstyle{\boldsymbol{\alpha}_{4}}$}
\put(38.3,22){$\scriptstyle{\boldsymbol{\beta}_{1}}$}
\put(48.3,22){$\scriptstyle{\boldsymbol{\beta}_{2}}$}

{\color{red}\put(50.8,30.5){\circle{2}}
\put(50.2,32){\line(1,0){1.2}}
\put(50.2,29,9){\line(1,1){1.2}}
\put(50.2,31.1){\line(1,-1){1.2}}}
\put(48.8,27.7){$\scriptstyle{\boldsymbol{\beta}_{+}^{+}}$}

{\color{red}\put(50.8,20.5){\circle{2}}
\put(50.2,22){\line(1,0){1.2}}
\put(50.2,19,9){\line(1,1){1.2}}
\put(50.2,21.1){\line(1,-1){1.2}}}
\put(48.8,17.7){$\scriptstyle{\boldsymbol{\beta}_{+}^{-}}$}
\put(56,32){\circle{2}}
\put(56,18){\circle{2}}
\put(55.4,31.4){\line(1,1){1.2}}
\put(55.4,32.6){\line(1,-1){1.2}}
\put(55.4,17.4){\line(1,1){1.2}}
\put(55.4,18.6){\line(1,-1){1.2}}
\put(56,19){\line(0,1){12}}
\put(49.6,24,4){\line(1,-1){0.6}}
\put(50.6,23,4){\line(1,-1){0.6}}
\put(51.6,22,4){\line(1,-1){0.6}}
\put(52.6,21,4){\line(1,-1){0.6}}
\put(53.6,20,4){\line(1,-1){0.6}}
\put(54.6,19,4){\line(1,-1){0.6}}
\put(49.6,25,6){\line(1,1){0.6}}
\put(50.6,26,6){\line(1,1){0.6}}
\put(51.6,27,6){\line(1,1){0.6}}
\put(52.6,28,6){\line(1,1){0.6}}
\put(53.6,29,6){\line(1,1){0.6}}
\put(54.6,30,6){\line(1,1){0.6}}
\end{picture}
\caption{The diagram for the $p=1$ deformation of $OSp(5|2)$. The screenings we taking are in red. }
\label{fig:n2p1}
\end{figure}
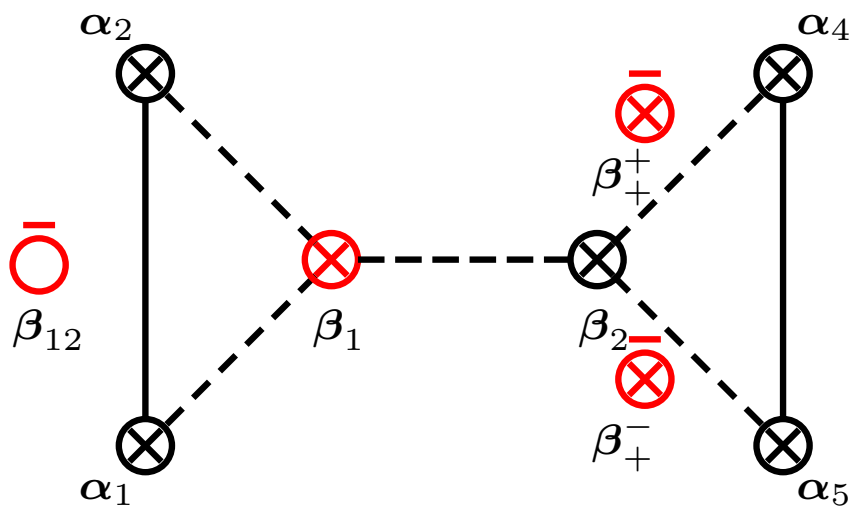
where 
\begin{equation}\label{screenings-for-n2p1}
\begin{gathered}
\boldsymbol{\beta}_{1}=-\frac{1}{b}\boldsymbol{E}_{1}+\frac{i\beta}{b}\boldsymbol{\epsilon}~,\qquad
\boldsymbol{\beta}_{2}=\frac{ib}{\beta}\boldsymbol{\epsilon}-\frac{i}{\beta}\boldsymbol{e}_{2}~,\qquad
\boldsymbol{\beta}_{12}=\frac{1}{b}\boldsymbol{E}_{1}~,
\\
\boldsymbol{\beta}_{+}^{+}=-\frac{1}{b}\boldsymbol{E}_{2}-\frac{i\beta}{b}\boldsymbol{\epsilon}~,\qquad
\boldsymbol{\beta}_{+}^{-}=\frac{1}{b}\boldsymbol{E}_{2}-\frac{i\beta}{b}\boldsymbol{\epsilon}~.
\end{gathered}
\end{equation}
From this diagrams we take $\boldsymbol{\beta}^{\pm}_{+}$, $\boldsymbol{\beta}_{1}$ and $\boldsymbol{\beta}_{12}$ and also notice the counterterms between $\boldsymbol{\beta}^{\pm}_{+}$ and  $\boldsymbol{\beta}_{1}$. The Lagrangian has the form 
\begin{equation}
\begin{split}
\label{dual-Lagrangian-OSP(5|2)1}
    \mathcal{L}_{\scriptscriptstyle{OSp(5|2)}}^{(1)} & =
\frac{1}{8\pi}\sum_{k=1}^2\left(\big(\partial_{\mu}\Phi_k\big)^2+\big(\partial_{\mu}\varphi_k\big)^2\right)+i\bar{\vartheta}\gamma^{\mu}\partial_{\mu}\vartheta+\frac{\pi}{2(1+b^2)}(\bar{\vartheta}\gamma^{\mu}\vartheta)^2
\\ & \ \ +
 \Lambda e^{\frac{\Phi_1}{b}}\big|\partial\Phi_1+\frac{i\beta}{b}\partial\varphi_1\big|^2+e^{-\frac{\Phi_1}{b}}\big(\bar{\vartheta}\gamma_{+}\vartheta\big)-4\pi\Lambda\big(\bar{\vartheta}\gamma_{+}\vartheta\big)
\\ & \ \ +
\Lambda b^{-2}\Big(e^{\frac{\Phi_2}{b}}\big|\partial\Phi_2+\frac{i\beta}{b}\partial\varphi_2\big|^2+e^{-\frac{\Phi_2}{b}}\big|\partial\Phi_2-\frac{i\beta}{b}\partial\varphi_2\big|^2\Big)\big(\bar{\vartheta}\gamma_{-}\vartheta\big)
\\ & \ \ +\frac{\Lambda}{4\pi}\Big(e^{\frac{\Phi_2-\Phi_1}{b}}\big|\partial\Phi_2+\frac{i\beta}{b}\partial\varphi_2\big|^2+e^{-\frac{\Phi_2+\Phi_1}{b}}\big|\partial\Phi_2-\frac{i\beta}{b}\partial\varphi_2\big|^2\Big).
\end{split}
\end{equation}
We cast this Lagrangian in the form \eqref{L_effective} 
\be
\ba{c}
\dps \mathcal{L}_{\scriptscriptstyle{OSp(5|2)}}^{\text{eff} (1)}=
\frac{1}{8\pi}\sum_{k=1}^2 \left(\big(\partial_{\mu}\Phi_k\big)^2+\big(\partial_{\mu}\varphi_k\big)^2\right)+ \Lambda e^{\frac{\Phi_1}{b}} \big|\partial\Phi_1+ i \partial\varphi_1\big|^2   \\
\\
\dps +\frac{b^2}{8\pi} \Big( \partial\theta^*\bar{\partial}\theta \, \left( \left( e^{\frac{\Phi_1}{b}} + 4\pi  \Lambda ~ e^{\frac{2\Phi_1}{b}}\right)-\frac{1}{4} \left( e^{\frac{2\Phi_1}{b}} + 8 \pi  \Lambda ~ e^{\frac{3\Phi_1}{b}} \right) \theta\theta^* \right) 
\\
\\
+ \dps \Lambda \Big(e^{\frac{\Phi_2}{b}}\big|\partial\Phi_2+i\partial\varphi_2\big|^2+e^{-\frac{\Phi_2}{b}}\big|\partial\Phi_2-i\partial\varphi_2\big|^2\Big) \theta\theta^* \\
\\
+ 2 \pi \Big(e^{\frac{\Phi_2 - \Phi_1}{b}}\big|\partial\Phi_2+i \partial\varphi_2\big|^2+e^{-\frac{\Phi_2 + \Phi_1}{b}}\big|\partial\Phi_2-i \partial\varphi_2\big|^2\Big) \Big).
\ea
\ee
After the change
\be
\ba{c}
\label{Change-0}
\dps  \nu = \frac{1}{2} b^{-2}, \quad \epsilon =- 16 \pi \Lambda, \quad X_1 = x_1+i\phi_1 = \frac{\Phi_1}{2b} + i \frac{\varphi_1}{2b}, \quad X_2 = x_2+i\phi_2 = \frac{\Phi_2}{2b} + i \frac{\varphi_2}{2b}, \\
\\
\partial_{-} =  \partial, \quad \partial_+ = \bar \partial, \quad \dps \Theta^* = \frac{\theta}{2 \sqrt{i}},\quad \dps \Theta = \frac{\theta^*}{2\sqrt{i}}, 
\ea
\ee we see that the Lagrangian coincides with \eqref{n2p1}.

The diagram for $p=2$ deformation is 

\begin{figure}[H] \centering ~~~~~~~~~~~~~~~~~~~~~~~~~~~~~~~~~~~~~~~~~~~~~~~~~~~~~~~~~~~~~~~
\begin{picture}(300,90)(275,88)
    \Thicklines
    \unitlength 5pt
    \put(48,32){\circle{2}}
    \put(48,18){\circle{2}}
    \put(54.4,24,4){\line(-1,-1){7}}
    \put(54.4,25,6){\line(-1,1){7}}
    \put(47.4,31.4){\line(1,1){1.2}}
    \put(47.4,18.6){\line(1,-1){1.2}}
    \put(48,19){\line(0,1){12}}

    \put(55,25){\circle{2}}
    \put(54.4,24,4){\line(1,1){1.2}}
    \put(54.4,25,6){\line(1,-1){1.2}}
    \put(56,25){\line(1,0){7.5}}
    \put(64.5,25){\circle{2}}
    \put(63.9,24,4){\line(1,1){1.2}}
    \put(63.9,25,6){\line(1,-1){1.2}}

    \put(65.5,25){\line(1,0){1.0}}
    \put(66.9,25){\line(1,0){1.0}}
    \put(68.3,25){\line(1,0){1.0}}
    \put(69.7,25){\line(1,0){1.0}}
    \put(71.1,25){\line(1,0){1.0}}
    \put(72.5,25){\line(1,0){0.6}}

     {\color{red}
     \put(59.75,30){\circle{2}}
     \put(59.15,31.5){\line(1,0){1.2}}}
    \put(59.15,27.6){$\scriptstyle{\boldsymbol \beta}_{34}$}
    
    {\color{red}
    \put(74,25){\circle{2}}
    \put(73.4,24,4){\line(1,1){1.2}}
    \put(73.4,25,6){\line(1,-1){1.2}}}
    
    \put(75,25){\line(1,0){1.0}}
    \put(76.4,25){\line(1,0){1.0}}
    \put(77.8,25){\line(1,0){1.0}}
    \put(79.2,25){\line(1,0){1.0}}
    \put(80.6,25){\line(1,0){1.0}}
    \put(82,25){\line(1,0){0.6}}

    \put(83.5,25){\circle{2}}

    \put(45.5,16){$\scriptstyle{\boldsymbol{\alpha}_{1}}$}
    \put(45.5,33.5){$\scriptstyle{\boldsymbol{\alpha}_{2}}$}
     \put(54.4,22.5){$\scriptstyle{\boldsymbol{\alpha}_{3}}$}
     \put(63.6,22.5){$\scriptstyle{\boldsymbol{\alpha}_{4}}$}
     \put(73.1,22.5){$\scriptstyle{\boldsymbol{\beta}^{(2)}_{1}}$}
     \put(82.6,22.3){$\scriptstyle{\boldsymbol{ \tilde{\beta}}_{5}}$}
     
  \end{picture}
    \caption{The diagram for the $p=2$ deformation of $OSp(5|2)$. The screenings we taking are in red. }
    \label{fig:n2p2}
\end{figure}
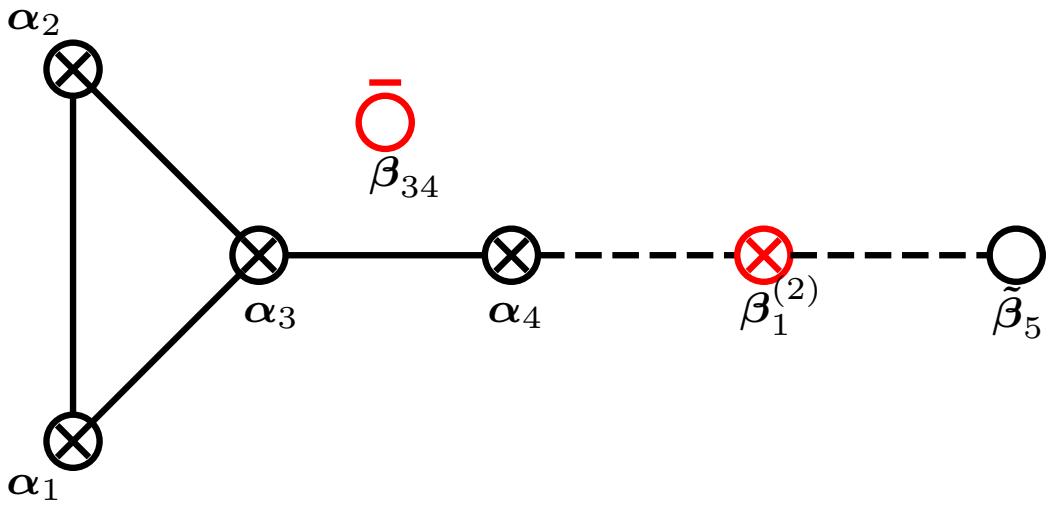
where 
\be
\label{screenings-for-n2p2}
\boldsymbol{\beta}_{34} = \frac{-\boldsymbol{E}_1 + \boldsymbol{E}_2}{b}, \quad \boldsymbol{\beta}^{(2)}_{1} = -\frac{\boldsymbol{E}_2}{b} + \frac{i \beta}{b} \boldsymbol{\epsilon}, \quad \boldsymbol{\tilde \beta}_{5} = - \frac{i b}{\beta} \boldsymbol{\epsilon}. 
\ee
The diagram looks same as the usual one (Fig. \bref{fig:sn}) bit  we do not have the screening $\boldsymbol{\beta}_{12}$, and we take only $\boldsymbol{\beta}^{(2)}_{1}$ and $\boldsymbol{\beta}_{34}$ as well as a counterterm between them (the third term in the \eqref{dual-Lagrangian-OSP(5|2)2}). The corresponding Lagrangian is 
\be
\begin{split}
\label{dual-Lagrangian-OSP(5|2)2}
    \mathcal{L}_{\scriptscriptstyle{OSp(5|2)}}^{(2)} =
\frac{1}{8\pi}\sum_{k=1}^2 \left(\big(\partial_{\mu}\Phi_k\big)^2+\big(\partial_{\mu}\varphi_k\big)^2\right)+i\bar{\vartheta}\gamma^{\mu}\partial_{\mu}\vartheta+\frac{\pi}{2(1+b^2)}(\bar{\vartheta}\gamma^{\mu}\vartheta)^2
\\ 
+  \Lambda ~ e^{\frac{- \Phi_1 + \Phi_2}{b}} \big|\partial\Phi_1-\frac{i\beta}{b}\partial\varphi_1\big|^2 +e^{\frac{-\Phi_2}{b}}\big(\bar{\vartheta}\gamma_{+}\vartheta\big) - 4 \pi \Lambda ~ e^{\frac{-\Phi_1}{b}} \big(\bar{\vartheta}\gamma_{+}\vartheta\big).
\end{split}
\ee
In the limit $b\rightarrow\infty$ it can be cast into the form \eqref{L_effective}, where $A_{+} = e^{-\frac{\Phi_2}{b}} - 4 \pi \Lambda ~ e^{-\frac{\Phi_1}{b}}$ and $A_{-}=0$
\be
\ba{c}
\dps \mathcal{L}_{\scriptscriptstyle{OSp(5|2)}}^{\text{eff.} (2)}=
\frac{1}{8\pi}\sum_{k=1}^2 \left(\big(\partial_{\mu}\Phi_k\big)^2+\big(\partial_{\mu}\varphi_k\big)^2\right)+ \Lambda e^{\frac{-\Phi_1 + \Phi_2}{b}} \big|\partial\Phi_2+ i \partial\varphi_2\big|^2   \\
\\
\dps +\frac{b^2}{8\pi} \left( \partial\theta^*\bar{\partial}\theta \, \left( \left( e^{\frac{\Phi_2}{b}} + 4\pi  \Lambda ~ e^{\frac{2\Phi_2 -  \Phi_1}{b}}\right)-\frac{1}{4} \left( e^{\frac{2\Phi_2}{b}} + 8 \pi  \Lambda ~ e^{\frac{3\Phi_2 -  \Phi_1}{b}} \right) \theta\theta^* \right) \right). 
\ea
\ee
After the change 
\be
\ba{c}
\label{Change-I}
\dps  \nu = \frac{1}{2} b^{-2}, \quad \epsilon =- 4 \pi \Lambda, \quad X_1 = x_1+i\phi_1 = \frac{\Phi_1}{2b} + i \frac{\varphi_1}{2b}, \quad X_2 = x_2+i\phi_2 = \frac{\Phi_2}{2b} + i \frac{\varphi_2}{2b}, \\
\\
\partial_{-} =  \partial, \quad \partial_+ = \bar \partial, \quad \dps \Theta^* = \frac{\theta}{2 \sqrt{i}},\quad \dps \Theta = \frac{\theta^*}{2\sqrt{i}}, 
\ea
\ee
we get exactly \eqref{n2p2}. 

\subsubsection{Scaling limits of $OSp(7|2)$ deformations from diagrams }

For this case ($n=3$) all diagram work regularly, so we list them one by one. 
For the $p=0$ deformation the diagram Fig. \bref{fig:s0} looks like
\begin{figure}[H]
    \centering
\begin{picture}(300,60)(140,110)
    \Thicklines
    \unitlength 5pt
    \unitlength 5pt

{\color{red}\put(29.5,25){\circle{2}}}
\put(27,22){$\scriptstyle{\boldsymbol{\tilde \beta}_{02}}$}

\put(31,25){\line(1,0){1.2}}
\put(32.4,25){\line(1,0){1}}
\put(33.8,25){\line(1,0){1}}
\put(35.2,25){\line(1,0){1}}
\put(36.6,25){\line(1,0){1.2}}

\put(39,25){\circle{2}}
\put(38.4,24,4){\line(1,1){1.2}}
\put(38.4,25,6){\line(1,-1){1.2}}
\put(38,22){$\scriptstyle{\boldsymbol{\beta}^{(1)}_{-}}$}

\put(40.5,25){\line(1,0){1}}
\put(41.9,25){\line(1,0){1}}
\put(43.3,25){\line(1,0){1}}
\put(44.7,25){\line(1,0){1}}
\put(46.1,25){\line(1,0){1}}

\put(49,25){\circle{2}}
\put(48.4,24,4){\line(1,1){1.2}}
\put(48.4,25,6){\line(1,-1){1.2}}

\put(50,25){\line(1,0){8}}

\put(50,25){\line(1,0){1}}
\put(51.4,25){\line(1,0){1}}
\put(52.8,25){\line(1,0){1}}
\put(54.2,25){\line(1,0){1}}
\put(55.6,25){\line(1,0){1}}
\put(57,25){\line(1,0){1}}

{\color{red}\put(44,30){\circle{2}}
\put(43.4,29,4){\line(1,1){1.2}}
\put(43.4,30,6){\line(1,-1){1.2}}
\put(43.4,31.5){\line(1,0){1.2}}}
\put(43.4,27){$\scriptstyle{\boldsymbol{\gamma}}$}

\put(59,25){\circle{2}}
\put(58.4,24,4){\line(1,1){1.2}}
\put(58.4,25,6){\line(1,-1){1.2}}

\put(60,25){\line(1,0){8}}

{\color{red}\put(64,30){\circle{2}}
\put(63.4,31.5){\line(1,0){1.2}}}
\put(63.4,27){$\scriptstyle{\boldsymbol{\beta}_{34}}$}

\put(69,25){\circle{2}}
\put(68.4,24,4){\line(1,1){1.2}}
\put(68.4,25,6){\line(1,-1){1.2}}

\put(70,25){\line(1,0){8}}

\put(79,25){\circle{2}}
\put(78.4,24,4){\line(1,1){1.2}}
\put(78.4,25,6){\line(1,-1){1.2}}

\put(86.5,16){$\scriptstyle{\boldsymbol{\alpha}_{7}}$}
\put(86.5,33.5){$\scriptstyle{\boldsymbol{\alpha}_{6}}$}
\put(68.3,22){$\scriptstyle{\boldsymbol{\alpha}_{4}}$}
\put(78.3,22){$\scriptstyle{\boldsymbol{\alpha}_{5}}$}
\put(48.3,22){$\scriptstyle{\boldsymbol{\alpha}_{2}}$}
\put(58.3,22){$\scriptstyle{\boldsymbol{\alpha}_{3}}$}

\put(86,32){\circle{2}}
\put(86,18){\circle{2}}
\put(85.4,31.4){\line(1,1){1.2}}
\put(85.4,32.6){\line(1,-1){1.2}}
\put(85.4,17.4){\line(1,1){1.2}}
\put(85.4,18.6){\line(1,-1){1.2}}
\put(86,19){\line(0,1){12}}
\put(79.6,24,4){\line(1,-1){7}}
\put(79.6,25,6){\line(1,1){7}}

{\color{red}\put(80.8,30.5){\circle{2}}
 \put(80.2,32){\line(1,0){1.2}}}
\put(78.8,27.9){$\scriptstyle{\boldsymbol{\beta}_{56}}$}

\end{picture}
\vspace{1cm}
\caption{The diagram for the zeroth deformation of $OSp(7|2)$. The screenings we taking are in red. }
    \label{fig:n3p0}
    \end{figure}
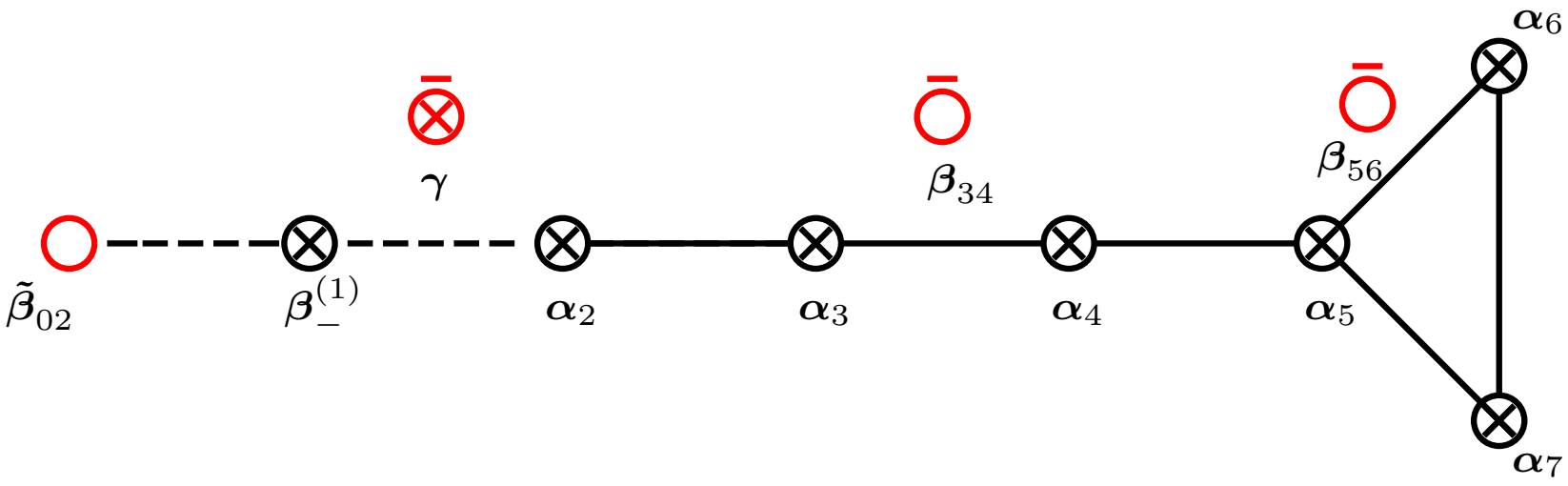
where 
\be
\boldsymbol{\tilde \beta}_{02} = \frac{i \beta}{b} \boldsymbol{\epsilon}, \quad \boldsymbol{\gamma} = \frac{\boldsymbol{E}_1}{b} - \frac{i \beta}{b} \boldsymbol{\epsilon}, \quad \beta_{34} = \frac{1}{b}(\boldsymbol{E}_{2}-\boldsymbol{E}_{1}), \quad \boldsymbol{\beta}_{56}=\frac{1}{b}(\boldsymbol{E}_{3}-\boldsymbol{E}_{2}).
\ee
Here we take screenings $\boldsymbol{\tilde \beta}_{02}$, $\boldsymbol{\gamma}$, $\boldsymbol{\beta}_{34}$ and $\boldsymbol{\beta}_{56}$. It corresponds to $A_{+} = 1$ and $A_{-}= \Lambda e^{\frac{\Phi_1}{b}} \big|\partial\Phi_1+ i \frac{\beta}{b}\partial\varphi_1\big|^2$. In the form \eqref{L_effective} assuming the limit $b\rightarrow0$ it reads 
\be
\ba{c}
\dps \mathcal{L}^{eff.(1)} =
\frac{1}{8\pi}\sum_{k=1}^3 \left(\big(\partial_{\mu}\Phi_k\big)^2+\big(\partial_{\mu}\varphi_k\big)^2\right) + \Lambda e^{\frac{-\Phi_2 + \Phi_3}{b}}\big|\partial\Phi_3  +\frac{i\beta}{b}\partial\varphi_3\big|^2 \\
\\ \dps + \frac{b^2}{8\pi} \left( \partial\theta^*\bar{\partial}\theta \, \left(1 -\frac{1}{4} \theta\theta^* \right) + 2 \pi \Lambda b^{-2}  e^{\frac{\Phi_1}{b}} (2 + \theta\theta^*)  \big|\partial\Phi_1-i\partial\varphi_1 \big|^2 + 4\pi \Lambda e^{\frac{\Phi_1}{b}} \big|\partial\Phi_1+ i\partial\varphi_1\big|^2 \right),
\ea
\ee
and after the change
\be
\ba{c}
\dps \nu = \frac{1}{2} b^{-2}, \quad \epsilon =- 8 \pi \Lambda, \quad X_j = x_j+i\phi_j = \frac{\Phi_j}{2b} + i \frac{\varphi_j}{2b}, \quad j = \overline{1,3}\\
\\
\partial_{-} =  \partial, \quad \partial_+ = \bar \partial, \quad \dps \Theta^* = \frac{\theta}{2 \sqrt{i}},\quad \dps \Theta = \frac{\theta^*}{2\sqrt{i}},
\ea
\ee
it coincides with \eqref{n3p0}. 

For the first $p=1$ deformation diagram Fig. \bref{fig:s1} is given by 
\begin{figure}[H]
    \centering
\begin{picture}(200,100)(165,80)
\Thicklines
\unitlength 5pt
\put(32,32){\circle{2}}
\put(32,18){\circle{2}}
\put(31.4,31.4){\line(1,1){1.2}}
\put(31.4,32.6){\line(1,-1){1.2}}
\put(31.4,17.4){\line(1,1){1.2}}
\put(31.4,18.6){\line(1,-1){1.2}}
\put(32,19){\line(0,1){12}}
\put(38.4,24,4){\line(-1,-1){0.6}}
\put(37.4,23,4){\line(-1,-1){0.6}}
\put(36.4,22,4){\line(-1,-1){0.6}}
\put(35.4,21,4){\line(-1,-1){0.6}}
\put(34.4,20,4){\line(-1,-1){0.6}}
\put(33.4,19,4){\line(-1,-1){0.6}}
\put(38.4,25,6){\line(-1,1){0.6}}
\put(37.4,26,6){\line(-1,1){0.6}}
\put(36.4,27,6){\line(-1,1){0.6}}
\put(35.4,28,6){\line(-1,1){0.6}}
\put(34.4,29,6){\line(-1,1){0.6}}
\put(33.4,30,6){\line(-1,1){0.6}}

{\color{red}
\put(39,25){\circle{2}}
\put(38.4,24,4){\line(1,1){1.2}}
\put(38.4,25,6){\line(1,-1){1.2}}}

\put(40,25){\line(1,0){1}}
\put(41.4,25){\line(1,0){1}}
\put(42.8,25){\line(1,0){1}}
\put(44.2,25){\line(1,0){1}}
\put(45.6,25){\line(1,0){1}}
\put(47,25){\line(1,0){1}}

\put(49,25){\circle{2}}
\put(48.4,24,4){\line(1,1){1.2}}
\put(48.4,25,6){\line(1,-1){1.2}}

{\color{red}\put(28,24.8){\circle{2}}
\put(27.4,26.3){\line(1,0){1.2}}}

\put(27,22){$\scriptstyle{\boldsymbol{\beta}_{12}}$}
\put(29.5,16){$\scriptstyle{\boldsymbol{\alpha}_{1}}$}
\put(29.5,33.5){$\scriptstyle{\boldsymbol{\alpha}_{2}}$}
\put(38.3,22){$\scriptstyle{\boldsymbol{\beta}_{1}}$}
\put(48.3,22){$\scriptstyle{\boldsymbol{\beta}_{2}}$}
\put(50,25){\line(1,0){1}}
\put(51.4,25){\line(1,0){1}}
\put(52.8,25){\line(1,0){1}}
\put(54.2,25){\line(1,0){1}}
\put(55.6,25){\line(1,0){1}}
\put(57,25){\line(1,0){1}}
\put(59,25){\circle{2}}
\put(58.4,24,4){\line(1,1){1.2}}
\put(58.4,25,6){\line(1,-1){1.2}}

{\color{red}
\put(54,30){\circle{2}}
\put(53.4,31.5){\line(1,0){1.2}}
\put(53.4,29,4){\line(1,1){1.2}}
\put(53.4,30,6){\line(1,-1){1.2}}}

\put(53.4,27){$\scriptstyle{\boldsymbol{\beta}^{(1)}_{+}}$}
\put(58.3,22){$\scriptstyle{\boldsymbol{\alpha}_{4}}$}
\put(60,25){\line(1,0){8}}
\put(69,25){\circle{2}}
\put(68.4,24,4){\line(1,1){1.2}}
\put(68.4,25,6){\line(1,-1){1.2}}
\put(68.3,22){$\scriptstyle{\boldsymbol{\alpha}_{5}}$}
\put(68.4,24,4){\line(1,1){8.2}}
\put(68.4,25,6){\line(1,-1){8.2}}
\put(76,32){\circle{2}}
\put(76,18){\circle{2}}
\put(75.4,32.6){\line(1,-1){1.2}}
\put(75.4,17.4){\line(1,1){1.2}}
\put(76,19){\line(0,1){12}}
\put(76.5,16){$\scriptstyle{\boldsymbol{\alpha}_{7}}$}
\put(76.5,33.5){$\scriptstyle{\boldsymbol{\alpha}_{6}}$}
{\color{red}
\put(70.5,30.5){\circle{2}}
\put(69.9,32){\line(1,0){1.2}}}
\put(68.7,27.7){$\scriptstyle{\boldsymbol{\beta}_{56}}$}
\end{picture}
    \caption{The diagram for the first deformation of $OSp(7|2)$. The screenings we taking are  depicted in red.}
    \label{fig:n3p1}
\end{figure}
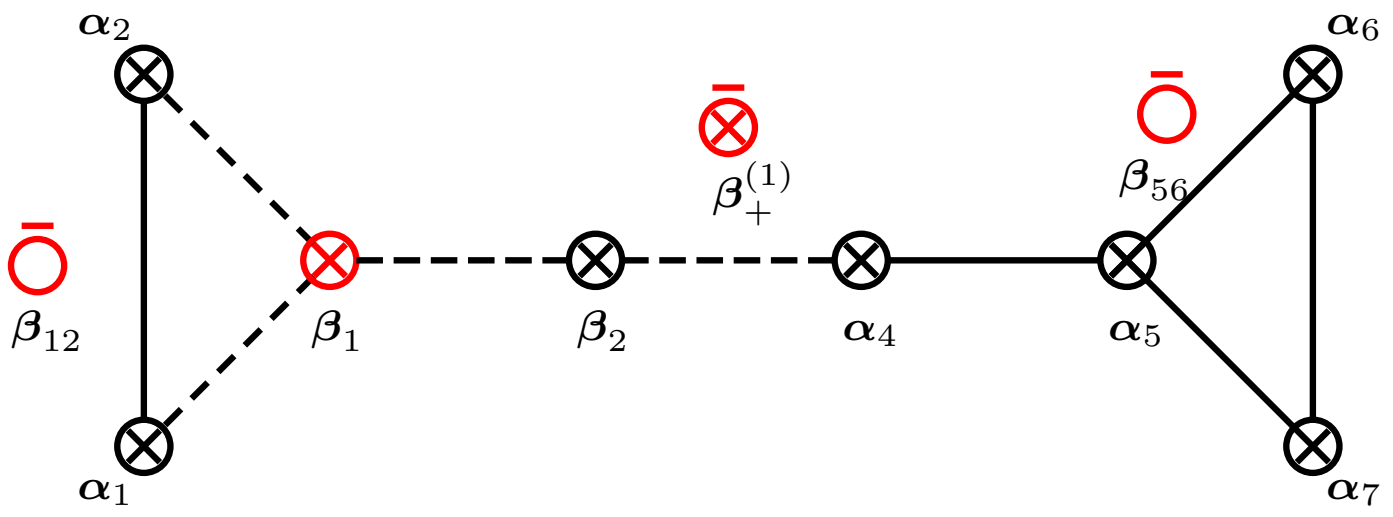
Here we take screenings $\boldsymbol{\beta}_{12}$, $\boldsymbol{\beta}_1$, $\boldsymbol{\beta}_{+}$ and $\boldsymbol{\beta}_{56}$ \begin{equation}\label{alpha-for-OSP(7|2)-1}
\begin{gathered}
\boldsymbol{\beta}_{1}=-\frac{1}{b}\boldsymbol{E}_{1}+\frac{i\beta}{b}\boldsymbol{\epsilon}~,\qquad
\boldsymbol{\beta}_{2}=\frac{ib}{\beta}\boldsymbol{\epsilon}-\frac{i}{\beta}\boldsymbol{e}_{2}~,\qquad \boldsymbol{\beta}^{(1)}_{+}=\frac{1}{b}\boldsymbol{E}_{2}-\frac{i\beta}{b}\boldsymbol{\epsilon}~,
\\
\boldsymbol{\beta}_{12}=\frac{1}{b}\boldsymbol{E}_{1}~, \qquad
\boldsymbol{\beta}_{56}=\frac{1}{b}(\boldsymbol{E}_{3}-\boldsymbol{E}_{2})~.
\end{gathered}
\end{equation}
In the form \eqref{L_effective} the Lagrangian above reads (here $A_{+}=e^{\frac{-\Phi_1}{b}} - 4\pi  \Lambda$ and $A_{-} = \Lambda (e^{\frac{\Phi_2}{b}}\big|\partial\Phi_2+\frac{i\beta}{b}\partial\varphi_2\big|^2 +e^{-\frac{\Phi_2}{b}}\big|\partial\Phi_2-\frac{i\beta}{b}\partial\varphi_2\big|^2)$
\be
\ba{c}
\dps \mathcal{L}_{\scriptscriptstyle{OSp(7|2)}}^{\text{eff.} (1)}=
\frac{1}{8\pi}\sum_{k=1}^3 \left(\big(\partial_{\mu}\Phi_k\big)^2+\big(\partial_{\mu}\varphi_k\big)^2\right)+ \Lambda e^{\frac{-\Phi_1 + \Phi_2}{b}} \big|\partial\Phi_2+ i \partial\varphi_2\big|^2 + \Lambda e^{\frac{-\Phi_2 + \Phi_3}{b}}\big|\partial\Phi_3  +\partial\varphi_3\big|^2   \\
\\
\dps  + \frac{b^2}{8\pi} \left( \Lambda e^{\frac{\Phi_2 - \Phi_1}{b}}\big|\partial\Phi_2+\frac{i\beta}{b}\partial\varphi_2\big|^2  + \Lambda e^{\frac{-\Phi_2-\Phi_1}{b}}\big|\partial\Phi_2- \frac{i\beta}{b}\partial\varphi_2\big|^2 \right) \theta\theta^* \\ \\
\dps  + \frac{b^2}{8\pi} \left( \Lambda e^{\frac{\Phi_2 }{b}}\big|\partial\Phi_2+\frac{i\beta}{b}\partial\varphi_2\big|^2  + \Lambda e^{\frac{-\Phi_2}{b}}\big|\partial\Phi_2- \frac{i\beta}{b}\partial\varphi_2\big|^2 \right)
\\
\\
\dps + \frac{b^2}{8\pi} \left( \partial\theta^*\bar{\partial}\theta \, \left( \left( e^{\frac{\Phi_2}{b}} + 4\pi  \Lambda ~ e^{\frac{2\Phi_2 -  \Phi_1}{b}}\right)-\frac{1}{4} \left( e^{\frac{2\Phi_2}{b}} + 8 \pi  \Lambda ~ e^{\frac{3\Phi_2 -  \Phi_1}{b}} \right) \theta\theta^* \right) \right). 
\ea
\ee
After the change 
\be
\ba{c}
\label{Change-III}
\dps  \nu = \frac{1}{2} b^{-2}, \quad \epsilon =- 8 \pi \Lambda, \quad X_j = x_j+i\phi_j = \frac{\Phi_j}{2b} + i \frac{\varphi_j}{2b}, \quad j = \overline{1,3}\\
\\
\partial_{-} =  \partial, \quad \partial_+ = \bar \partial, \quad \dps \Theta^* = \frac{\theta}{2 \sqrt{i}},\quad \dps \Theta = \frac{\theta^*}{2\sqrt{i}}, 
\ea
\ee
we get \eqref{n3p1}. 

The $p=2$ deformation has the diagram of the form, which is the particular case of the Fig. \bref{fig:snm1}
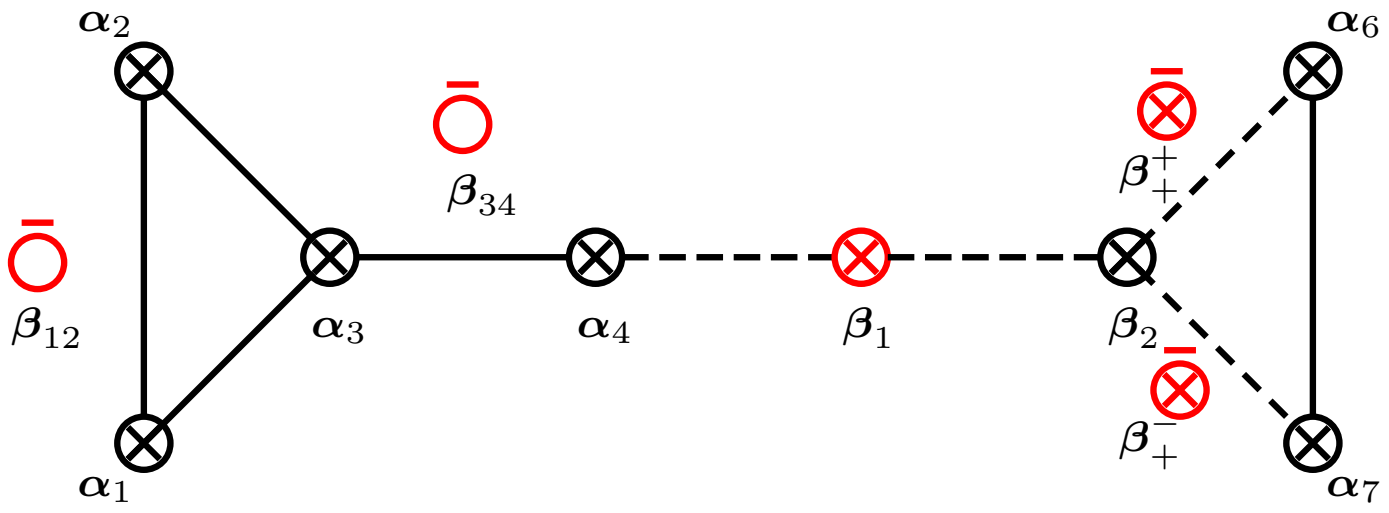
\begin{figure}[H]
    \centering
\begin{picture}(200,100)(165,80)
\Thicklines
\unitlength 5pt
\put(32,32){\circle{2}}
\put(32,18){\circle{2}}
\put(31.4,31.4){\line(1,1){1.2}}
\put(31.4,32.6){\line(1,-1){1.2}}
\put(31.4,17.4){\line(1,1){1.2}}
\put(31.4,18.6){\line(1,-1){1.2}}
\put(32,19){\line(0,1){12}}
\put(38.4,24,4){\line(-1,-1){7}}
\put(38.4,25,6){\line(-1,1){7}}
\put(39,25){\circle{2}}
\put(38.4,24,4){\line(1,1){1.2}}
\put(38.4,25,6){\line(1,-1){1.2}}
\put(40,25){\line(1,0){8}}
\put(49,25){\circle{2}}
\put(48.4,24,4){\line(1,1){1.2}}
\put(48.4,25,6){\line(1,-1){1.2}}

{\color{red}
\put(28,24.8){\circle{2}}
\put(27.4,26.3){\line(1,0){1.2}}}

\put(27,22){$\scriptstyle{\boldsymbol{\beta}_{12}}$}
\put(29.5,16){$\scriptstyle{\boldsymbol{\alpha}_{1}}$}
\put(29.5,33.5){$\scriptstyle{\boldsymbol{\alpha}_{2}}$}
\put(38.3,22){$\scriptstyle{\boldsymbol{\alpha}_{3}}$}
\put(48.3,22){$\scriptstyle{\boldsymbol{\alpha}_{4}}$}
{\color{red}
\put(44,30){\circle{2}}
\put(43.4,31.5){\line(1,0){1.2}}}
\put(43.4,27){$\scriptstyle{\boldsymbol{\beta}_{34}}$}
\put(50,25){\line(1,0){1}}
\put(51.4,25){\line(1,0){1}}
\put(52.8,25){\line(1,0){1}}
\put(54.2,25){\line(1,0){1}}
\put(55.6,25){\line(1,0){1}}
\put(57,25){\line(1,0){1}}
{\color{red}
\put(59,25){\circle{2}}
\put(58.4,24,4){\line(1,1){1.2}}
\put(58.4,25,6){\line(1,-1){1.2}}}
\put(58.3,22){$\scriptstyle{\boldsymbol{\beta}_{1}}$}
\put(60,25){\line(1,0){1}}
\put(61.4,25){\line(1,0){1}}
\put(62.8,25){\line(1,0){1}}
\put(64.2,25){\line(1,0){1}}
\put(65.6,25){\line(1,0){1}}
\put(67,25){\line(1,0){1}}
\put(69,25){\circle{2}}
\put(68.4,24,4){\line(1,1){1.2}}
\put(68.4,25,6){\line(1,-1){1.2}}
\put(68.3,22){$\scriptstyle{\boldsymbol{\beta}_{2}}$}
\put(68.4,24,4){\line(1,1){0.6}}
\put(69.4,25,4){\line(1,1){0.6}}
\put(70.4,26,4){\line(1,1){0.6}}
\put(71.4,27,4){\line(1,1){0.6}}
\put(72.4,28,4){\line(1,1){0.6}}
\put(73.4,29,4){\line(1,1){0.6}}
\put(74.4,30,4){\line(1,1){0.6}}
\put(75.4,31,4){\line(1,1){1.2}}
\put(68.4,25,6){\line(1,-1){0.6}}
\put(69.4,24,6){\line(1,-1){0.6}}
\put(70.4,23,6){\line(1,-1){0.6}}
\put(71.4,22,6){\line(1,-1){0.6}}
\put(72.4,21,6){\line(1,-1){0.6}}
\put(73.4,20,6){\line(1,-1){0.6}}
\put(74.4,19,6){\line(1,-1){0.6}}
\put(75.4,18,6){\line(1,-1){1.2}}
\put(76,32){\circle{2}}
\put(76,18){\circle{2}}
\put(75.4,32.6){\line(1,-1){1.2}}
\put(75.4,17.4){\line(1,1){1.2}}
\put(76,19){\line(0,1){12}}
\put(76.5,16){$\scriptstyle{\boldsymbol{\alpha}_{7}}$}
\put(76.5,33.5){$\scriptstyle{\boldsymbol{\alpha}_{6}}$}
{\color{red}\put(70.5,30.5){\circle{2}}
\put(69.9,32){\line(1,0){1.2}}
\put(69.9,29.9){\line(1,1){1.2}}
\put(69.9,31.1){\line(1,-1){1.2}}}
\put(68.7,27.7){$\scriptstyle{\boldsymbol{\beta}_{+}^{+}}$}
{\color{red}\put(71,20){\circle{2}}
\put(70.4,21.5){\line(1,0){1.2}}
\put(70.4,19.4){\line(1,1){1.2}}
\put(70.4,20.6){\line(1,-1){1.2}}}
\put(68.7,17.7){$\scriptstyle{\boldsymbol{\beta}_{+}^{-}}$}
\end{picture}
 \caption{The diagram for the $p=2$ deformation of $OSp(7|2)$. The screenings we taking are in red.}
    \label{fig:n3p2}
\end{figure}

We take the screenings $\boldsymbol{\beta}_{12}$, $\boldsymbol{\beta}_{34}$, $\boldsymbol{\beta}_1$ and  $\boldsymbol{\beta}_{+}^{\pm}$. 
\begin{equation}\label{alpha-for-OSP(7|2)-3}
\begin{gathered}
\boldsymbol{\beta}_{1}=-\frac{1}{b}\boldsymbol{E}_{2}+\frac{i\beta}{b}\boldsymbol{\epsilon}~,\qquad
\boldsymbol{\beta}_{12}=\frac{1}{b}\boldsymbol{E}_{1}~,
\\
\boldsymbol{\beta}_{+}^{\pm}=\pm\frac{1}{b}\boldsymbol{E}_{3}-\frac{i\beta}{b}\boldsymbol{\epsilon}~, \qquad
\boldsymbol{\beta}_{34}=\frac{1}{b}(\boldsymbol{E}_{2}-\boldsymbol{E}_{1})~.
\end{gathered}
\end{equation} It gives us $A_{+} = e^{-\frac{\Phi_2}{b}} - 4\pi \Lambda$ and $A_{-} = \Lambda \left(e^{\frac{\Phi_3}{b}}\big|\partial\Phi_3+\frac{i\beta}{b}\partial\varphi_3\big|^2 +e^{-\frac{\Phi_3}{b}}\big|\partial\Phi_3-\frac{i\beta}{b}\partial\varphi_3\big|^2\right)$, so the Lagrangian (in the form \eqref{L_effective}) has the form 
\be
\ba{c}
\dps \mathcal{L}_{\scriptscriptstyle{(7|2)}}^{\text{eff.} (2)}=  \frac{1}{8\pi}\sum_{k=1}^3 \left(\big(\partial_{\mu}\Phi_k\big)^2+\big(\partial_{\mu}\varphi_k\big)^2\right)+ \Lambda e^{\frac{\Phi_1 }{b}} \big|\partial\Phi_1+ i \partial\varphi_1\big|^2 + \Lambda e^{\frac{-\Phi_1 + \Phi_2}{b}}\big|\partial\Phi_2  +\frac{i\beta}{b}\partial\varphi_2\big|^2   \\
\\
\dps  + \frac{b^2}{8\pi} \left( \Lambda e^{\frac{\Phi_3 - \Phi_2}{b}}\big|\partial\Phi_3+\partial\varphi_3\big|^2  + \Lambda e^{\frac{-\Phi_3-\Phi_2}{b}}\big|\partial\Phi_3- \frac{i\beta}{b}\partial\varphi_3\big|^2 \right) \theta\theta^* \\ \\
\dps  + \frac{b^2}{8\pi} \left( \Lambda e^{\frac{\Phi_3 }{b}}\big|\partial\Phi_3+\frac{i\beta}{b}\partial\varphi_3\big|^2  + \Lambda e^{\frac{-\Phi_3}{b}}\big|\partial\Phi_3- \frac{i\beta}{b}\partial\varphi_3\big|^2 \right)
\\
\\
\dps + \frac{b^2}{8\pi} \left( \partial\theta^*\bar{\partial}\theta \, \left( \left( e^{\frac{\Phi_2}{b}} + 4\pi  \Lambda ~ e^{\frac{2\Phi_3 -  \Phi_2}{b}}\right)-\frac{1}{4} \left( e^{\frac{2\Phi_3}{b}} + 8 \pi  \Lambda ~ e^{\frac{3\Phi_3 -  \Phi_2}{b}} \right) \theta\theta^* \right) \right). 
\ea
\ee
and after the change 
\be
\ba{c}
\dps \nu = \frac{1}{2} b^{-2}, \quad \epsilon =- 8 \pi \Lambda, \quad X_j = x_j+i\phi_j = \frac{\Phi_j}{2b} + i \frac{\varphi_j}{2b}, \quad j = \overline{1,3}\\
\\
\partial_{-} =  \partial, \quad \partial_+ = \bar \partial, \quad \dps \Theta^* = \frac{\theta}{2 \sqrt{i}},\quad \dps \Theta = \frac{\theta^*}{2\sqrt{i}}, 
\ea
\ee
we get \eqref{n3p2}. 

The $p=3$ deformation the diagram looks as 
\begin{figure}[H] 
~~~~~~~~~~~~~~~~~~~~~~~~~~~~~~~~~~~~~~~~~~~~~~~~~~~~~~~~~~~~~~~~~~~~~~~~~~~~~~~~~~~~~~~~~~~
\centering 
\begin{picture}(300,90)(275,88)
    \Thicklines
    \unitlength 5pt
{\color{red}\put(25,24.8){\circle{2}}
\put(24.4,26.3){\line(1,0){1.2}}}
\put(24,22){$\scriptstyle{\boldsymbol{\beta}_{12}}$}
    
    \put(29,32){\circle{2}}
    \put(29,18){\circle{2}}
    \put(35.4,24,4){\line(-1,-1){7}}
    \put(35.4,25,6){\line(-1,1){7}}
    \put(28.4,31.4){\line(1,1){1.2}}
    \put(28.4,18.6){\line(1,-1){1.2}}
    \put(29,19){\line(0,1){12}}

    \put(36,25){\circle{2}}
    \put(35.4,24,4){\line(1,1){1.2}}
    \put(35.4,25,6){\line(1,-1){1.2}}
    \put(37,25){\line(1,0){7.5}}

    \put(45.5,25){\circle{2}}
    \put(44.9,24,4){\line(1,1){1.2}}
    \put(44.9,25,6){\line(1,-1){1.2}}
    \put(46.5,25){\line(1,0){7.5}}

    \put(55,25){\circle{2}}
    \put(54.4,24,4){\line(1,1){1.2}}
    \put(54.4,25,6){\line(1,-1){1.2}}
    \put(56,25){\line(1,0){7.5}}
    \put(64.5,25){\circle{2}}
    \put(63.9,24,4){\line(1,1){1.2}}
    \put(63.9,25,6){\line(1,-1){1.2}}

    \put(65.5,25){\line(1,0){1.0}}
    \put(66.9,25){\line(1,0){1.0}}
    \put(68.3,25){\line(1,0){1.0}}
    \put(69.7,25){\line(1,0){1.0}}
    \put(71.1,25){\line(1,0){1.0}}
    \put(72.5,25){\line(1,0){0.6}}

    {\color{red}
     \put(40.75,30){\circle{2}}
     \put(40.15,31.5){\line(1,0){1.2}}}
    \put(40.15,27.6){$\scriptstyle{\boldsymbol \beta}_{34}$}
    
     {\color{red}
     \put(59.75,30){\circle{2}}
     \put(59.15,31.5){\line(1,0){1.2}}}
    \put(59.15,27.6){$\scriptstyle{\boldsymbol \beta}_{56}$}
    
    {\color{red}
    \put(74,25){\circle{2}}
    \put(73.4,24,4){\line(1,1){1.2}}
    \put(73.4,25,6){\line(1,-1){1.2}}}
    
    \put(75,25){\line(1,0){1.0}}
    \put(76.4,25){\line(1,0){1.0}}
    \put(77.8,25){\line(1,0){1.0}}
    \put(79.2,25){\line(1,0){1.0}}
    \put(80.6,25){\line(1,0){1.0}}
    \put(82,25){\line(1,0){0.6}}

    \put(83.5,25){\circle{2}}

    \put(26.5,16){$\scriptstyle{\boldsymbol{\alpha}_{1}}$}
    \put(26.5,33.5){$\scriptstyle{\boldsymbol{\alpha}_{2}}$}
    \put(35.4,22.5){$\scriptstyle{\boldsymbol{\alpha}_{3}}$}
    \put(44.9,22.5){$\scriptstyle{\boldsymbol{\alpha}_{4}}$}
     \put(54.4,22.5){$\scriptstyle{\boldsymbol{\alpha}_{5}}$}
     \put(63.6,22.5){$\scriptstyle{\boldsymbol{\alpha}_{6}}$}
     \put(73.1,22.3){$\scriptstyle{\boldsymbol{\beta}^{(3)}_{1}}$}
     \put(82.6,22.3){$\scriptstyle{\boldsymbol{\beta}_{7}}$}
     
  \end{picture}
    \caption{The diagram for the $p=3$ deformation of $OSp(7|2)$. The screenings we taking are in red. }
    \label{fig:n3p3}
\end{figure}
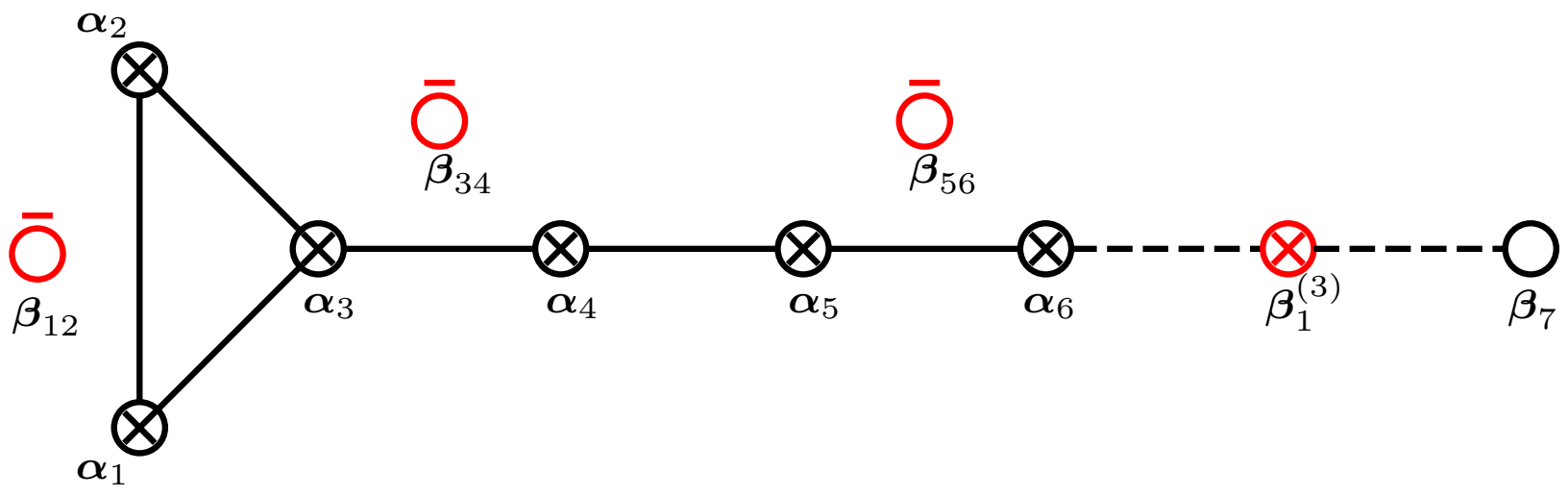

We take the screenings $\boldsymbol{\beta}_{12}$, $\boldsymbol{\beta}_{34}$, $\boldsymbol{\beta}_{56}$ and  $\boldsymbol{\beta}^{(3)}_{1}$
\be
\boldsymbol{\beta}_{12} =\frac{1}{b}\boldsymbol{E}_{1}, \quad \boldsymbol{\beta}_{34} = \frac{1}{b}(\boldsymbol{E}_{2}-\boldsymbol{E}_{1}), \quad \boldsymbol{\beta}_{56}=\frac{1}{b}(\boldsymbol{E}_{3}-\boldsymbol{E}_{2}),\quad \boldsymbol{ \beta}^{(3)}_1  = -\frac{\boldsymbol{E}_2}{b} + \frac{i \beta}{b} \boldsymbol{\epsilon}.  
\ee
The Lagrangian (in the form \eqref{L_effective}) is ($A_{+} = e^{-\frac{\Phi_3}{b}} - 4 \pi \Lambda$, $A_{-}=0$)
\be
\ba{c}
\dps \mathcal{L}_{\scriptscriptstyle{(7|2)}}^{\text{eff.} (3)}=  \frac{1}{8\pi}\sum_{k=1}^3 \left(\big(\partial_{\mu}\Phi_k\big)^2+\big(\partial_{\mu}\varphi_k\big)^2\right)+ \Lambda e^{\frac{-\Phi_1 + \Phi_2}{b}} \big|\partial\Phi_2+ i \partial\varphi_2\big|^2 + \Lambda e^{\frac{-\Phi_2 + \Phi_3}{b}} \big|\partial\Phi_3+ i \partial\varphi_3\big|^2    \\
\\
\dps +\frac{b^2}{8\pi} \left( \partial\theta^*\bar{\partial}\theta \, \left( \left( e^{\frac{\Phi_2}{b}} + 4\pi  \Lambda ~ e^{\frac{2\Phi_3 -  \Phi_2}{b}}\right)-\frac{1}{4} \left( e^{\frac{2\Phi_3}{b}} + 8 \pi  \Lambda ~ e^{\frac{3\Phi_3 -  \Phi_2}{b}} \right) \theta\theta^* \right) \right).
\ea
\ee
and after the change 
\be
\ba{c}
\dps \nu = \frac{1}{2} b^{-2}, \quad \epsilon =- 4 \pi \Lambda, \quad X_j = x_j+i\phi_j = \frac{\Phi_j}{2b} + i \frac{\varphi_j}{2b}, \quad j = \overline{1,3}\\
\\
\partial_{-} =  \partial, \quad \partial_+ = \bar \partial, \quad \dps \Theta^* = \frac{\theta}{2 \sqrt{i}},\quad \dps \Theta = \frac{\theta^*}{2\sqrt{i}}, 
\ea
\ee
we get \eqref{n3p3}.

\section{$OSp(N|2m)$ S-matrix}
\label{sec:S-matrix}

The construction of a Lagrangian from a system of  screening charges does not guarantee that the resulting theory  is dual to the deformed $OSp(N|2m)$ sigma model. In order to establish the validity of such a screening description, we  compare the perturbative $S$-matrix in the weak-coupling limit with the corresponding expansion of the exact $S$-matrix around the free theory point. The exact $S$-matrix is obtained from the trigonometric $R$-matrix solution of the graded Yang-Baxter  equation, associated with the corresponding quantum affine superalgebra $U_q(\widehat{\mathfrak{osp}}(N|2m))$. Such trigonometric solutions first were obtained in \cite{Bazhanov:1984gu} and were also presented in \cite{galleas2004r}.  In the rational limit, the trigonometric $S$-matrix reduces to that of the undeformed theory. 

In this section we discuss the correspondence between Toda-like Lagrangians, associated with different screening systems and trigonometric $R$-matrices with different choices of grading. Different gradings may give  physically nonequivalent  solutions of the Yang-Baxter equation. We call two solutions equivalent, if the corresponding $S$-matrices are related to each other by a gauge  and  twist transformation, which we consider below.

We begin by recalling  the trigonometric solution   of the graded Yang-Baxter equation. We  follow  the notation of  \cite{galleas2004r}, with a modification described below. 

The $R$-matrix acts on the tensor product of two graded spaces $V$
\begin{equation}
    R\,: \;V\otimes V\, \rightarrow\, \;V\otimes V\,.
\end{equation}
The $R$-matrix satisfies the graded Yang-Baxter equation, which can be written in the following form
\begin{align}\label{eq:gradedYB}
    R^{k_1k_2}_{i_1i_2}(\mu_1)R^{j_1k_3}_{k_1i_3}(\mu_1+\mu_2)R^{j_2j_3}_{k_2k_3}(\mu_2)(-1)^{p_{i_1}p_{i_2}+p_{k_1}p_{i_3}+p_{k_2}p_{k_3}}=
    \\
    = R^{k_2k_3}_{i_2i_3}(\mu_2)R^{k_1j_3}_{i_1k_3}(\mu_1+\mu_2)R^{j_1j_2}_{k_1k_2}(\mu_1)(-1)^{p_{i_2}p_{i_3}+p_{i_1}p_{k_3}+p_{k_1}p_{k_2}}\,,\notag
\end{align}
where the indices $i_l,\,j_l,k_l = 1\ldots N+2m$ and $p_i$ denotes the $\mathbb{Z}_2$ grading of the corresponding state
\begin{equation}
    p_i = \begin{cases}
        1\,,\text{for an odd state ,}
        \\
        0\,,\text{for an even state}\,.
    \end{cases}
\end{equation}
Introducing the graded permutation operator
\begin{equation}
    P^{j_1j_2}_{i_1i_2} = (-1)^{p_{i_1}p_{i_2}}\delta^{j_2}_{i_1}\delta_{i_2}^{j_1}\,,
\end{equation}
we define the non-graded $R$-matrix
\begin{equation}
    \check{R} = PR \,.
\end{equation}
Then  the grading signs in \eqref{eq:gradedYB}  are absorbed into the definition of $\check R$, and the  non-graded matrix satisfies the Yang-Baxter equation in the standard  non-graded form
\begin{equation} \label{eq:gradedYB2}        \check{R}^{k_2k_1}_{i_1i_2}(\mu_1)\check{R}^{k_3j_1}_{k_1i_3}(\mu_1+\mu_2)\check{R}^{j_3j_2}_{k_2k_3}(\mu_2)=
     \check{R}^{k_3k_2}_{i_2i_3}(\mu_2)\check{R}^{j_3k_1}_{i_1k_3}(\mu_1+\mu_2)\check{R}^{j_2j_1}_{k_1k_2}(\mu_1)\,,
\end{equation}
The solution of the  Yang-Baxter equation \eqref{eq:gradedYB2} can be written as \cite{galleas2004r}
\begin{align}\label{eq:R-check}
    &\check{R}_{ab}(\mu)   = \sum\limits_{\substack{\alpha = 1,\, \\
    \alpha\neq\alpha'}}^{N+2m} a_{\alpha}(\mu)\, \hat e^{(a)}_{\alpha\alpha}\otimes \hat e_{\alpha\alpha}^{(b) } + b(\mu) \sum\limits^{N+2m}_{\substack{\alpha,\,\beta=1,\\\alpha\neq\beta,\,\alpha\neq\beta'}} \hat e^{(a)}_{\alpha\beta}\otimes \hat e_{\beta\alpha}^{(b) } + 
    \\
    &+\bar c(\mu) \sum\limits^{N+2m}_{\substack{\alpha,\,\beta = 1\\\alpha<\beta,\,\alpha\neq\beta'}} \hat e^{(a)}_{\alpha\alpha}\otimes \hat e_{\beta\beta}^{(b) }
    +  c(\mu) \sum\limits^{N+2m}_{\substack{\alpha,\,\beta = 1\\\alpha>\beta,\,\alpha\neq\beta'}} \hat e^{(a)}_{\alpha\alpha}\otimes \hat e_{\beta\beta}^{(b) } +  \sum\limits^{N+2m}_{\alpha,\,\beta=1} d_{\alpha\beta}(\mu)\,\hat e^{(a)}_{\alpha'\beta}\otimes \hat e_{\alpha\beta'}^{(b) }\,,\notag
\end{align}
where $\check R_{ab}$ acts on the tensor product of the graded spaces $V_a$ and $V_b$.  The primed indices are defined by
\begin{align}
    \alpha' = N+2m + 1 - \alpha\,,\quad
    \beta' = N+2m + 1 - \beta\,,
\end{align}
and $\hat e^{(a)}_{\alpha\beta}$ denotes the matrix acting in the graded space  $V_a$ whose only non-zero element equal to  $1$ at the position $\alpha,\,\beta$. The functions $a_{\alpha}(\mu),\, b(\mu),\, c(\mu),\,\bar c(\mu),\,d_{\alpha\beta}(\mu)$ are the Boltzmann weights, which depend on the grading choice and the deformation parameter.
We focus on the case of  odd $N=2n+1$ and introduce
\begin{equation}\label{eq:k}
    k = N - 2m - 2 = 2n-2m - 1\,.
\end{equation}
For the construction  of the $S$-matrix it is convenient to adopt the parametrization of \cite{Alfimov:2020jpy}, in which the spectral parameter $\mu$ and the deformation parameter $q$ are expressed as follows
\begin{equation}
    \mu = k \lambda\theta\,,\quad q = e^{2\pi i \lambda}\,,
\end{equation}
where $\theta = \theta_1 - \theta_2$ is the difference in the rapidities of the scattering particles. 
The explicit expressions for the Boltzmann weights and the relation between the parameterizations of $R$-matrix are given  in Appendix \ref{sec:R-matrix}.

The Yang-Baxter equation fixes the matrix structure of the two-particle scattering matrix only up to an overall scalar factor. The scattering $S$-matrix is  constructed from the $\check R$-matrix as
\begin{equation}\label{exactS-matrix}
    S_{i_1 i_2}^{j_1 j_2}(\theta) = F(\theta)\frac{\check R_{i_1i_2}^{j_1j_2}(\theta)}{\sinh k\lambda(\theta - i \pi)\sinh k\lambda\left(\theta - \frac{2i\pi}{k}\right)}\,.
\end{equation}
where $F(\theta)$ is the overall scalar factor. As in \cite{Alfimov:2020jpy}, we choose the same scalar factor $F(\theta)$ as in  the deformed $O(N)$ sigma model, up to the replacement $N \rightarrow N-2m = k + 2$
\begin{equation}
    F(\theta) = -\exp\left(i\int\limits_{-\infty}^{+\infty}\,d\omega\frac{\cosh\frac{\pi \omega(k-2)}{2k}\sinh\left[\frac{\pi\omega}{k}\left(\frac{1}{2\lambda}-1\right)\right]\sin\omega\theta}{\omega \cosh\frac{\pi\omega}{2}\sinh\frac{\pi\omega}{2k\lambda}}\right)\,.
\end{equation}
The scalar factor $F(\theta)$ satisfies the following conditions
\begin{equation}
    F(\theta)F(-\theta) = 1\,, \quad F(i\pi - \theta) = F(\theta)\frac{\sinh k\lambda\theta\,\sinh k\lambda\left(\theta-\frac{i\pi(k-2)}{k}\right)}{\sinh k\lambda(\theta-i\pi)\sinh k\lambda\left(\theta - \frac{2i\pi}{k}\right)}\,,
\end{equation}
which guarantee unitarity and crossing symmetry of the $S$-matrix.


Let us turn to a comparison of the exact trigonometric $S$-matrix with the perturbative $S$-matrix derived from the Toda-like Lagrangians in the weak-coupling limit. Our goal is to determine which choice of grading of the trigonometric $R$-matrix  corresponds to each  screening system.  
To this end, we calculate $2\rightarrow2$ scattering amplitudes at  tree level   for the Toda-like Lagrangians and compare the obtained result with the expansion of the trigonometric $S$-matrix around  the free theory point.

To calculate the perturbative $S$-matrix from the Toda-like Lagrangians, we first bring the original Euclidean Lagrangians to a form suitable for perturbative calculation in Minkowski signature. To this end, we perform a series of transformations following the procedure described in \cite{Alfimov:2020jpy}. The details of this procedure are given  in Appendix \ref{sec:Perturbative-S-matrix}. 

First, we rewrite the part of  the Lagrangian involving the  bosonic spinors $\uppsi$ and $\bar\uppsi$ in terms of their components. As a result, we obtain first-order $\beta\gamma$-system \cite{Alfimov:2023lkw}. Then we eliminate the auxiliary fields $\beta$ and $\beta^*$. Since we are interested in tree-level amplitudes, we can neglect the contribution of the quantum corrections arising from integration and eliminate them  using the classical equations of motion. Finally, we rescale the remaining fields to obtain kinetic terms in canonical form and  analytically continue the resulting Lagrangian to Minkowski signature. 

Restricting our consideration to the scattering of  particles of mass $M$,
 we choose the following ordered bases of  one-particle states for the $OSp(5|2)$ and $OSp(7|2)$ dual Lagrangians, respectively 
\begin{equation} (\Upsilon,\,\psi_2,\,\psi_1,\,\Phi,\,\bar\psi_1,\,\bar\psi_2,\,\Upsilon^*)\,,\quad  (\Upsilon,\,\psi_3,\,\psi_2,\,\psi_1,\,\Phi_2,\,\bar\psi_1,\,\bar\psi_2,\,\bar\psi_3,\,\Upsilon^*)\,.
\end{equation}


The perturbative $S$-matrix can be written in the form
\begin{equation}
    S_{\text{pert}} = P + T_{\text{tree}} +\mathcal{O}(b^4)\,,\quad T_{\text{tree}} = \mathcal{O}(b^2)\,,
\end{equation}
where $T_{\text{tree}}$ denotes the contribution of the connected tree-level diagrams to the two-particle $S$-matrix, and $P$ is a graded permutation operator, which coincides with the $S$-matrix of the  free theory.

For the $OSp(5|2)$ sigma models the tree-level $T$-matrix receives contribution solely from diagrams involving a single quartic interaction vertex of order by $\sim b^2$. In contrast, the Lagrangians  \eqref{OSP(7|2)-Lagrangian-alpha4}, \eqref{OSP(7|2)-Lagrangian-alpha5}, \eqref{OSP(7|2)-Lagrangian-alpha3} associated with $OSp(7|2)$ sigma model also contain cubic interaction vertices of order $b$. Consequently, the tree-level $2\rightarrow 2$ scattering amplitudes receives additional contribution at order $b^2$ from the diagrams, involving exchange of intermediate particles. In particular, the heavy scalar field $\Phi_1$, whose mass is $\sqrt{3}M$, from the Lagrangians \eqref{OSP(7|2)-Lagrangian-alpha4}, \eqref{OSP(7|2)-Lagrangian-alpha5}, \eqref{OSP(7|2)-Lagrangian-alpha3} enters the calculation only through internal propagators and does not appear as an external state. 

The weak-coupling limit  $b \rightarrow 0$ of the Toda-like theories corresponds to the free theory point $\lambda = \frac{1}{2}$ of the trigonometric $S$-matrix.
To establish the correspondence between two descriptions, we check  that the  leading correction to the graded permutation operator $P$ in the expansion of the exact $S$-matrix around this point  must reproduces $T_{\text{tree}}$.

However, the basis in which $R$-matrix was originally defined does not necessarily coincide with the one-particle basis used for the perturbative calculation.
Therefore, before comparing  the exact and perturbative results, we apply a rapidity-dependent gauge transformation and an additional twist transformation. 
The gauge transformation  acts on the tensor product of the  one-particle states. Under the combined gauge and twist transformation, the $S$-matrix is transformed as 
\begin{equation}
    {S_\text{tr}}_{i_1i_2}^{j_1j_2}(\theta) = (M^{-1})_{i_1}^{k_1}(\theta_2)(M^{-1})_{i_2}^{k_2}(\theta_1){S_\text{tw}}_{k_1k_2}^{l_1l_2}(\theta) M_{l_1}^{j_1}(\theta_1) M_{l_2}^{j_2}(\theta_2)\,,
\end{equation}
where we denote the twisted $S$-matrix by $S_{\text{tw}}$.

Expanding the transformed trigonometric  $S$-matrix around the free theory point $\lambda = \frac{1}{2}$, we obtain
\begin{equation}
    S_{\text{tr}}(\theta,\,\lambda) = S_{\text{tr}}^{(0)}(\theta) + \left(\lambda-\frac{1}{2}\right) S^{(1)}_{\text{tr}}(\theta) + \mathcal{O}\left(\left(\lambda-\frac{1}{2}\right)^2\right)\,,
\end{equation}
where
\begin{equation}
    S_{\text{tr}}^{(0)}(\theta) = S_{\text{tr}}(\theta,\,\lambda)|_{\lambda = \frac{1}{2}}\,,\quad S^{(1)}_{\text{tr}}(\theta) = \frac{\partial}{\partial \lambda} S_{\text{tr}}(\theta,\lambda)|_{\lambda = \frac{1}{2}}\,.
\end{equation}


For the $OSp(5|2)$ sigma models, we find that the tree-level perturbative $S$-matrices, derived  from  both  Lagrangians \eqref{OSP(5|2)-Lagrangian-scaled12} and \eqref{OSP(5|2)-Lagrangian-scaled3} agree with the leading non-trivial order in the weak-coupling expansion of the trigonometric $S$-matrix with the grading $p=(0,1,0,0,0,1,0)$. Note that establishing this agreement requires different gauge transformations of the trigonometric $S$-matrix. 

For the $OSp(7|2)$ sigma model, the Lagrangians \eqref{OSP(7|2)-Lagrangian-alpha4} and \eqref{OSP(7|2)-Lagrangian-alpha5} correspond to  the grading $p=(0,0,1,0,0,0,1,0,0)$, whereas  the Lagrangians \eqref{OSP(7|2)-Lagrangian-alpha3} and \eqref{OSP(7|2)-Lagrangian-alpha12} correspond to the grading 
$p=(0,1,0,0,0,0,0,1,0)$, respectively. 

Notice that in both $OSp(5|2)$ and $OSp(7|2)$ cases, the Lagrangians related by the change of the projectors $\gamma_+ \leftrightarrow \gamma_-$ acting on the bosonic spinor correspond to the same grading of the  trigonometric $R$-matrix. Although this change modifies the interactions in Minkowski signature, the corresponding tree-level $S$-matrices are related by a change of basis and a twist. It is natural to conjecture that, for the deformed $OSp(2n+1|2m)$ sigma model, such a change of projectors preserves the grading.

\section{Conclusions}\label{sec:Conclusions}

In this paper, we have further investigated the dual description of $\eta$-deformed $OSp(N|2m)$ sigma models in terms of integrable Toda-type field theories with exponential interactions. We have demonstrated how these two classes of theories, which are most effectively applicable different coupling regimes, can be understood within a common framework based on the language of screening charges. We have further substantiated this correspondence by explicitly establishing a connection between the scattering matrix of the Toda-type theories and the $R$-matrix solution of the Yang-Baxter equation with the $q$-deformed $OSp(N|2m)$ symmetry associated to the considered sigma models.

In the Section \bref{sec:diagrams}, we present all admissible injections of the screening diagram for $\eta$-deformed $O(N)$ sigma model, thereby generalizing the results of \cite{Alfimov:2020jpy}. These injection transformations generate the screening diagrams corresponding to the $\eta$-deformed integrable $OSp(2n+1|2)$ sigma models.

Using these diagrams, in the Section \bref{sec:btozero} we construct $2(n-1)$ integrable Toda-type field theories in the weak-coupling regime. The resulting theories are naturally organized into pairs, with the two members of each pair differing only in their symplectic fermion field content.

In Section \bref{sec:btoinfty}, we provide a further illustration of the proposed duality by investigating the expansion of the $\eta$-deformed $OSp(2n+1|2)$ sigma model around its UV fixed point. We first show that this fixed point is described by the WZW model which appears in the UV limit of other integrable sigma models \cite{Alexandrov:2026ifj}. We then calculate the leading corrections to the UV fixed point theory and demonstrate that their structure can once again be read off from the diagrams introduced in the Section 2. Thus, the Sections 3 and 4 establish the universality of the diagrams associated with the $q$-deformed $OSp(2n+1|2)$ symmetry: they encode both the Toda-type theories in the weak-coupling regime and the perturbative structure of the sigma models near their UV fixed point.

Finally, in the  Section \bref{sec:S-matrix}, we show that the Toda-type Lagrangians, which describe the dual regime of the $\eta$-deformed $OSp(2n+1|2)$ sigma model, indeed correctly reproduce the exact solution of the Yang-Baxter equation with the $q$-deformed $OSp(2n+1|2)$ symmetry. We show that the perturbative $S$-matrix, computed directly from the Lagrangians constructed in the Section 3 in the limit $b \to 0$, can be recovered from the trigonometric $R$-matrix in the limit $q \to -1$. This agreement provides an additional non-trivial check of the proposed duality and reveals the integrable structure underlying the two descriptions of the considered integrable field theory.

\paragraph{Acknowledgments.} We thank Alexey Litvinov, Alexey Byckhov and Ivan Kalinichenko for fruitful and stimulating discussions. 

\appendix 
\section{$R$-matrix parametrization}\label{sec:R-matrix}

In this appendix we present the explicit form of the trigonometric solution of the graded Yang-Baxter equation \eqref{eq:gradedYB2}, associated with the quantum affine superalgebra $U_q\left(\widehat{\mathfrak{osp}}(N|2m)\right)$. We start with the parametrization introduced in \cite{galleas2004r}. The corresponding $\check R$-matrix  is given by \eqref{eq:R-check} with the following Boltzmann weights

\begin{align}\label{eq:abc-weights}
    &a_\alpha(\mu)
    =(e^{2\mu}-\zeta)
    \left(
    e^{2\mu(1-p_\alpha)}
    -q^2e^{2\mu p_\alpha}
    \right)\,,
    \\
    &b(\mu)
    =q(e^{2\mu}-1)(e^{2\mu}-\zeta)\,,
    \notag\\
    &c(\mu)
    =(1-q^2)(e^{2\mu}-\zeta)\,,
    \notag\\
    &\bar c(\mu)
    =e^{2\mu}c(\mu)\,,\notag
\end{align}
and the remaining weight $d_{\alpha\beta}(\mu)$ has the form
\begin{align}
    &d_{\alpha\alpha}(\mu)
    =
    q(e^{2\mu}-1)(e^{2\mu}-\zeta)
    +e^{2\mu}(q^2-1)(\zeta-1)\,,
    &&\alpha=\alpha'\,,
    \\
    &d_{\alpha\alpha}(\mu)
    =(e^{2\mu}-1)
    \left[
    (e^{2\mu}-\zeta)(-1)^{p_\alpha}q^{2p_\alpha}
    +e^{2\mu}(q^2-1)
    \right]\,,
    &&\alpha\neq\alpha'\,,\notag
    \\
    &d_{\alpha\beta}(\mu)
    =(q^2-1)
    \left[
    \zeta(e^{2\mu}-1)
    \frac{\varepsilon_\alpha}{\varepsilon_\beta}
    q^{t_\alpha-t_\beta}-\delta_{\alpha,\beta'}(e^{2\mu}-\zeta)
    \right]\,,
    &&\alpha<\beta\,,\notag
    \\
    &d_{\alpha\beta}(\mu)
    =(q^2-1)e^{2\mu}
    \left[
    (e^{2\mu}-1)
    \frac{\varepsilon_\alpha}{\varepsilon_\beta}
    q^{t_\alpha-t_\beta}-\delta_{\alpha,\beta'}(e^{2\mu}-\zeta)
    \right]\,,
    &&\alpha>\beta\,,\notag
\end{align}
where $p_{\alpha}$ is the parity of the corresponding state. 
For the $U_q\left(\widehat{\mathfrak{osp}}(N|2m)\right)$ case parameter $\zeta$ is given by
\begin{equation}
    \zeta = q^{2n-2m-1} = q^k\,,
\end{equation}
where $k$ is defined in \eqref{eq:k}.

For odd $N=2n+1$, the parameters $\varepsilon_{\alpha}$ and $t_{\alpha}$ entering  the $\check R$-matrix are specified as follows. The parameters $\varepsilon_{\alpha}$ are given by
\begin{equation}
    \varepsilon_\alpha=
    \begin{cases}
        (-1)^{-p_\alpha/2}\,,
        &\alpha<\alpha'\,,
        \\
        1\,,
        &\alpha=\alpha'\,,
        \\
        (-1)^{p_\alpha/2}\,,
        &\alpha>\alpha'\,,
    \end{cases}
\end{equation}
while the parameters $t_{\alpha}$ take the form
\begin{equation}
    t_\alpha=
    \begin{cases} 
        \alpha+\frac12-p_\alpha   +2\sum\limits_{\beta=\alpha}^{n+m}p_\beta\,,
        &\alpha<\alpha'\,,\\
        n+m+1\,,
        &\alpha=\alpha'\,,\\
        \alpha-\frac12+p_\alpha -2\sum\limits_{\beta=n+m+2}^{\alpha}p_\beta\,,
        &\alpha>\alpha'\,.
    \end{cases}
\end{equation}

In order to bring the $\check R$-matrix into the form described in \cite{Alfimov:2020jpy} we first introduce the parametrization
\begin{equation}
    \mu = k \lambda\theta\,,\quad q = e^{2\pi i \lambda}\,,\quad \zeta = e^{2\pi i k \lambda}\,.
\end{equation}
Under these changes, all Boltzmann weights acquire a common factor $4e^{2k\lambda\left(\theta+\frac{i\pi(k+2)}{2k}\right)}$, which can be removed since the solution of the Yang-Baxter equation is defined up to an overall scalar function of the spectral parameter.

As a result, the Boltzmann weights in the new parametrization take the following form
\begin{align}\label{eq:abc-weights_new_paramter}
    &a_\alpha(\theta)
    = \sinh k\lambda(\theta - i\pi) \sinh k\lambda \left((-1)^{p_{\alpha}}\theta - \frac{2i\pi}{k}\right)\,,
    \\
    &b(\theta)
    =\sinh k\lambda(\theta-i\pi)\sinh k\lambda\theta\,,
    \notag\\
    &c(\theta)
    =-i e^{-k\lambda\theta}\sinh k\lambda(\theta-i\pi)\sin 2\pi\lambda\,,
    \notag\\
    &\bar c(\theta)
    =-i e^{k\lambda\theta}\sinh k\lambda(\theta-i\pi)\sin 2\pi\lambda\,,\notag
\end{align}
    and the remaining weights are given by 
\begin{align}
   &d_{\alpha\alpha}(\theta) =  \sinh k\lambda(\theta-i\pi)\sinh k\lambda\theta - \sin 2\pi\lambda \sin k\pi\lambda\,, &&\alpha = \alpha'\,,
   \\
   &d_{\alpha\alpha}(\theta) = \sinh k\lambda\theta\sinh k\lambda \left((-1)^{p_{\alpha}}(\theta-i\pi) +\frac{2i\pi}{k}\right)\,, && \alpha\neq\alpha',\notag
   \\
   &d_{\alpha\beta}(\theta) = i e^{-k\lambda\theta}\sin 2\pi\lambda \bigg[e^{i\pi\lambda(k+2(t_{\alpha}-t_{\beta}))}\frac{\epsilon_{\alpha}}{\epsilon_{\beta}}\sinh k\lambda\theta - \delta_{\alpha\beta'}\sinh k\lambda(\theta-i\pi)\bigg]\,, &&\alpha < \beta\,,\notag
   \\
   &d_{\alpha\beta}(\theta) = i e^{k\lambda\theta}\sin 2\pi\lambda \left[e^{i\pi\lambda(-k+2(t_{\alpha}-t_{\beta}))}\frac{\epsilon_{\alpha}}{\epsilon_{\beta}}\sinh k\lambda\theta - \delta_{\alpha\beta'}\sinh k\lambda(\theta-i\pi)\right]\,, &&\alpha > \beta\,.\notag
\end{align}
Thus, in the new parametrization, the Boltzmann weights are expressed in terms of the rapidity difference $\theta$ and the deformation parameter $\lambda$. As shown in \cite{Alfimov:2020jpy}, for an appropriate choice of gauge, the resulting $\check R$-matrix is $PT$-invariant and crossing-symmetric. The corresponding $S$-matrix constructed in  Section 5 \eqref{exactS-matrix} satisfies  unitarity and crossing-symmetry.

For the comparison with the perturbative $S$-matrices derived from the Toda-like Lagrangians, we perform a rapidity-dependent gauge transformation. Below we present the explicit  form of the matrices $M(\theta)$ defining the gauge transformation.

For the deformed $OSp(5|2)$ sigma model with the grading $p=(0,1,0,0,0,1,0)$, we use the following gauge transformation
\begin{equation}
    M_{OSp(5|2)}^{(\alpha_1,\alpha_2)}(\vartheta) = e^{\lambda\vartheta}(\hat e_{13}+\hat e_{32}) + e^{2\lambda\vartheta}\hat e_{21} + \hat e_{44} + e^{-\lambda\vartheta} (\hat e_{56}+\hat e_{75}) + e^{-2\lambda\vartheta}\hat e_{67}\,.
\end{equation}

For the $OSp(7|2)$, we have $k=3$. The Lagrangian \eqref{OSP(7|2)-Lagrangian-alpha3} corresponds to the grading $p=(0,1,0,0,0,0,0,1,0)$. In this case, we use the following gauge transformation 
\begin{align}
    M^{\alpha_3}_{OSp(7|2)}(\vartheta) = e^{3\lambda\vartheta}(\hat e_{14} + \hat e_{33}) + e^{2\lambda\vartheta} \hat e_{21} + e^{\lambda\vartheta} \hat e_{42} + \hat e_{55}+
    \\
    + e^{-\lambda\vartheta}\hat e_{68} - e^{-2\lambda\vartheta}\hat e_{89} + e^{-3\lambda\vartheta}(\hat e_{77} + \hat e_{96})\,. \notag
\end{align}

The Lagrangians  \eqref{OSP(7|2)-Lagrangian-alpha4} and \eqref{OSP(7|2)-Lagrangian-alpha5}  correspond to the same grading $p = (0,0,1,0,0,0,1,0,0)$. Therefore, the same $\check R$-matrix describes  both theories. However, establishing the correspondence between the perturbative and exact $S$-matrices requires  different gauge transformations.
For the Lagrangian associated with $\alpha_4$ we find 
\begin{align}
    M^{\alpha_4}_{OSp(7|2)}(\vartheta) = e^{3\lambda\vartheta}\hat e_{16} + e^{2\lambda\vartheta} \hat e_{39} + e^{\lambda\vartheta}(\hat e_{23} + \hat e_{42}) + \hat e_{55} +
    \\
    + e^{-\lambda\vartheta}(\hat e_{68}+ \hat e_{87}) + e^{-2\lambda\vartheta}\hat e_{71} + e^{-3\lambda\vartheta}\hat e_{94}\,,\notag
\end{align}
while for the Lagrangian associated with $\alpha_5$, we obtain
\begin{align}
    M^{\alpha_5}_{OSp(7|2)}(\vartheta) = e^{3\lambda\vartheta}\hat e_{14}  + e^{\lambda\vartheta}(\hat e_{23} + \hat e_{42}) + \hat e_{31} +\hat e_{55} - \hat e_{79} + 
    \\
    + e^{-\lambda\vartheta}(\hat e_{68}+ \hat e_{87}) + e^{-3\lambda\vartheta}\hat e_{96}\,,\notag
\end{align}

In addition to the gauge transformation,  we perform a twist transformation. In all the cases considered here, the twist is implemented by a diagonal operator $V$ acting on the tensor product of the two one-particle spaces
\begin{equation}
    V_{ij}^{kl} = \delta_i^k \delta_j^l \,v_{ij}\,.
\end{equation}

In terms of the matrix elements, the twist transformation acts on the $S$-matrix elements  as follows
\begin{equation}
    (S_{\text{tw}})_{i_1i_2}^{j_1j_2}(\theta) = \frac{v_{i_1i_2}}{v_{j_1j_2}}S_{i_1i_2}^{j_1j_2}(\theta)\,.
\end{equation}
For  $n+m+1 < j < i < N+2m$, we choose
\begin{equation}
    v_{ij} = \frac{q+q^{-1}}{2} = \cos 2\pi\lambda\,.
\end{equation}
The corresponding elements involving conjugate particles are determined by the conditions
\begin{equation}
    v_{\bar i \bar j} = v_{ij}\,,\quad v_{\bar i j} = v_{i \bar j} = v_{ij}^{-1}\,.
\end{equation}
All the remaining coefficients are equal to 1.
 Since 
 \begin{equation}
     \cos 2\pi\lambda = -1 + \mathcal{O}\left(\left(\lambda-\frac{1}{2}\right)^2\right)\,,
 \end{equation}
the twist transformation  reduces at  tree-level to a change in the relative  signs of the amplitudes involving different types of  fermions.

\section{Lagrangians in Minkowski signature}
\label{sec:Perturbative-S-matrix}

To calculate the perturbative $S$-matrix, we  rewrite the Toda-like Lagrangians in Minkowski signature. In this appendix, we describe the technical details of this procedure, following \cite{Alfimov:2020jpy}, and present explicit expressions for the resulting Lagrangians.

First, we express the  bosonic spinors $\uppsi$ and $\bar\uppsi$ in terms of their components
\begin{equation}
    \uppsi = \begin{pmatrix}
       -i\gamma\\
        \beta^*
    \end{pmatrix}\,,
        \quad\bar\uppsi = (i\gamma^*, \;\beta)\,.
\end{equation}
Using the conventions $\gamma^1 = \sigma_1\,,\;\gamma^2 = \sigma_2\,,\;\gamma_{\pm} = (1\pm\sigma_3)/2$ and $\partial = \partial_1 - i\partial_2\,,\;\bar\partial = \partial_1 + i\partial_2$, we obtain
\begin{align}
    &i\bar\uppsi\gamma^{\mu}\partial_{\mu}\uppsi = \beta\bar\partial\gamma - \gamma^*\partial\beta^* = \beta\bar\partial\gamma +\beta^*\partial \gamma^* - \partial (\gamma^*\beta^*)\,,
    \\
    &(\bar\uppsi\gamma^{\mu}\uppsi)^2 = 4\beta^*\beta\gamma^*\gamma\,,\notag
    \\
    &\bar\uppsi \gamma_+ \uppsi = \gamma^*\gamma\,,\quad  \bar\uppsi \gamma_- \uppsi = \beta^*\beta\,.\notag
\end{align}
Then ignoring the total derivative gives the kinetic term of the first-order $\beta\gamma$-system.

In order to absorb the factors of $4\pi$, we perform the following rescaling
\begin{equation}
    \Phi_k \rightarrow 2\sqrt{\pi}\Phi_k\,,\quad  \hat b =2\sqrt{\pi} b  \,.
\end{equation}

Following the prescription of \cite{Alfimov:2020jpy}, we also perform the replacement
\begin{equation}
    \gamma^*\gamma \rightarrow - \gamma^*\gamma\,,
\end{equation}
in all terms containing this combination, except the quartic interaction of the spinor components $(\bar\uppsi\gamma^{\mu}\uppsi)^2 = 4\beta^*\beta\gamma^*\gamma$. This prescription gives that the resulting complex scalar field has mass $M$ in the free theory.

Then we eliminate the  the auxiliary fields $\beta$ and $\beta^*$. Since we are interested in tree-level scattering amplitudes, we solve the classical equation of motion for these fields perturbatively in $\hat b$ and substitute the solutions back into the Lagrangians, keeping terms up to order $\hat b^2$. Note that in the case of \eqref{OSP(5|2)-Lagrangian-scaled12}, the presence of the term $(\bar\uppsi\gamma_-\uppsi)^2 = (\beta^*\beta)^2$ makes the equations of motion for the auxiliary fields nonlinear. In particular, this leads to an interaction term that involves four first-order derivatives.

After we eliminate the fields $\beta$ and $\beta^*$ , the bosonic spinor sector is described by the complex scalar fields $\gamma$ and $\gamma^*$, which we rescale to bring their kinetic term to the canonical form
\begin{equation}
    \gamma = \sqrt{M}\Upsilon\,,\quad \gamma^* = \sqrt{M}\Upsilon^*\,.
\end{equation}

Finally, we analytically continue the resulting Lagrangians to Minkowski signature according to
\begin{align}
    \xi^2 = i\xi^0\,,\quad \partial_2 = -i\partial_0\,,\quad -i\partial \rightarrow - \partial_-\,,\quad \bar\partial \rightarrow  \partial_+\,,\quad \mathcal{L} \rightarrow - \mathcal{L}\,,\quad M \rightarrow -M\,.
\end{align}
We use the Minkowski metric $\eta = \text{diag}(1\,,\;-1)$ and the following conventions for the $\gamma$ matrices in Minkowski space
\begin{align}
    \gamma_M^0 = \begin{pmatrix}
        0 & -i \\
        i & 0
    \end{pmatrix}\,,\quad  \gamma_M^1 = \begin{pmatrix}
        0 & i \\
        i & 0
    \end{pmatrix}\,,\quad \gamma_{M5} = \gamma_M^0\gamma_M^1 = \begin{pmatrix}
        1 & 0 \\
        0 & -1
    \end{pmatrix}\,,
    \\
    \gamma_{M+} = \frac{1}{2}(1+\gamma_{M5}) = \begin{pmatrix}
        1 & 0 \\
        0 & 0
    \end{pmatrix}\,,\quad \gamma_{M-} = \frac{1}{2}(1-\gamma_{M5}) = \begin{pmatrix}
        0 & 0 \\
        0 & 1
    \end{pmatrix}\,.\notag
\end{align}
Here and throughout the subscript $M$ denotes Minkowski signature.

Expanding the resulting Lagrangians in $\hat b$ and ignoring field-independent terms, we obtain the following expressions in Minkowski space.
We begin with the $OSp(5|2)$ Lagrangian \eqref{OSP(5|2)-Lagrangian-scaled12}, which takes the form
\begin{align}\label{eq:OSP52alpha12}
    \mathcal{L}^{(\boldsymbol{\alpha}_1,\boldsymbol{\alpha}_2)}_{M,\scriptscriptstyle{OSp(5|2)}}
    &= \frac{1}{2}\left(\partial_{\mu}\Phi\right)^2
    +\partial_-\Upsilon^*\partial_+\Upsilon
    +\sum\limits_{k=1}^2\bar\psi_k
    \left(i\gamma^{\mu}\partial_{\mu}-M\right)\psi_k -
    \\
    &-\frac{M^2}{2}\Phi^2-M^2\Upsilon^*\Upsilon
    -\frac{\hat b^2 M^2}{6}\Phi^4
    -\frac{\hat b^2 M}{2}\Phi^2
    \left(\bar\psi_1\psi_1+\bar\psi_2\psi_2\right)-\notag
    \\
    &-\frac{\hat b^2}{2}\Phi^2
    \left(\partial_-\Upsilon^*\partial_+\Upsilon
    +M^2\Upsilon^*\Upsilon\right)
    +\frac{\hat b^2}{8}\sum\limits_{k=1}^2
    (\bar\psi_k\gamma^{\mu}\psi_k)
    (\bar\psi_k\gamma_{\mu}\psi_k)-\notag
    \\
    &-\hat b^2\bar\psi_1\psi_1\,\bar\psi_2\gamma_+\psi_2
    -\frac{\hat b^2}{M}\bar\psi_1\psi_1\,
    \partial_-\Upsilon^*\partial_+\Upsilon
    -\frac{\hat b^2}{M}\bar\psi_2\gamma_+\psi_2
    \left(\partial_-\Upsilon^*\partial_+\Upsilon
    +M^2\Upsilon^*\Upsilon\right)-\notag
    \\
    &-\frac{\hat b^2}{2M^2}
    \partial_-\Upsilon^*\partial_+\Upsilon
    \left(\partial_-\Upsilon^*\partial_+\Upsilon
    +M^2\Upsilon^*\Upsilon\right)
    +\mathcal{O}(\hat b^4)\,.\notag
\end{align}
The Lagrangian  \eqref{OSP(5|2)-Lagrangian-scaled3} differs from \eqref{OSP(5|2)-Lagrangian-scaled12} in the choice of the projector acting on the bosonic spinor in the interaction terms $\bar{\uppsi}\gamma_{+}\uppsi \leftrightarrow \bar{\uppsi}\gamma_{-}\uppsi$.
For  \eqref{OSP(5|2)-Lagrangian-scaled3}, we recover the result of \cite{Alfimov:2020jpy} (see Appendix C of \cite{Alfimov:2020jpy})
\begin{align}\label{eq:OSP52alpha3}
    \mathcal{L}^{(\boldsymbol{\alpha}_3)}_{M,\scriptscriptstyle{OSp(5|2)}}
    &= \frac{1}{2}\left(\partial_{\mu}\Phi\right)^2
    +\partial_-\Upsilon^*\partial_+\Upsilon
    +\sum\limits_{k=1}^2\bar\psi_k
    \left(i\gamma^{\mu}\partial_{\mu}-M\right)\psi_k -
    \\
    &-\frac{M^2}{2}\Phi^2-M^2\Upsilon^*\Upsilon
    -\frac{\hat b^2 M^2}{6}\Phi^4
    -\frac{\hat b^2 M}{2}\Phi^2
    \left(\bar\psi_1\psi_1+\bar\psi_2\psi_2\right)-\notag
    \\
    &-\frac{\hat b^2}{2}\Phi^2
    \left(\partial_-\Upsilon^*\partial_+\Upsilon
    +M^2\Upsilon^*\Upsilon\right)
    +\frac{\hat b^2}{8}\sum\limits_{k=1}^2
    (\bar\psi_k\gamma^{\mu}\psi_k)
    (\bar\psi_k\gamma_{\mu}\psi_k)-\notag
    \\
    &-\hat b^2\bar\psi_1\psi_1\,\bar\psi_2\gamma_+\psi_2
    -\hat b^2 M\bar\psi_1\psi_1\,\Upsilon^*\Upsilon
    -\frac{\hat b^2}{M}\bar\psi_2\gamma_+\psi_2
    \left(\partial_-\Upsilon^*\partial_+\Upsilon
    +M^2\Upsilon^*\Upsilon\right)-\notag
    \\
    &-\frac{\hat b^2}{2}\Upsilon^*\Upsilon
    \left(\partial_-\Upsilon^*\partial_+\Upsilon
    +M^2\Upsilon^*\Upsilon\right)
    +\mathcal{O}(\hat b^4)\,.\notag
\end{align}
We now turn to the $OSp(7|2)$ case. In addition to quartic interactions of order $\hat b^2$, the corresponding Lagrangians contain cubic interactions of order $\hat b$. 
Applying the  procedure described above to the Lagrangian  \eqref{OSP(7|2)-Lagrangian-alpha3}, we obtain 
\begin{align} \mathcal{L}_{M,\scriptscriptstyle{OSP(7|2)}}^{(\boldsymbol{\alpha}_3)} &= \frac{1}{2}\left(\partial_{\mu}\Phi_1\right)^2 + \frac{1}{2} \left(\partial_{\mu}\Phi_2\right)^2 +
     \partial_-\Upsilon^* \partial_+ \Upsilon+ \sum\limits_{k=1}^3 \bar\psi_k \left(i\gamma^{\mu}\partial_{\mu}-M\right)\psi_k 
    - \
    \\&-\frac{3M^2}{2}\Phi_1^2-\frac{M^2}{2}\Phi_2^2  - M^2\Upsilon^*\Upsilon -\notag
    \\
    &-\hat b M\Phi_1\left(\bar\psi_1\psi_1+\bar\psi_2\psi_2-\bar\psi_3\gamma_+\psi_3\right) 
    -\hat b\, \Phi_1 \left(\partial_-\Upsilon^*\partial_+ \Upsilon  
    + M^2 \Upsilon^* \Upsilon\right) -\notag
    \\
    &- \frac{\hat b M^2}{2} \Phi_1^3 + \frac{\hat b M^2}{2}\Phi_1\Phi_2^2  -\frac{\hat b^2M}{2}\Phi_1^2(\bar\psi_1\psi_1 + \bar\psi_2\psi_2 + \bar\psi_3\gamma_+\psi_3  ) + \notag
    \\
    &+\frac{\hat b^2}{8}\sum\limits_{k=1}^3 (\bar\psi_k\gamma^{\mu} \psi_k)(\bar\psi_k\gamma_{\mu} \psi_k)-\hat b^2 \bar\psi_1\psi_1\,\bar\psi_2\gamma_+\psi_2 - \frac{\hat b^2 M}{2}\Phi_2^2 \bar\psi_3\gamma_-\psi_3 -\notag
    \\
   &- \hat b^2 M \bar\psi_2\gamma_+\psi_2\,\Upsilon^*\Upsilon
    -\frac{\hat b^2}{2}\Upsilon^*\Upsilon
    \left(\partial_-\Upsilon^*\partial_+\Upsilon
    +M^2\Upsilon^*\Upsilon\right)
    +\frac{\hat b^2}{2}\Phi_1^2
    \left(\partial_-\Upsilon^*\partial_+\Upsilon
    -M^2\Upsilon^*\Upsilon\right)-\notag
    \\
    &- \hat b^2 M\bar\psi_1\psi_1 \,\Upsilon^* \Upsilon -\frac{\hat b^2}{M}\bar \psi_2\gamma_+\psi_2\,\partial_-\Upsilon^*\partial_+ \Upsilon
    -\hat b^2M^2 \left(\frac{3}{8}\Phi_1^4+\frac{1}{4}\Phi_1^2\Phi_2^2+\frac{1}{24}\Phi^4_2\right) + \mathcal{O}(\hat b^3)\notag
\end{align}

The remaining two Lagrangians \eqref{OSP(7|2)-Lagrangian-alpha4} and \eqref{OSP(7|2)-Lagrangian-alpha5} are related by the  change $\bar\uppsi \gamma_+ \uppsi \leftrightarrow \bar\uppsi \gamma_- \uppsi$, The first Lagrangian yields
\begin{align} \mathcal{L}_{M,\scriptscriptstyle{OSP(7|2)}}^{(\boldsymbol{\alpha}_4)} &= \frac{1}{2}\left(\partial_{\mu}\Phi_1\right)^2 + \frac{1}{2}\left(\partial_{\mu}\Phi_2\right)^2 +
    \partial_-\Upsilon^*\partial_+\Upsilon + \sum\limits_{k=1}^3 \bar\psi_k\left(i\gamma^{\mu}\partial_{\mu}-M\right)\psi_k -
    \\
    &-\frac{3M^2}{2}\Phi_1^2-\frac{M^2}{2}\Phi_2^2 - M^2\Upsilon^*\Upsilon -\notag
    \\
    &-\hat b M\Phi_1\left(\bar\psi_1\psi_1-\bar\psi_2\gamma_+\psi_2-\bar\psi_3\gamma_+\psi_3\right)
    +\hat b\,\Phi_1\partial_-\Upsilon^*\partial_+\Upsilon -\notag
    \\
    &-\frac{\hat b M^2}{2}\Phi_1^3 + \frac{\hat b M^2}{2}\Phi_1\Phi_2^2
    -\frac{\hat b^2 M}{2}\Phi_1^2\left(\bar\psi_1\psi_1+\bar\psi_2\gamma_+\psi_2+\bar\psi_3\gamma_+\psi_3\right) +\notag
    \\
    &+\frac{\hat b^2}{8}\sum\limits_{k=1}^3(\bar\psi_k\gamma^{\mu}\psi_k)(\bar\psi_k\gamma_{\mu}\psi_k)
    -\hat b^2\bar\psi_2\gamma_-\psi_2\,\bar\psi_3\gamma_+\psi_3
    -\frac{\hat b^2 M}{2}\Phi_2^2\left(\bar\psi_2\gamma_-\psi_2+\bar\psi_3\gamma_-\psi_3\right) -\notag
    \\
    &-\hat b^2 M\bar\psi_3\gamma_+\psi_3\,\Upsilon^*\Upsilon
    -\frac{\hat b^2}{2}\Upsilon^*\Upsilon\,\partial_-\Upsilon^*\partial_+\Upsilon
    +\frac{\hat b^2}{2}\Phi_1^2\partial_-\Upsilon^*\partial_+\Upsilon
    -\frac{\hat b^2 M^2}{2}\Phi_2^2\Upsilon^*\Upsilon -\notag
    \\
    &-\frac{\hat b^2}{M}\bar\psi_2\gamma_-\psi_2\,\partial_-\Upsilon^*\partial_+\Upsilon
    -\hat b^2 M^2\left(\frac{3}{8}\Phi_1^4+\frac{1}{4}\Phi_1^2\Phi_2^2+\frac{1}{24}\Phi_2^4\right)
    +\mathcal{O}(\hat b^3)\,,\notag
\end{align}
while for the second we obtain
\begin{align}
    \mathcal{L}_{M,\scriptscriptstyle{OSP(7|2)}}^{(\boldsymbol{\alpha}_5)}
    &= \frac{1}{2}\left(\partial_{\mu}\Phi_1\right)^2
    + \frac{1}{2}\left(\partial_{\mu}\Phi_2\right)^2
    + \partial_-\Upsilon^*\partial_+\Upsilon
    + \sum\limits_{k=1}^3 \bar\psi_k
    \left(i\gamma^{\mu}\partial_{\mu}-M\right)\psi_k -
    \\
    &-\frac{3M^2}{2}\Phi_1^2-\frac{M^2}{2}\Phi_2^2
    -M^2\Upsilon^*\Upsilon -\notag
    \\
    &-\hat b M\Phi_1\left(\bar\psi_1\psi_1
    -\bar\psi_2\gamma_+\psi_2-\bar\psi_3\gamma_+\psi_3\right)
    +\hat b M^2\Phi_1\Upsilon^*\Upsilon -\notag
    \\
    &-\frac{\hat b M^2}{2}\Phi_1^3
    +\frac{\hat b M^2}{2}\Phi_1\Phi_2^2
    -\frac{\hat b^2 M}{2}\Phi_1^2
    \left(\bar\psi_1\psi_1+\bar\psi_2\gamma_+\psi_2
    +\bar\psi_3\gamma_+\psi_3\right) +\notag
    \\
    &+\frac{\hat b^2}{8}\sum\limits_{k=1}^3
    (\bar\psi_k\gamma^{\mu}\psi_k)(\bar\psi_k\gamma_{\mu}\psi_k)
    -\hat b^2\bar\psi_2\gamma_-\psi_2\,\bar\psi_3\gamma_+\psi_3
    -\frac{\hat b^2 M}{2}\Phi_2^2
    \left(\bar\psi_2\gamma_-\psi_2+\bar\psi_3\gamma_-\psi_3\right)
    -\notag
    \\
    &-\hat b^2 M\bar\psi_2\gamma_-\psi_2\,\Upsilon^*\Upsilon
    -\frac{\hat b^2}{2}\Upsilon^*\Upsilon\,
    \partial_-\Upsilon^*\partial_+\Upsilon
    -\frac{\hat b^2}{2}\Phi_2^2
    \partial_-\Upsilon^*\partial_+\Upsilon
    -\frac{\hat b^2 M^2}{2}\Phi_1^2\Upsilon^*\Upsilon -\notag
    \\
    &-\frac{\hat b^2}{M}\bar\psi_3\gamma_+\psi_3\,
    \partial_-\Upsilon^*\partial_+\Upsilon
    -\hat b^2 M^2\left(\frac{3}{8}\Phi_1^4
    +\frac{1}{4}\Phi_1^2\Phi_2^2+\frac{1}{24}\Phi_2^4\right)
    +\mathcal{O}(\hat b^3)\,.\notag
\end{align}

\bibliographystyle{JHEP}
\bibliography{refs}

\end{document}